\documentclass[10pt]{article}

\usepackage{amsmath,amssymb,amsfonts,amsthm,mathtools}
\usepackage[margin=1in]{geometry}
\usepackage{graphicx}
\usepackage{booktabs}
\usepackage{natbib}
\usepackage{enumitem}
\usepackage{array}
\usepackage{authblk}
\usepackage{xcolor}
\definecolor{royalblue}{rgb}{0.25, 0.41, 0.88}
\usepackage{tikz,subcaption}
\usetikzlibrary{shapes,arrows,positioning}

\usepackage{threeparttable}
\usepackage{multirow}

\usepackage{hyperref}
\hypersetup{
    colorlinks=true,
    linkcolor=black,
    filecolor=cyan,
    urlcolor=black,
    citecolor=royalblue
}

\newtheorem{assumption}{Assumption}

\newtheorem{proposition}{Proposition}
\newtheorem{theorem}{Theorem}

\newtheorem{lemma}{Lemma}

\newcommand{\E}{\mathbb{E}}

\newcommand{\indep}{\perp\!\!\!\perp}
\newcommand{\nindep}{\mathrel{\not\!\indep}}

\newcommand{\cov}{\operatorname{Cov}}
\newcommand{\Pn}{\mathbb{P}_n}

\allowdisplaybreaks
\title{\bf Causal Inference for Long-Term Effects from Separate Treatment and Outcome Data\vspace{5mm}}

\author[]{Jiapeng Liu}
\author[]{AmirEmad Ghassami\thanks{Corresponding Author: AmirEmad Ghassami (email: \texttt{ghassami@bu.edu})}}

\affil[]{Department of Mathematics and Statistics, Boston University}
\date{}

\begin{document}

\maketitle

\begin{abstract}
In many empirical studies, treatment information and long-term outcomes are not jointly available in a single analyst-accessible dataset. In such settings, a short-term outcome shared across datasets can provide valuable information for identifying causal effects. We consider a data-fusion setting in which treatment and long-term outcomes are observed in separate datasets, with an instrumental variable for the short-term outcome available in the target population. Existing approaches often rely on restrictive surrogacy assumptions that rule out direct treatment effects on long-term outcomes. To overcome this limitation, we propose a novel framework that leverages the instrumental variable to identify both direct and mediated effects of treatment on long-term outcomes. Under suitable transportability, instrumental variable, and structural model assumptions, we establish identification of these effects in the target population. Based on these identification results, we develop influence-function-based estimators that exhibit multiple robustness under distinct combinations of correctly specified nuisance models and achieve asymptotic normality under suitable regularity and convergence-rate conditions. Simulation studies support the finite-sample performance and robustness of the proposed estimators. We illustrate the proposed approach using data from the Canadian Project STAR to estimate how much of the effect of a merit scholarship offer on first-year students’ fall-term grades is mediated by signing up for academic support.
\end{abstract}


\section{Introduction}\label{sec:introduction}
In many scientific studies, the primary objective is to evaluate the causal effect of a treatment on a long-term outcome, such as disease progression, hospitalization, or mortality. Datasets containing long-term outcomes are often available, but treatment assignment may not be observed by the analyst. For example, a long-term follow-up dataset may contain detailed information on baseline characteristics, post-treatment short-term outcomes, and long-term clinical outcomes, while treatment assignment is unavailable to the analyst due to practical constraints such as separate data collection systems, data-sharing, or privacy restrictions \citep{hu2022collaborative,shi2023data}. Consequently, the causal effect of treatment cannot be estimated directly from these data alone. To address this limitation, researchers may leverage a complementary dataset that records treatment assignment together with baseline covariates and post-treatment short-term outcomes, but lacks the long-term outcome because of limited follow-up. Although neither dataset contains all variables required for causal inference, both datasets observe the same baseline covariates and post-treatment short-term outcome. This shared short-term outcome provides a natural link between the two data sources, connecting the treatment information available in the complementary dataset with the long-term outcome observed in the follow-up dataset. A natural question is whether leveraging this shared information can render the causal effect of the treatment on the long-term outcome identifiable and estimable.

 The problem described above belongs to the broader literature on data fusion in causal inference \citep{shi2023data,colnet2024causal,graham2024towards}, in that literature complementary data sources are integrated to either improve the estimation efficiency of an already identified causal parameter \citep{li2023improving,wu2025comparative,lin2024data,li2023efficient} or enable identification of a causal parameter in a target population that is not identifiable from either data source alone \citep{dahabreh2019generalizing,dahabreh2020extending,li2025identification,athey2025surrogate,wen2025estimating,hung2026proximal,yang2024causal,ghassami2022combining,imbens2025long}.
The setting considered here belongs to the last category, where complementary datasets are required because no individual data source contains sufficient information to identify the causal effect of interest. Formally, we consider the setting that the treatment is only observed in the auxiliary data and the outcome is observed only in the target data. Few existing studies have considered this problem \citep{athey2025surrogate, hung2026proximal, wen2025estimating}. For example, \citet{athey2025surrogate} estimate\textbf{} the long-term treatment effect by combining an experimental dataset containing treatment assignment and short-term outcomes with an observational dataset containing short-term and long-term outcomes. \citet{hung2026proximal} subsequently incorporated proximal causal inference into a similar two-sample setting to accommodate unobserved confounding through proxy variables and bridge functions. \citet{wen2025estimating} further considered data integration when treatment assignment is unavailable in the target dataset by leveraging a shared post-treatment variable from an external study. Despite these methodological advances, existing approaches fundamentally rely on a treatment exclusion restriction, or a surrogacy assumption \citep{prentice1989surrogate}. Specifically, a valid surrogate requires that given the covariates and surrogate, the treatment is independent of the outcome. This assumption rules out direct effects of treatment on the long-term outcome through pathways other than those through the shared short-term variable, and may be restrictive in many biomedical and public health applications, where treatments often influence long-term outcomes through multiple biological or behavioral pathways \citep{fleming1996surrogate,temple1999surrogate,biomarkers2001biomarkers}. 

Motivated by this limitation, in this paper, we develop a new data fusion framework that does not require the short-term outcome to be a valid surrogate for the long-term outcome. Instead, we only need it to serve as a shared post-treatment variable linking the two datasets, allowing treatment to exert both direct and indirect effects on the long-term outcome. We leverage the shared short-term outcome variable and further require an instrumental variable for the short-term outcome in the target population. Hence, our work is related to the literature on two-sample instrumental variable methods, which identify treatment effects by combining separate treatment and outcome datasets through a shared instrumental variable \citep{angrist1992effect,sun2022semiparametric,zhao2019two}. Unlike these studies, however, our framework introduces an instrumental variable for the short-term outcome rather than the treatment, and identification requires the instrumental variable to be available only in the target dataset containing the long-term outcome, rather than in both datasets. As the causal parameter, we focus on the directed and mediated effects of the treatment on the long-term outcome, and the total effect will be the sum of the directed and mediated effects \citep{imai2009general, imai2010identification}. Notably, we demonstrate that our mediated-effect identification allows unmeasured mediator–outcome confounding, and our direct-effect
identification imposes a stronger restriction on the outcome model.

Under a set of transportability and structural assumptions, we establish identification of both the direct and indirect treatment effects in the target population. For each causal estimand, we develop two different identification strategies which require estimation of different parts of the distribution. 
Building on the identification results, we derive influence-function-based estimators for both the mediated and direct effects. The proposed estimators combine information from the two data sources and admit multiple robustness properties, remaining consistent under several distinct combinations of correctly specified nuisance models. We further develop cross-fitted estimators that accommodate flexible machine learning methods for nuisance estimation and establish asymptotic normality under suitable rate conditions.

The rest of this paper is organized as follows. Section \ref{sec:problem-description} introduces the notation and describes the problem setting. Section \ref{sec:identification} presents the assumptions and identification results for the mediated and direct effects. Section \ref{sec:Estimation} develops the proposed multiply robust estimators for these two effects, separately. Section \ref{sec:Simulation} evaluates their finite-sample performance through simulation studies. Section \ref{sec:application} illustrates the proposed method using data from the Canadian Project STAR. We conclude in Section \ref{sec:Conclusion}.

\section{Problem Description}\label{sec:problem-description}
We consider a setting with $n$ samples from two different data sources. Let $R$ denote the source indicator, where $R=1$ if the individual is drawn from the external data source, and $R=0$ if from a target population of interest. Let $A$ denote a binary treatment, $M$ a short-term outcome, $Y$ a long-term outcome of interest, $Z$ an instrumental variable, and $X$ a vector of covariates. We assume that $U=(U_{AM}, U_{AY}, U_{MY},U_{AR},U_{YR})$ contains all unmeasured common causes between treatment $A$ and short-term outcome $M$, treatment $A$ and outcome $Y$, short-term outcome $M$ and outcome $Y$, population indicator $R$ and treatment $A$, and population indicator $R$ and outcome $Y$. The outcome $Y$ and instrumental variable $Z$ are only observed in the target data, the treatment $A$ is available in the external data, and the covariates $X$ and the post-treatment variable $M$ are observed in both data sources. Therefore, for each unit $i$, we observe the following data: $O_i = (R_i,X_i,A_i,M_i)$ if $R=1$, and $O_i = (R_i,X_i,M_i,Y_i,Z_i)$ if $R=0$. For simplicity, we omit the subscript $i$ unless needed.

We use the potential outcome framework to define the causal effects. Let $Y^{(a,m)}$ denote the potential outcome variable if a subject, possibly contrary to the fact, were assigned to the treatment $a$ and short-term outcome $m$. Similarly, we define $M^{(a)}$ as the potential short-term outcome if a subject were assigned to the treatment $a$.
Through the short-term outcome variable $M$, the average treatment effect (ATE) can be partitioned into two parts, which is:
\begin{align*}
    \theta_{ATE} &= E\{Y^{(1)}-Y^{(0)}\mid R=0\}\\
    &= \underbrace{E\{Y^{(1,M^{(1)})}-Y^{(1,M^{(0)})}\mid R=0\}}_{\theta^M} + \underbrace{E\{Y^{(1, M^{(0)})}-Y^{(0,M^{(0)})}\mid R=0\}}_{\theta^D}.
\end{align*}
The above formula states that the average treatment effect can be divided into two parts within the target population. The first term is called natural indirect effect (or mediated effect), which quantifies the effect from the treatment $A$ to the outcome $Y$ through the variable $M$; and the second term is called natural direct effect, which quantify the direct effect of the treatment $A$ on the outcome $Y$ not through $M$ \citep{robins1992identifiability, imai2010identification, pearl2022direct}. Our goal is to identify and estimate natural indirect effect $\theta^M$ and natural direct effect $\theta^D$ in the target population. As is customary in causal inference, we assume consistency, which means that $M^{(a)} = M$ if $A=a$ and $Y^{(a,m)} = Y$ if $A=a, M=m$. We also need the following positivity conditions:
\begin{assumption}[Overlap]\label{ass:overlap}
    Let $e(X) = \Pr(A=1\mid X,R=1)$ and $\pi(X) = \Pr(R=1\mid X)$, then $0<\{e(X), \pi(X)\}<1$.
\end{assumption}

\begin{table}[t!]
		\caption{Some key notations used throughout the paper. \\
		}
		\label{tab:notation}
		\centering
		\resizebox{0.98\textwidth}{!}{
			\begin{tabular}{ccc}
				\toprule
				Notation      &    Definition    & Description     \\ 
				\hline
                $q$ &$Pr(R=0)$ & Proportion of the target population\vspace{0mm}\\
                $e(X)$ &$Pr(A=1\mid X,R=1)$ & Treatment propensity score in the auxiliary population\vspace{0mm}\\
                $\pi(X)$ & $Pr(R=1\mid X)$ & Sampling mechanism\vspace{0mm}\\
                $\mu_Y(X)$ &$E(Y\mid X,R=0)$ & Conditional outcome mean\vspace{0mm}\\
	$\mu_M(X,R)$ & $E(M\mid X,R)$ & Conditional mediator mean\vspace{0mm}\\
       $\mu_{\tilde{r}}(X)$ &$E\big\{\tilde{r}(M,X)\mid X,R=1\big\}$ & Conditional mean function of $\tilde{r}(M,X)$\vspace{0mm}\\
       $\eta_Y(Y,M,X,R)$ &$\big\{Y-\mu_Y(X)\big\}\big\{M-\mu_M(X,R)\big\}$ & Product of the residualized $Y$ and the residualized $M$\\
$\eta_A(A,M,X,R)$ &$\big\{A-e(X)\big\}\big\{M-\mu_M(X,R)\big\}$ & Product of the residualized $A$ and the residualized $M$\vspace{0mm}\\
$\eta_{\tilde{r}}(M,X,R)$ &$\big\{\tilde{r}(M,X)-\mu_{\tilde{r}}(X)\big\}\big\{M-\mu_M(X,R)\big\}$ & Product of the residualized $\tilde{r}(M,X)$ and the residualized $M$\vspace{0mm}\\
$\mu_{\eta_Y}(X)$ &$E\Big[\big\{Y-\mu_Y(X)\big\}\big\{M-\mu_M(X,R)\big\}\mid X,R=0\Big]$ & Conditional covariance of $Y$ and $M$ in the target population\vspace{0mm}\\
$\mu_{\eta_A}(X)$ &$E\Big[\big\{A-e(X)\big\}\big\{M-\mu_M(X,R)\big\}\mid X,R=1\Big]$ & Conditional covariance of $A$ and $M$ in the auxiliary population\vspace{0mm}\\
$\mu_{\eta_{\tilde{r}}}(X)$ &$E\Big[\big\{\tilde{r}(M,X)-\mu_{\tilde{r}}(X)\big\}\big\{M-\mu_M(X,R)\big\}\mid X,R=1\Big]$ & Conditional covariance of $\tilde{r}(M,X)$ and $M$ in the auxiliary population\\
				\bottomrule
			\end{tabular}
		}
	\end{table}

\section{Identification of Mediated and Direct Effects}\label{sec:identification}
\subsection{Identification of Mediated Effect}\label{sec:identification-mediated}
First, we focus on the identification of the mediated effect $\theta^{\text{M}}$. We make the following assumptions for identification:
\begin{assumption}[Exchangeability]\label{ass:randomization-AM}
    $A \indep M^{(a)}\mid X,R=1.$
\end{assumption}
\begin{assumption}[IV in target population]\label{ass:IV-ZA}
    (a) $Z \indep (U,A)\mid X,R=0$; (b) $M \nindep Z \mid X,R=0;$
\end{assumption}
\begin{assumption}[External validity]\label{ass:M-external-validity}
    $M^{(a)}\indep R\mid X,$ for $a=0,1.$
\end{assumption}
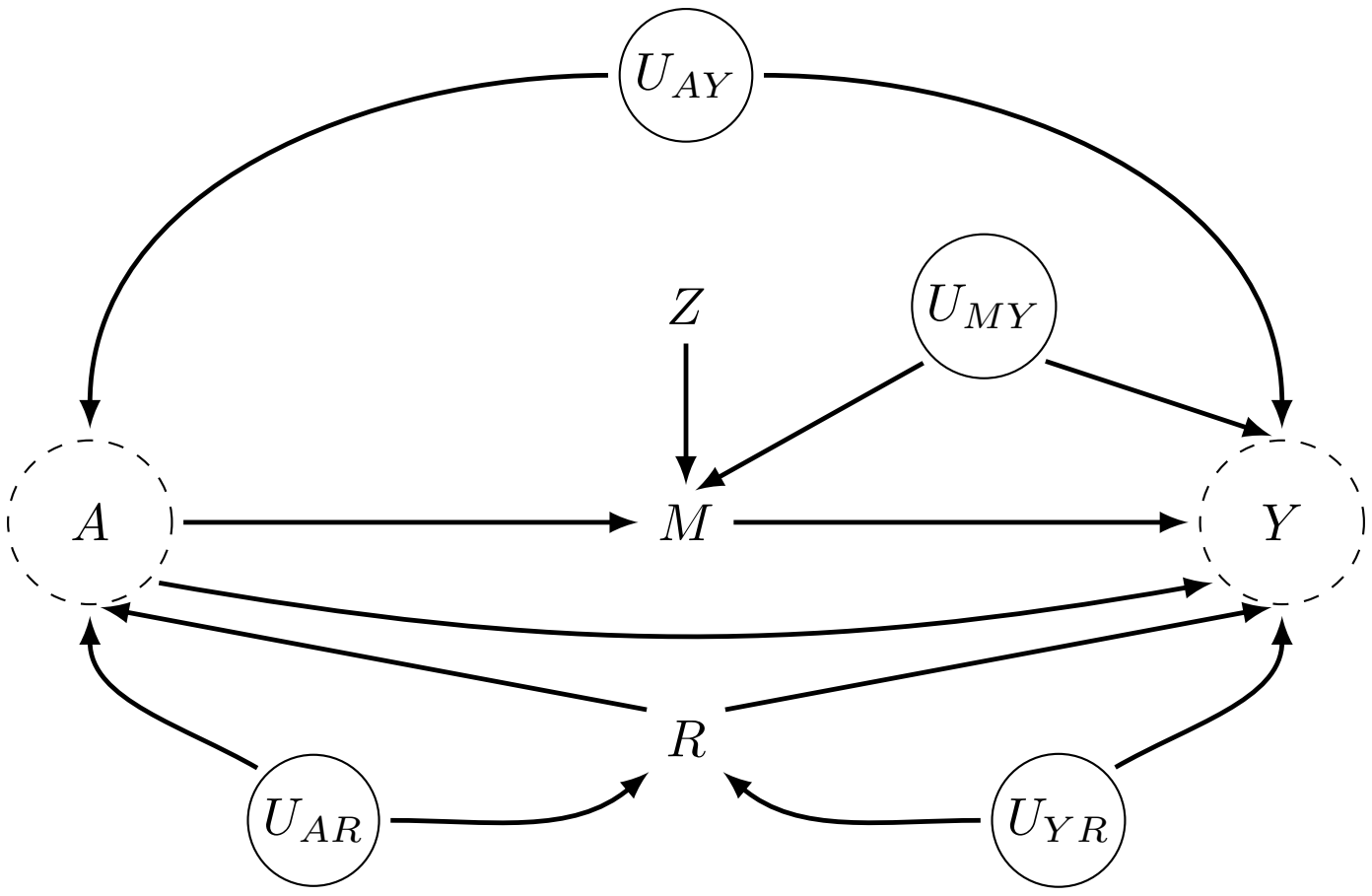
\begin{figure}[t]
\centering
\begin{tikzpicture}[>=latex,every node/.style={inner sep=1.5pt},arr/.style={->,line width=0.9pt,shorten >=2pt,shorten <=2pt},darr/.style={->,dashed,line width=0.9pt,shorten >=2pt,shorten <=2pt}]
\node[circle, draw, dashed, minimum size =  11mm] (A) at (0,0) {$A$};
\node (M) at (4.0,0) {$M$};
\node[circle, draw, dashed, minimum size =  11mm] (Y) at (8.0,0) {$Y$};
\node (Z) at (4.0,1.45) {$Z$};
\node (R) at (4.0, -1.45) {$R$};
\node[draw,circle] (UMY) at (6,1.45) {$U_{MY}$};
\node[draw, circle] (UAY) at (4.0,3) {$U_{AY}$};
\node[draw, circle] (UAR) at (1.5,-2) {$U_{AR}$};
\node[draw, circle] (UYR) at (6.5,-2) {$U_{YR}$};
\draw[arr] (R.north east) -- (Y.south);
\draw[arr] (R.north west) -- (A.south);
\draw[arr] (A.east) -- (M.west);
\draw[arr] (M.east) -- (Y.west);
\draw[arr] (A.south east) to[out=-10,in=-170] (Y.south west);
\draw[arr] (Z.south) -- (M.north);
\draw[arr] (UAR.north west) to[out=150, in=-90] (A.south);
\draw[arr] (UAR.east) to[out=0, in=-140] (R.south west);
\draw[arr] (UYR.north east) to[out=30, in=-90] (Y.south);
\draw[arr] (UYR.west) to[out=180, in=-40] (R.south east);
\draw[arr] (UMY.south west) -- (M.north);
\draw[arr] (UMY.south east) -- (Y.north);
\draw[arr] (UAY.west) to[out=180,in=90] (A.north);
\draw[arr] (UAY.east) to[out=0,in=90] (Y.north);
\end{tikzpicture}
\caption{Directed acyclic graph which is related to the identifying assumptions for the mediated effect. $U_{AY}, U_{MY}, U_{AR}, U_{YR}$ are unmeasured confounders that are unobserved in both populations; $A$ is unobserved in $R=0$ and $Y$ is unobserved in $R=1$.}
\label{fig:dag-mediated-effect}
\end{figure}
Assumption \ref{ass:randomization-AM} means that there are no unmeasured confounders between $A$ and $M$ in the population $R=1$. A stronger version of this assumption is that the treatment $A$ is ignorable given $X$, i.e. $A \indep (Y^{(a)}, M^{(a)}) \mid X,R=1$, which holds when the dataset is drawn from a conditional randomization trial. Assumption \ref{ass:IV-ZA} characterizes the standard conditions for the instrumental variable \citep{angrist1996identification}. Assumption \ref{ass:IV-ZA}(a) requires that $Z$ is independent of the treatment $A$ and the unmeasured confounder $U$ given $X$ in the target population; Assumption \ref{ass:IV-ZA}(b) ensures that $Z$ is correlated with $M$ even given $X$ in the target population. Assumption \ref{ass:M-external-validity} guarantees sufficient similarity between two data sources, ensuring that combining them is meaningful, which is common in the data fusion literature \citep{imbens2025long, dahabreh2020extending}. In particular, Assumption \ref{ass:M-external-validity} implies that the external data source possess external validity: the distribution of $M^{(a)}$ in the external population coincides with that in the target population.
\begin{assumption}[Structural equation model]\label{ass:structure-model}
    Consider the following structural equation model:
    \begin{align}
        Y = b(U,X)+\delta(U,X)A+r(M,X) + \varepsilon, \label{eqn:structure-Y}
    \end{align}
    where $\varepsilon$ is mean-zero and exogenous, i.e.
    \begin{align*}
        E(\varepsilon\mid A,M,U,X,Z,R=0)=0.
    \end{align*}
\end{assumption}
The expectation model for the outcome $Y$ in $\eqref{eqn:structure-Y}$ in Assumption \ref{ass:structure-model} requires that there is no additive $M-A$ and $M-U$ interaction. Similar no-interaction conditions have been widely used in the recent literature with IVs \citep{wang2018bounded, sun2022selective}. In addition, the $\varepsilon$ is an error term for the outcome $Y$,
and the Assumption \ref{ass:structure-model} implicitly implies that $Z$ has no direct effect on the outcome $Y$, which is called exclusion condition in the traditional IV  literature\citep{angrist1996identification, wang2018bounded}. 
Therefore, Assumption \ref{ass:IV-ZA} and \ref{ass:structure-model} guarantee that $Z$ is a valid instrumental variable for the post-treatment variable $M$.

We provide an example of a DAG to demonstrate the identification Assumptions \ref{ass:randomization-AM}-\ref{ass:M-external-validity} in Figure \ref{fig:dag-mediated-effect}, where we have excluded measured covariates $X$. Assumption \ref{ass:randomization-AM} encodes the $A-M$ exchangeability in the population $R=1$, which would be contradicted by the unmeasured treatment-mediator confounder $U_{AM}$. Assumption \ref{ass:IV-ZA} states the independences and relevance in the population $R=0$. It would be contradicted by there exists an edge between instrumental variable $Z$ and the treatment $A$, or unmeasured confounders $U_{AY}$ or $U_{MY}$. Assumption \ref{ass:M-external-validity} links the two populations. It would be contradicted by any direct effect of the population $R$ on the instrumental variable $Z$ or the mediator $M$. Therefore, under the Assumption \ref{ass:structure-model}, the mediated effect and direct effect can be rewritten as follow:
\begin{align*}
    \theta^M = E\Big\{r\big(M^{(1)},X\big)-r\big(M^{(0)},X\big)\mid R=0\Big\}
\end{align*}
and 
\begin{align*}
    \theta^D = E\Big\{\delta(U,X)\mid R=0\Big\}.
\end{align*}
\begin{assumption}[Completeness]\label{ass:completeness-Z-M}
    For any square-integrable function $h(M,X)$ with finite mean, $E\{h(M,X)\mid Z,X,R=0\} = 0$ implies $h(M,X)=0~~a.s.$.
\end{assumption}
\begin{assumption}[Mediator overlap]\label{ass:mediator-overlap}
For each $a\in\{0,1\}$, the distributions of
$M\mid A=a,X,R=1$ is absolutely continuous with respect to the
distribution of $M\mid X,R=0$.
\end{assumption}
Assumption \ref{ass:completeness-Z-M} is known as completeness assumption, which is widely used in the identification problem in the causal inference literatures \citep{li2024calibrated, cui2024semiparametric}. This condition requires that the instrumental variable $Z$ is related with $M$, and captures the variability of $M$. Assumption \ref{ass:mediator-overlap} ensures that the support of $M$ in each treatment
group of the $R=1$ population is contained in its support in the
$R=0$ population.
\begin{theorem}\label{thm:identification-mediated-effect}

Under Assumption \ref{ass:overlap}-\ref{ass:mediator-overlap}, the mediated effect can be identified as:
\begin{align}\label{eqn:identification-mediated-effect}
    \theta^M &= E\big[\theta^M(X)\mid R=0\big],
\end{align}
where
\begin{align*}
    \theta^M(X) = E\{\tilde{r}(M,X)\mid A=1,X,R=1\}-E\{\tilde{r}(M,X)\mid A=0,X,R=1\},
\end{align*}
and 
$$\tilde{r}(M,X) = E\big\{b(U,X)+\delta(U,X)A\mid X,R=0\big\}+r(M,X)$$ which is identified by the following equation:
\begin{align}\label{eqn:bridge-Y-mediated}
     E(Y\mid Z,X,R=0) = E\big\{\tilde{r}(M,X)\mid Z,X,R=0\big\}.
\end{align}
\end{theorem}
Theorem \ref{thm:identification-mediated-effect} states that there exists a unique solution $\tilde{r}(M,X)$ for the equation \eqref{eqn:bridge-Y-mediated}, and that the mediated effect in the target population can be identified through equation \eqref{eqn:identification-mediated-effect}. Specifically, Assumption \ref{ass:structure-model} ensures the existence of $\tilde{r}(M,X)$, whereas Assumption \ref{ass:completeness-Z-M} guarantees its uniqueness. The proof can be found in the Supplementary Material.

    \subsubsection{An Alternative Identification Method}
    Next, we establish an alternative identification results.
    \begin{assumption}\label{ass:bridge-weight-mediated-effect} There exists a function $\omega^{\text{M}}(Z,X) \in L^2(P_0)$ such that:
    \begin{align}\label{eqn:omega_M-equation}
        E\big\{\omega^{\text{M}}(Z,X)\mid M,X,R=0\big\} = \frac{p(M\mid A=1,X,R=1)-p(M\mid A=0,X,R=1)}{p(M\mid X,R=0)}.
    \end{align}
    \end{assumption}
    Instead of directly solving the equation \eqref{eqn:omega_M-equation} to obtain $\omega^M(Z,X)$, we can solve a certain conditional moment equation, which is provided in the following Proposition \ref{prop:omega_M-estimating-function} and we use for designing estimator for the $\omega^M(Z,X)$ in Section \ref{sec:Estimation}. 
    \begin{proposition}\label{prop:omega_M-estimating-function}
       Suppose that $0<\pi(X)<1$ and $0<e(X)<1$. Under Assumption \ref{ass:mediator-overlap}, a function $\omega^M(Z,X)$ is a solution to the equation \eqref{eqn:omega_M-equation} if and only if it satisfies:
        \begin{align}\label{eqn:omega-M-estimating-function}
            E\bigg[\frac{I(R=0)}{1-\pi(X)}\omega^M(Z,X)-\frac{I(R=1)}{\pi(X)}\bigg\{\frac{I(A=1)}{e(X)}-\frac{I(A=0)}{1-e(X)}\bigg\}\mid M,X\bigg] = 0.
        \end{align}
    \end{proposition}
    Proposition \ref{prop:omega_M-estimating-function} states that obtaining a consistent estimator for $\omega^M(Z,X)$ relies on the correct specification for the models $(\pi, e)$. Then, we have the following identification result.
    \begin{theorem}\label{thm:identification-mediated-weight}
    Under Assumption \ref{ass:overlap}-\ref{ass:structure-model}, \ref{ass:mediator-overlap} and \ref{ass:bridge-weight-mediated-effect}, the mediated effect can be identified by
    \begin{align*}
        \theta^M = E\{\omega^M(Z,X)Y\mid R=0\}.
    \end{align*}
        
    \end{theorem}

\subsection{Identification of Direct Effect}\label{sec:identification-direct-effect}
We next turn to the identification of the direct effect $\theta^D$ and impose additional restrictions on the structural outcome model and the relationships between $A$, $M$, and $Y$ across the two data sources.

First, we establish identification through a covariance-based argument. The key idea is that, under an additive structural model, the conditional covariance between the outcome and the short-term outcome contains information about the direct treatment component once the mediated component has been removed. The following assumptions formalize the conditions under which this comparison is valid.
\begin{assumption}[Structural Model]\label{ass:no-U-Ymodel}
    Consider the following structural equation model:
    \begin{align}
        Y = b(X)+\delta(X)A+r(M,X) + \varepsilon, \label{eqn:structure-Y-no-U}
    \end{align}
    where $\varepsilon$ is mean-zero and exogenous, i.e.
    \begin{align*}
        E(\varepsilon\mid A,M,X,Z,R=0)=0, ~~\cov(\varepsilon, M\mid X,R=1)=0.
    \end{align*}
\end{assumption}
\begin{assumption}[Relevance]\label{ass:relevant-A-M}
    $\cov(A,M\mid X,R=1) \neq 0.$
\end{assumption}
\begin{assumption}[Equi-covariance]\label{ass:equi-cov}
    $\cov(Y,M\mid X,R=0) = \cov(Y,M\mid X,R=1).$
\end{assumption}
Assumption \ref{ass:no-U-Ymodel} requires that the outcome Y does not vary with the unmeasured variable $U$. Compared with the Assumptions for identifying mediated effect $\theta^M$, this condition additionally excludes unmeasured common causes of $A$ and $Y$, and unmeasured common causes of $M$ and $Y$. Assumption \ref{ass:relevant-A-M} is a relevance condition: the treatment and the short-term outcome must have nonzero conditional covariance in the auxiliary population, which requires that $A$ remains associated with $M$. Without this variation, the covariance comparison cannot recover the direct component. Assumption \ref{ass:equi-cov} links the two data sources by requiring the conditional covariance between $Y$ and $M$ to be comparable across the two populations; it would be violated if the source indicator $R$ directly modified the relationship between $M$ and $Y$, or if there exists some unmeasured confounding related to the source indicator $R$. The following Theorem provides an identification result for the directed-effect:

\begin{theorem}\label{thm:identification-ATE}
    Under Assumption \ref{ass:overlap}, \ref{ass:IV-ZA}, \ref{ass:completeness-Z-M}, \ref{ass:mediator-overlap} and \ref{ass:no-U-Ymodel}-\ref{ass:equi-cov}, the direct effect can be identified by:
    \begin{align*}
        \theta^D = E\big\{\theta^{D}(X)\mid R=0\big\},
    \end{align*}    
    where
    \begin{align*}
        \theta^D(X) = \frac{\cov(Y,M\mid X,R=0)-\cov\{\tilde{r}(M,X), M\mid X,R=1\}}{\cov(A,M\mid X,R=1)}.
    \end{align*}
\end{theorem}
\subsubsection{An Alternative Identification Method}
Similar to the mediated effect, we can also identify the direct effect through an alternative bridge-weight representation.  We impose the following bridge condition.
\begin{assumption}[Direct-effect bridge weight]\label{ass:bridge-function-direct} There exists a function $\omega^{\text{D}}(Z,X) \in L^2(P_0)$ such that
    \begin{align}\label{eqn:alternative-weight-assumption-directed}
        E\big[\omega^{\text{D}}(Z,X)\mid M,X,R=0\big]=-\frac{M-\mu_{M}(X,1)}{\cov(A,M\mid X,R=1)}\frac{p(M\mid X,R=1)}{p(M\mid X,R=0)}.
    \end{align}

\end{assumption}
The function $\omega^{\text{D}}(Z,X)$ transfers information from the target population, where $(Y,M,Z,X)$ are observed, to the external population, where the relationship between $A$ and $M$ can be used to isolate the direct component. Instead of directly solving equation \eqref{eqn:alternative-weight-assumption-directed}, the following proposition gives an equivalent conditional moment equation for $\omega^{\text{D}}(Z,X)$. This representation is the basis for the estimator developed in Section \ref{sec:Estimation}.

\begin{proposition}\label{prop:omega_D-estimating-function}
Under Assumption \ref{ass:overlap},  \ref{ass:mediator-overlap} and \ref{ass:relevant-A-M}, the function $\omega^D(Z,X)$ is a solution to the equation \eqref{eqn:alternative-weight-assumption-directed} if and only if it satisfies:
    \begin{align}\label{eqn:omega-D-estimating-function}
        E\bigg[\frac{I(R=0)}{1-\pi(X)}\omega^D(Z,X)+\frac{I(R=1)}{\pi(X)}\frac{M-\mu_M(X,1)}{\cov(A,M\mid X,R=1)}\mid M,X\bigg]=0.
    \end{align}
\end{proposition}
\noindent Similarly, Proposition \ref{prop:omega_D-estimating-function} states that obtaining a consistent estimator of $\omega^D(Z,X)$ relies on the correct specifications for the models $(e,\pi,\mu_M)$. Then, we have the following alternative identification result.
\begin{theorem}\label{thm:alternative-identification-directed-effect} Under Assumption \ref{ass:overlap}, \ref{ass:IV-ZA}, \ref{ass:mediator-overlap} and \ref{ass:no-U-Ymodel}-\ref{ass:bridge-function-direct}, the directed effect can be identified by 
    \begin{align*}
        \theta^{\text{D}}&=E\bigg[\frac{\cov(Y,M\mid X,R=0)}{\cov(A,M\mid X,R=1)}+\omega^D(Z,X)Y\mid R=0\bigg].\\
    \end{align*}
\end{theorem}
\section{Estimation}\label{sec:Estimation}

\subsection{Multiply Robust Estimation of the Mediated Effect}\label{sec:direct-effect-para}

In this subsection, we first develop the multiply robust  estimation of the mediated effect $\theta^M$. Let $\Delta^M = (\pi, e,\omega^M,\tilde{r},\mu_{\tilde{r}})$ denote the set of all nuisance functions. 
For simplicity, we derive an influence-function-based estimating equation under the nonparametric model. Since our goal is to construct a consistent asymptotically normal estimator rather than characterize the semiparametric efficiency bound, we do not pursue the efficient influence function under the restricted model.
\begin{theorem}[IF for $\theta^{M}$]\label{thm:IF-mediated}
    Under Assumption \ref{ass:overlap}-\ref{ass:bridge-weight-mediated-effect}, one influence function for the mediated effect $\theta^M$ in nonparametric model is given by
    \begin{align*}
        \varphi^{M}(O) &= \frac{1-R}{q}\{\theta^{\text{M}}(X)-\theta^{M}\}+\frac{1-R}{q}\omega^{\text{M}}(Z,X)\{Y-\tilde{r}(M,X)\}\\
        &~~~~~~~~~+ \frac{R}{q}\frac{1-\pi(X)}{\pi(X)}\bigg\{\frac{A}{e(X)}-\frac{1-A}{1-e(X)}\bigg\}\Big\{\tilde{r}(M,X)-\mu_2(A,X)\Big\}\\
        &=\psi^{\text{M}}(O)-\frac{1-R}{q}\theta^{\text{M}},
    \end{align*}
    with
    \begin{align*}
        \mu_2(A,X) = E\Big\{\tilde r(M,X)\mid A,X,R=1\Big\},~~\theta^M(X) = \mu_2(1,X)-\mu_2(0,X).
    \end{align*}
\end{theorem}
Let $\mathbb P_n$ denote the empirical average, for example, $\mathbb P_n\{g(O)\} = n^{-1}\sum_{i=1}^ng(O_i)$ for any function $g(\cdot)$. Based on the influence function $\varphi^{\text{M}}(O)$, we can construct an estimator of $\theta^{\text{M}}$. Specifically, we first specify a parametric model for each nuisance function. Consider parametric model $\Delta^M(\Theta)$ with $\Theta^M = (\theta_1,...,\theta_5)$, where the $\theta_j$ is the parameters associated with the $j$-th nuisance model in $\Delta^M$; that is, $\Delta^M(\Theta^M) = \big\{\pi(X; \theta_1), e(X;\theta_2), \omega^M(Z,X;\theta_3), \tilde{r}(M,X;\theta_4), E\{\tilde{r}(M,X;\theta_4)\mid A,X,R=1;\theta_5\}\big\}$. We first use maximum likelihood methods to obtain consistent estimators $\pi(X;\hat{\theta}_{1})$ and $e(X;\hat{\theta}_{2})$ of $\pi(X)$ and $e(X)$. Next, we solve the following estimating equations to obtain estimator $\hat{\theta}_{3}$ and $\hat{\theta}_{4}$ of the parameters associated with models $\omega^M$ and  $\tilde{r}$:
\begin{align}
    &\mathbb P_n\bigg[D_1(M,X)\bigg\{\frac{1-R}{1-\pi(X;\hat\theta_{1})}\omega^M(Z,X;\theta_3)-\frac{R}{\pi(X;\hat{\theta}_{1})}\bigg(\frac{A}{e(X;\hat{\theta}_{2})}-\frac{1-A}{1-e(X;\hat{\theta}_{2})}\bigg)\bigg\}\bigg]=0,\label{eqn:estimating-function-omegaM}\\
    &\mathbb P_n\bigg[D_2(Z,X)(1-R)\big\{Y-\tilde{r}(M,X;\theta_4)\big\}\bigg]=0\label{eqn:estimating-function-tilde-r},
\end{align}
where $D_1(M,X)$ and $D_2(Z,X)$ are the user-specified vector function of the same dimension as $\theta_3$ and $\theta_4$. And then, based on the estimator $\tilde{r}(M,X;\hat{\theta}_{4})$, we can obtain estimator $\hat{\theta}_{5}$. Then, for each observation $i$, we can get
\begin{align*}
    \hat\psi^M(O_i) &= \frac{1-R_i}{\hat q}\hat\theta^{\text{M}}(X_i)+\frac{1-R_i}{\hat q}\hat\omega^{\text{M}}(Z_i,X_i)\{ Y_i-\hat{\tilde{r}}(M_i,X_i)\}\\
        &~~~~~~~~~+ \frac{R_i}{\hat q}\frac{1-\hat\pi(X_i)}{\hat\pi(X_i)}\bigg\{\frac{A_i}{\hat e(X_i)}-\frac{1-A_i}{1-\hat e(X_i)}\bigg\}\Big\{\hat{\tilde{r}}(M_i,X_i)-\hat \mu_2(A_i,X_i)\Big\},
\end{align*}
and calculate the estimator:
\begin{align}\label{eqn:estimator-mediated-effect}
    \hat{\theta}^{\text{M}} = \mathbb P_{n}\{\hat\psi^{\text{M}}(O)\}.
\end{align}
The strategy to construct estimator from estimating equations based on the influence function is widely used in the literature\citep{cui2024semiparametric, li2025identification, wang2018bounded}. Furthermore, we introduce a reparametrization of the nuisance functions $\Delta^{\text{M}}$:
\begin{align*}
    &\pi_1(A,X) = \frac{1-\pi(X)}{\pi(X)}\bigg\{\frac{A}{e(X)}-\frac{1-A}{1-e(X)}\bigg\}, ~~\pi_2(Z,X) = \omega^{\text{M}}(Z,X),\\
         &\mu_1(M,X) = \tilde{r}(M,X), ~~~~\mu_2(A,X) = E\Big\{\tilde{r}(M,X)\mid A,X,R=1\Big\}.
\end{align*}
Then, based on the estimator $\hat{\Theta}^M = (\hat{\theta}_1,...,\hat{\theta}_5)$, we can get the estimators as follow:
\begin{align*}
    &\hat{\pi}_1 = \pi_1(A,X;\hat{\theta}_1,\hat{\theta}_2),~~ \hat{\pi}_2 = \pi_2(Z,X;\hat{\theta}_3),\\
    &\hat{\mu}_1 = \mu_1(M,X;\hat{\theta}_4), ~~~~~~\hat{\mu}_2 = \mu_2(A,X;\hat{\theta}_5).
\end{align*}
Therefore, the estimator is multiply robust in the following sense:

\begin{theorem}\label{thm:mediated-robustness}
    Under the regular conditions in Assumption \ref{ass:regular-parametric-mediated} and \ref{ass:Regular-mediated-normality-parametric} in Supplementary Material, the estimator $\hat{\theta}^{\text{M}}$ is a consistent and asymptotically normal estimator of $\theta^{\text{M}}$ in $\mathcal M_{\text{union}}^\text{M} = \cup_{k=1}^3\mathcal M_k^\text{M}$, where 
    \begin{itemize}
        \item [(a)] $\mathcal M_1^\text{M}:$ models for ($\mu_1$, $\mu_2$) correct.
        \item [(b)] $\mathcal M_2^\text{M}:$ models for ($\mu_1, \pi_1$) correct.
        \item [(c)] $\mathcal M_3^\text{M}:$ models for ($\pi_1, \pi_2$)  correct.
    \end{itemize}
\end{theorem}
Theorem \ref{thm:mediated-robustness} shows that we obtain a triply robust estimator for the mediated effect $\theta^{\text{M}}$ in the current data fusion setting with the existence of the unmeasured confounding. This estimator remains consistent when one of the above models is correct. Therefore, the estimator $\hat{\theta}^M$ provides three opportunities to estimate the mediated effect $\theta^{\text{M}}$ consistently. The asymptotic variance of $\hat{\theta}^{\mathrm{M}}$ can be consistently estimated using the sandwich estimator derived from standard M-estimation theory \citep{newey1994large}, which is also provided in the Supplementary Material. However, because deriving and implementing the sandwich estimator is computationally involved, we can employ the nonparametric bootstrap \citep{efron1994introduction} for variance estimation in practice.
\subsection{Cross-fitting Estimation}\label{sec:direct-effect-cf}
An important advantage of the proposed multiple robust estimator is that it is constructed based on the influence function, which yields a second-order remainder term in the asymptotic expansion. As a result, relatively weak convergence rate conditions are required for the nuisance function estimators, making it possible to estimate these nuisance functions using flexible machine learning methods while preserving valid statistical inference \citep{chernozhukov2018double, ghassami2025debiased}. In this section, we present a machine learning implementation of the proposed estimator for $\theta^M$, where the nuisance functions are estimated using data-adaptive methods.

Next, we construct the cross-fitting estimator for nuisance estimation. Let \( L \) be a fixed positive integer. We divide the data into \( L \) groups, train nuisance models on all but one fold, and apply the estimated nuisances only to the hold-out fold.
Specifically, we create \( L \)-fold random partitions for the auxiliary data \(\{i: R_i = 1\}\) and the target data \(\{i: R_i = 0\}\), with index sets \(\{\mathcal{I}_l^1\}_{l=1}^L\) and \(\{\mathcal{I}_l^0\}_{l=1}^L\), respectively. The combined partition \(\{\mathcal{I}_l = \mathcal{I}_l^1 \cup \mathcal{I}_l^0\}_{l=1}^L\) divides the entire sample \(\{1, \dots, n\}\) into subsets of sizes \(\{n_l\}_{l=1}^L\) which follows that \(n_l=n/L+O(1)\) uniformly over \(l\), and we define the complement set \(\mathcal{I}_{-l} = \{1, \dots, n\} \setminus \mathcal{I}_l\) with size \( n_{-l} \). The empirical means in the \( l \)th partition and the remaining sample are denoted by \( \mathbb{P}_{n_l} \) and \( \mathbb{P}_{n_{-l}} \), respectively. 

For each fold $l$, we estimate the nuisance functions using the data with $\mathcal I_{-l}$. Let $\hat{\Delta}^M_{-l}$ denotes the parametric or machine learning estimators for nuisance models and $ \hat{q}_{-l} = \mathbb{P}_{n_{-l}}(1 - R)$. Then, we can obtain the estimators $\big\{\hat{\mu}_{1,-l}, \hat{\mu}_{2,-l}, \hat{\pi}_{1,-l}, \hat{\pi}_{2,-l}\big\}$ for the nuisance functions \\$\big\{\mu_1(M,X), \mu_2(A,X), \pi_1(A,X), \pi_2(Z,X)\big\}$, separately. Then, for each observation $i$, we can get
\begin{align*}
    \hat\psi^M_{-l}(O_i) &= \frac{1-R_i}{\hat q_{-l}}\hat\theta^{\text{M}}_{-l}(X_i)+\frac{1-R_i}{\hat q_{-l}}\hat\omega^{\text{M}}_{-l}(Z_i,X_i)\{ Y_i-\hat{\tilde{r}}_{-l}(M_i,X_i)\}\\
        &~~~~~~~~~+ \frac{R_i}{\hat q_{-l}}\frac{1-\hat\pi_{-l}(X_i)}{\hat\pi_{-l}(X_i)}\bigg\{\frac{A_i}{\hat e_{-l}(X_i)}-\frac{1-A_i}{1-\hat e_{-l}(X_i)}\bigg\}\Big\{\hat{\tilde{r}}_{-l}(M_i,X_i)-\hat \mu_{2,-l}(A_i,X_i)\Big\}.
\end{align*}
Therefore, the cross-fitted estimator for the mediated effect can be defined as:
\begin{align}\label{eqn:cross-fitted-mediated}
    \hat{\theta}^{\text{M}}_{\text{cf}} = \frac{1}{L}\sum_{l=1}^L\mathbb P_{n_l}\{\hat\psi^{\text{M}}_{-l}\}
\end{align}
Let \( \| g \| = \{\int g^2(o) d\mathbb{P}(o) \}^{1/2} \) denote the \( L_2(\mathbb{P}) \) norm of any function \( g(\cdot) \). In the following theorem, we establish the asymptotic properties of the cross-fitting estimator \( \hat{\theta}^{\text{M}}_{\text{cf}} \).

\begin{theorem}\label{thm:double-learning-mediated}
    Suppose the following conditions hold:
    \begin{itemize}
        \item [(i)] $\Vert \pi_1(A,X)-\hat{\pi}_{1,-l}(A,X)\Vert_2 = o_\mathbb{P}(1), ~~\Vert \pi_2(Z,X)-\hat{\pi}_{2,-l}(Z,X)\Vert_2=o_\mathbb{P}(1),$\\
        $\Vert\mu_1(M,X)-\hat{\mu}_{1,-l}(M,X)\Vert_2 = o_\mathbb{P}(1),~~\Vert\mu_2(A,X)-\hat{\mu}_{2,-l}(A,X)\Vert_2 = o_\mathbb{P}(1)$
        \item [(ii)] There exists a constant $\delta$ such that $\delta<\{\pi(X), \hat\pi_{-l}(X), e(X), \hat e_{-l}(X)\} < 1-\delta$.
        \item [(iii)] $n^{-1/2}-$convergence of second-order terms i.e.
        \begin{align*}
            &\Big\{\Vert \pi_1(A,X)-\hat{\pi}_{1,-l}(A,X)\Vert_2+\Vert \pi_2(Z,X)-\hat{\pi}_{2,-l}(Z,X)\Vert_2\Big\}\Vert\mu_1(M,X)-\hat{\mu}_{1,-l}(M,X)\Vert_2\\
            &~~~~+ \Vert \pi_1(A,X)-\hat{\pi}_{1,-l}(A,X)\Vert_2\Vert\mu_2(A,X)-\hat{\mu}_{2,-l}(A,X)\Vert_2 = o_\mathbb{P}(n^{-1/2}).
        \end{align*}
        \item [(iv)] $\max_{1\leq l
        \leq L, r\in\{0,1\}}\Vert\hat\psi_{-l}^M-\psi^M\Vert_{L_2(P_r)} = o_p(1), E[\{\varphi^M(O)\}^2]<\infty, P_r = P(·\mid R=r).$ 
    \end{itemize}
    \noindent Then $\hat{\theta}^{\text{M}}_{\text{cf}}$ is $\sqrt{n}$-consistent and asymptotically normal, and satisfies:
    \begin{align*}
        \sqrt{n}\big(\hat{\theta}^{\text{M}}_{\text{cf}} - \theta^\text{M}\big) = \frac{1}{\sqrt{n}}\sum_{i=1}^n\varphi^{\text{M}}(O_i) + o_{\mathbb{P}}(1).
    \end{align*}
\end{theorem}
The Assumptions in Theorem \ref{thm:double-learning-mediated} are similar to those for the double machine learning estimation. The condition (iii) is satisfied if all the nuisance parameters are estimated with root mean-squared error rates diminishing faster
	than $n^{-1/4}$.
	Such rates are  achievable for many highly data-adaptive machine learning methods, including lasso,
	neural networks. In addition, according to Theorem \ref{thm:double-learning-mediated}, we can use the influence function to calculate the variance of the estimator, and construct the confidence interval for the parameter of interest. Specifically, in every fold $l$, define:
    \begin{align*}
        (\hat{\sigma}^{\text{M}}_l)^2 = \mathbb P_{n_l}\bigg[\big\{\hat\varphi^\text{M}_{-l}(O)\big\}^2\bigg],~~ \hat{\varphi}^M_{-l}(O) =\hat\psi^M_{-l}(O)-(1-R)\hat{\theta}^M_{cf}/\hat{q}_{-l},
    \end{align*}
    and then estimate the variance as:
    \begin{align*}
        (\hat{\sigma}^{M})^2 = \frac{1}{L}\sum_{l=1}^L(\hat{\sigma}^{\text{M}}_l)^2.
    \end{align*}
    By
(iv) and conditional Markov’s inequality on each fold, $\mathbb P_{n_l}[(\hat{\psi}_{-l}^M-\psi^M)^2] = o_p(1)$. Then by the consistency of $\hat{q}_{-l}$ and $\hat{\theta}^M_{cf}$, and the law of large numbers, we have $(\hat{\sigma}^M) \xrightarrow{p} E[(\varphi^M)^2]$. Therefore, we can construct $100(1-\alpha)\%$ confidence interval as:
    \begin{align*}
        \theta^{\text{M}}\in[\hat{\theta}^{\text{M}}_{\text{cf}} -z_{1-\alpha/2}\frac{\hat{\sigma}^{\text{M}}}{\sqrt{n}}, \hat{\theta}^{\text{M}}_{\text{cf}} +z_{1-\alpha/2}\frac{\hat{\sigma}^{\text{M}}}{\sqrt{n}}]
    \end{align*}

\subsection{Influence Function-Based Estimator for Direct Effect.}
In this subsection, we develop an influence function-based estimator for the direct effect $\theta^D$. The construction parallels the estimator for the mediated effect in Section \ref{sec:direct-effect-para}. We first derive an influence function in nonparametric model, then use the corresponding estimating function to construct a plug-in estimator. We also give the structure of a robustness result and a cross-fitted version of the estimator.

Let $\Delta^D = (\pi,e,\omega^{\text{D}}, \tilde{r}, \mu_Y, \mu_M,\mu_{\tilde{r}}, \mu_{\eta_Y},\mu_{\eta_A}, \mu_{\eta_{\tilde{r}}})$ denote the set of all nuisance functions. Here, $\pi(X)$ and $e(X)$ characterize the sampling mechanism and treatment propensity score; $\omega^{\text{D}}(Z,X)$ is the direct-effect bridge weight; $\tilde r(M,X)$ is the outcome bridge function; and the remaining conditional mean functions are used to estimate the covariance terms appearing in the identification formula for $\theta^D$. We first derive an influence function of $\theta^D$.
\begin{theorem}[IF for $\theta^{\text{D}}$]\label{thm:IF-directed}
   Under Assumption \ref{ass:overlap}, \ref{ass:IV-ZA}, \ref{ass:completeness-Z-M}, \ref{ass:mediator-overlap} and \ref{ass:no-U-Ymodel}-\ref{ass:bridge-function-direct}, an influence function in nonparametric model for the direct effect $\theta^D$ is given by 
   \begin{align*}
       \varphi^{\text{D}}(O) &=\frac{1-R}{q}\big\{\theta^{\text{D}}(X)-\theta^{\text{D}}\big\} +\frac{1-R}{q}\omega^{\text{D}}(Z,X)\big\{Y-\tilde{r}(M,X)\big\}
         + \frac{1-R}{q}\frac{\eta_Y(Y,M,X,R)-\mu_{\eta_Y}(X)}{\mu_{\eta_A}(X)}\\
       &~~~~~-\frac{R}{q}\frac{1-\pi(X)}{\pi(X)}\frac{1}{\mu_{\eta_A}(X)}\Big[\theta^{\text{D}}(X)\Big\{\eta_{A}(A,M,X,R)-\mu_{\eta_A}(X)\Big\}+\eta_{\tilde{r}}(M,X,R)-\mu_{\eta_{\tilde{r}}}(X)\Big]\\
       &=\psi^{\text{D}}(O)-\frac{1-R}{q}\theta^{\text{D}}.
   \end{align*}
\end{theorem}

 Based on the influence function $\varphi^{\text{D}}(O)$, we construct an estimator of $\theta^{\text{D}}$ by estimating each nuisance function in $\Delta^D$ and then averaging the estimated estimating function. Specifically, consider parametric models $\Delta^D(\Theta^D)$ with $\Theta^D=\{\theta_j, j=1,2,4,6,7,8,9,10,11,12\}$, where each component of $\Theta^D$ indexes one nuisance model in $\Delta^D$. That is,
\begin{align*}
\Delta^D(\Theta)=\big\{&
\pi(X;\theta_1), e(X;\theta_2), \tilde r(M,X;\theta_4), \omega^{\text{D}}(Z,X;\theta_6),\mu_Y(X;\theta_7),\\
&\mu_M(X,R;\theta_8), \mu_{\tilde r}(X;\theta_9), \mu_{\eta_Y}(X;\theta_{10}), \mu_{\eta_A}(X;\theta_{11}), \mu_{\eta_{\tilde r}}(X;\theta_{12})\big\}.
\end{align*}
We first estimate $\pi(X;\theta_1)$ and $e(X;\theta_2)$ using standard likelihood-based methods, yielding $\hat\theta_1$ and $\hat\theta_2$. We then estimate $\theta_7$ and $\theta_8$ from the working models for $\mu_Y(X;\theta_7)$ and $\mu_M(X,R;\theta_8)$, respectively. Based on $\hat\theta_2$ and $\hat\theta_8$, we construct
\begin{align*}
    \hat\eta_A(A,M,X,R;\hat\theta_2,\hat\theta_8)
    =
    \{A-e(X;\hat\theta_2)\}\{M-\mu_M(X,R;\hat\theta_8)\},
\end{align*}
and estimate $\theta_{11}$ by regressing $\hat\eta_A(A,M,X,R;\hat\theta_2,\hat\theta_8)$ on $X$ in the auxiliary population $R=1$:
\begin{align*}
    \hat\mu_{\hat\eta_A}(X;\hat\theta_{11})
    =
    E\{\hat\eta_A(A,M,X,R;\hat\theta_2,\hat\theta_8)\mid X,R=1;\hat\theta_{11}\}.
\end{align*}
After obtaining $\hat\theta_8$ and $\hat\theta_{11}$, similar to equations \eqref{eqn:estimating-function-omegaM} and \eqref{eqn:estimating-function-tilde-r}, we solve the following estimating equations to obtain estimators $\hat\theta_4$ and $\hat\theta_6$ of the parameters associated with $\tilde r$ and $\omega^{\text{D}}$:
\begin{align}
    &\mathbb P_n\bigg[D_3(M,X)\bigg\{\frac{1-R}{1-\pi(X;\hat\theta_1)}\omega^{\text{D}}(Z,X;\theta_6)
    +\frac{R}{\pi(X;\hat\theta_1)}
    \frac{M-\mu_M(X,1;\hat\theta_8)}{\mu_{\eta_A}(X;\hat\theta_{11})}
    \bigg\}\bigg]=0,\label{eqn:direct-omega-estimating-equation}\\
    &\mathbb P_n\bigg[D_4(Z,X)(1-R)\big\{Y-\tilde r(M,X;\theta_4)\big\}\bigg]=0,
    \label{eqn:direct-r-estimating-equation}
\end{align}
where $D_3(M,X)$ and $D_4(Z,X)$ are user-specified vector functions with the same dimension as $\theta_6$ and $\theta_4$, respectively. Given the estimator $\tilde r(M,X;\hat\theta_4)$, we estimate $\theta_9$ from the working model for $\mu_{\tilde r}(X;\theta_9)$. We then construct the remaining residual-product quantities with their estimated nuisance parameters:
\begin{align*}
    &\hat\eta_Y(Y,M,X,R;\hat\theta_7,\hat\theta_8)
    =
    \{Y-\mu_Y(X;\hat\theta_7)\}\{M-\mu_M(X,R;\hat\theta_8)\},\\
    &\hat\eta_{\hat{\tilde r}}(M,X,R;\hat\theta_4,\hat\theta_8,\hat\theta_9)
    =
    \{\tilde r(M,X;\hat\theta_4)-\mu_{\tilde r}(X;\hat\theta_9)\}
    \{M-\mu_M(X,R;\hat\theta_8)\}.
\end{align*}
Finally, $\theta_{10}$ and $\theta_{12}$ are estimated by regressing these residual-product quantities on $X$ in the corresponding populations:
\begin{align*}
    &\hat\mu_{\hat\eta_Y}(X;\hat\theta_{10})
    =
    \widehat E\{\hat\eta_Y(Y,M,X,R;\hat\theta_7,\hat\theta_8)\mid X,R=0;\hat\theta_{10}\},\\
    &\hat\mu_{\hat\eta_{\hat{\tilde r}}}(X;\hat\theta_{12})
    =
    \widehat E\{\hat\eta_{\hat{\tilde r}}(M,X,R;\hat\theta_4,\hat\theta_8,\hat\theta_9)\mid X,R=1;\hat\theta_{12}\}.
\end{align*}
Then, for each unit $i$, we have
\begin{align*}
    \hat\psi^D(O_i) &=\frac{1-R_i}{\hat q}\hat\theta^{\text{D}}(X_i) +\frac{1-R_i}{\hat q}\hat\omega^{\text{D}}(Z_i,X_i)\big\{Y_i-\hat{\tilde{r}}(M_i,X_i)\big\}
         + \frac{1-R_i}{\hat q}\frac{\hat\eta_Y(Y_i,M_i,X_i,R_i)-\hat\mu_{\hat\eta_Y}(X_i)}{\hat\mu_{\hat\eta_A}(X_i)}\\
       &~~~~~-\frac{R_i}{\hat q}\frac{1-\hat\pi(X_i)}{\hat\pi(X_i)}\frac{1}{\hat\mu_{\hat\eta_A}(X_i)}\Big[\hat\theta^{\text{D}}(X_i)\Big\{\hat\eta_{A}(A_i,M_i,X_i,R_i)-\hat\mu_{\hat\eta_A}(X_i)\Big\}+\hat\eta_{\hat{\tilde{r}}}(M_i,X_i,R_i)-\hat\mu_{\hat\eta_{\hat{\tilde{r}}}}(X_i)\Big].
\end{align*}
Therefore, the influence function in Theorem \ref{thm:IF-directed} then suggests the following estimator:
\begin{align}\label{eqn:estimator-direct-effect}
    \hat{\theta}^{\text{D}}
    =\mathbb P_n\{\hat\psi^{\text{D}}(O)\}.
\end{align}
The estimator in \eqref{eqn:estimator-direct-effect} has the same general structure as the mediated-effect estimator in \eqref{eqn:estimator-mediated-effect}. The main difference is that the direct-effect estimator must additionally estimate the conditional covariance functions and the outcome model. Define the following models that impose certain restrictions on the observed data distribution: 
\begin{itemize}
        \item [$\mathcal M_1^\text{D}:$]  models for $(\omega^D, \mu_M,\pi)$ correct;
        \item [$\mathcal M_2^\text{D}:$]  models for $(\tilde{r},\mu_M,\pi)$ correct;
        \item [$\mathcal M_3^\text{D}:$]  models for $(\tilde{r},\mu_M, \mu_{\hat{\eta}_{\hat{\tilde{r}}}})$ correct;
        \item [$\mathcal M_4^\text{D}:$]  models for $(\tilde{r},e,\mu_Y,\mu_{\hat{\tilde{r}}},\pi)$ correct;
        \item [$\mathcal M_5^\text{D}:$]  models for $(\tilde{r},e,\mu_Y,\mu_{\hat{\tilde{r}}},\mu_{\hat{\eta}_{\hat{\tilde{r}}}})$  correct.
    \end{itemize}
Let $\mathcal M_{\text{union}}^\text{D} = \cup_{k=1}^5\mathcal M_k^\text{D}$ denotes the model that holds if one of $\{M_k^\text{D}\}_{k=1}^5$ holds. The following Theorem shows consistency of the proposed directed-effect estimator under certain conditions.

\begin{theorem}\label{thm:robustness-direct}
    Assume that the model for $\mu_{\hat\eta_A}$ is correctly specified and the regular conditions in Section \ref{sec:proof-of-robustness-direct} in Supplementary Material hold. Then, the estimator $\hat{\theta}^{\text{D}}$ is a consistent and asymptotically normal estimator of $\theta^{\text{D}}$ under standard regularity conditions in $\mathcal M_{\text{union}}^\text{D} = \cup_{k=1}^5\mathcal M_k^\text{D}$.
\end{theorem}

Theorem \ref{thm:robustness-direct} establishes the multiple robustness property of the proposed direct-effect estimator. Similar to Theorem \ref{thm:mediated-robustness}, the estimator remains consistent provided that the models for $\mu_{\hat\eta_A}$ are correctly specified and at least one of the five nuisance-model combinations in $\mathcal M_{\text{union}}^\text{D}$ is correctly specified. In addition, if $\mu_{\hat\eta_A}$ is correctly specified, $\mathcal M_{\text{union}}^\text{D}$ implies that $\cov(A,M\mid X,R=1)$ should be estimated consistently. Moreover, $\mathcal M_3^D$ or $\mathcal M_5^D$ implicitly requires $\cov(\tilde{r}(M,X), M\mid X,R=1)$ to be estimated consistently. In contrast, none of the five model combinations requires $\cov(Y,M\mid X,R=0)$ to be estimated consistently. This multiple robustness property reduces the reliance on correct specification of all nuisance models and enhances the practical applicability of the proposed estimator. Similar to the mediated-effect estimator in Section \ref{sec:direct-effect-para}, we can apply the sandwich estimator or nonparametric bootstrap for variance estimation in practice. 

The nuisance-model conditions in Theorem \ref{thm:robustness-direct} are stated in terms of several nuisance functions. The following proposition gives a sufficient condition based on the observed-data distributions under which these conditions are automatically satisfied.

\begin{proposition}\label{prop:multiply-robust-direct-effect}
    Suppose that the distributions $p(A,M\mid X,R=1)$ and $p(M\mid X,R=0)$ are known or correctly specified, then the estimator $\hat{\theta}^{\text{D}}$ is a consistent and asymptotically normal estimator of $\theta^{\text{D}}$ under standard regularity conditions if either $\{\omega^{\text{D}}(Z,X), \pi(X)\}$ or $\tilde{r}(M,X)$ is correctly specified.
\end{proposition}

Next, we construct similar cross-fitting method in Section \ref{sec:direct-effect-cf}. Let $\mathcal I_l$ denote the $l$th fold, and let $\hat{\Delta}^{\text{D}}_{-l}$ and $\hat q_{-l}$ be estimated using observations outside this fold. The cross-fitted estimator is defined as
\begin{align}\label{eqn:cross-fitted-direct}
    \hat{\theta}^{\text{D}}_{\text{cf}}
    =\frac{1}{L}\sum_{l=1}^L
    \mathbb P_{n_l}\{\hat\psi^{\text{D}}_{-l}(O)\},
\end{align}
where
\begin{align*}
    \hat\psi^D_{-l}(O) &=\frac{1-R_i}{\hat q_{-l}}\hat\theta^{\text{D}}_{-l}(X_i) +\frac{1-R_i}{\hat q_{-l}}\hat\omega^{\text{D}}_{-l}(Z_i,X_i)\big\{Y_i-\hat{\tilde{r}}_{-l}(M_i,X_i)\big\}
         + \frac{1-R_i}{\hat q_{-l}}\frac{\hat\eta_{Y,-l}(Y_i,M_i,X_i,R_i)-\hat\mu_{{\hat\eta_{Y,-l},-l}}(X_i)}{\hat\mu_{{\hat\eta_{A,-l},-l}}(X_i)}\\
       &~~~~~-\frac{R_i}{\hat q_{-l}}\frac{1-\hat\pi_{-l}(X_i)}{\hat\pi_{-l}(X_i)}\frac{1}{\hat\mu_{\hat\eta_{A,-l},-l}(X_i)}\Big[\hat\theta^{\text{D}}_{-l}(X_i)\Big\{\hat\eta_{A,-l}(A_i,M_i,X_i,R_i)-\hat\mu_{\hat\eta_{A,-l},-l}(X_i)\Big\}\\
       &~~~~~~~~~~~~~~~~~~~~~~~~~~~~~~~~~~~~~~~~~~~~~~~~~~~~+\hat\eta_{\hat{\tilde{r}}_{-l},-l}(M_i,X_i,R_i)-\hat\mu_{\hat\eta_{\hat{\tilde{r}}_{-l},-l},-l}(X_i)\Big].
\end{align*}
The following theorem states the asymptotic result for the cross-fitted estimator.
\begin{theorem}\label{thm:double-learning-direct}
    Suppose the following conditions hold:
    \begin{itemize}
        \item[(i)] 
        \begin{align*}
            &\Vert \pi(X)-\hat{\pi}_{-l}(X)\Vert_2=o_\mathbb{P}(1),\quad
            \Vert e(X)-\hat e_{-l}(X)\Vert_2=o_\mathbb{P}(1),\\
            &\Vert \omega^{\text{D}}(Z,X)-\hat{\omega}^{\text{D}}_{-l}(Z,X)\Vert_2=o_\mathbb{P}(1),\quad
            \Vert \tilde r(M,X)-\hat{\tilde r}_{-l}(M,X)\Vert_2=o_\mathbb{P}(1),\\
            &\Vert \mu_Y(X)-\hat{\mu}_{Y,-l}(X)\Vert_2=o_\mathbb{P}(1),\quad
            \Vert \mu_M(X,R)-\hat{\mu}_{M,-l}(X,R)\Vert_2=o_\mathbb{P}(1),\\
            &\Vert \mu_{\hat{\tilde{r}}_{-l} }(X)-\hat{\mu}_{\hat{\tilde{r}}_{-l},-l}(X)\Vert_2=o_\mathbb{P}(1),\quad
            \Vert \mu_{\hat{\eta}_{Y,-l}}(X)-\hat{\mu}_{\hat{\eta}_{Y,-l},-l}(X)\Vert_2=o_\mathbb{P}(1),\\
            &\Vert \mu_{\hat{\eta}_{A,-l}}(X)-\hat{\mu}_{\hat{\eta}_{A,-l},-l}(X)\Vert_2=o_\mathbb{P}(1),\quad
            \Vert \mu_{\hat\eta_{\hat{\tilde{r}}_{-l},-l}}(X)-\hat{\mu}_{\hat{\eta}_{\hat{\tilde{r}}_{-l},-l},-l}(X)\Vert_2=o_\mathbb{P}(1).
        \end{align*}
        \item[(ii)] Positivity and boundedness conditions: there exists constants $\delta, B >0$ such that $\delta<\{q,\hat{q}_{-l},\pi(X),\hat\pi_{-l}(X)\} <1-\delta$ and $\{|\mu_{\eta_A}(X)|, |\hat\mu_{\hat\eta_A}(X)|\}>B$; assume  $\max_l\Vert\hat{\theta}^D_{-l}\Vert_{\infty}=O_p(1)$.
        \item[(iii)] Rate conditions for second-order remainder terms:
        \begin{align*}
            &\Vert\mu_M(X,1)-\hat{\mu}_{M,-l}(X,1)\Vert_2\Big(\Vert e(X)-\hat{e}_{-l}(X)\Vert_2+\Vert\hat{\mu}_{\hat{\tilde{r}}_{-l},-l}(X)-\mu_{\hat{\tilde{r}}_{-l}}(X)\Vert_2\Big)=o_{\mathbb P}(n^{-1/2});\\
            &\Vert\mu_{\eta_A}(X)-\hat{\mu}_{\hat{\eta}_{A,-l},-l}(X)\Vert_2\Big(\Vert\mu_{\hat{\eta}_{Y,-l}}(X)-\hat\mu_{\hat\eta_{Y,-l},-l}(X)\Vert_2 + \Vert\mu_{\hat{\eta}_{A,-l}}(X)-\hat{\mu}_{\hat{\eta}_{A,-l},-l}(X)\Vert_2\\
            &~~~~~~~~~~~~~~~~~~~~~~~~~~~~~~~~~~~~~+\Vert\mu_{\hat\eta_{\hat{\tilde{r}}_{-l}},-l}(X)-\hat\mu_{\hat\eta_{\hat{\tilde{r}}_{-l},-l},-l}(X)\Vert_2\Big)= o_{\mathbb P}(n^{-1/2});\\
            &\Vert\pi(X)-\hat{\pi}_{-l}(X)\Vert_2\Big(\Vert\mu_{\hat{\eta}_{\hat{\tilde{r}}_{-l},-l}}(X)-\hat{\mu}_{\hat{\eta}_{\hat{\tilde{r}}_{-l},-l},-l}(X)\Vert_2+\Vert\mu_{\hat{\eta}_{A,-l}}(X)-\hat{\mu}_{\hat{\eta}_{A,-l},-l}(X)\Vert_2\Big)= o_{\mathbb P}(n^{-1/2});\\
            &\Vert\mu_M(X,0)-\hat{\mu}_{M,-l}(X,0)\Vert_2 \Vert\mu_Y(X)-\hat{\mu}_{Y,-l}(X)\Vert_2= o_{\mathbb P}(n^{-1/2});\\
            &\Vert\hat{\omega}^\text{D}_{-l}(Z,X)-\omega^\text{D}(Z,X)\Vert_2\Vert\hat{\tilde{r}}_{-l}(M,X)-\tilde{r}(M,X)\Vert_2= o_{\mathbb P}(n^{-1/2}).
        \end{align*}
        \item [(iv)] $\max_{1\leq l
        \leq L, r\in\{0,1\}}\Vert\hat\psi_{-l}^D-\psi^D\Vert_{L_2(P_r)} = o_p(1), E[\{\varphi^D(O)\}^2]<\infty, P_r = P(·\mid R=r)$ 
    \end{itemize}
    Then $\hat{\theta}^{\text{D}}_{\text{cf}}$ is $\sqrt n$-consistent and asymptotically normal, and satisfies
    \begin{align*}
        \sqrt n\big(\hat{\theta}^{\text{D}}_{\text{cf}}-\theta^{\text{D}}\big)
        =
        \frac{1}{\sqrt{n}}\sum_{i=1}^n\varphi^{\text{D}}(O_i)
        +o_p(1).
    \end{align*}
\end{theorem}

According to Theorem \ref{thm:double-learning-direct}, the influence function can be used to estimate the asymptotic variance and construct confidence intervals. Specifically, for each fold $l$, define
\begin{align*}
    (\hat{\sigma}^{\text{D}}_l)^2
    =
    \mathbb P_{n_l}\bigg[
    \big\{\hat\varphi^{\text{D}}_{-l}(O)\big\}^2
    \bigg],~~ \hat{\varphi}^D_{-l}(O) =\hat\psi^D_{-l}(O)-(1-R)\hat{\theta}^D_{cf}/\hat{q}_{-l}
\end{align*}
and estimate the variance by
\begin{align*}
    (\hat{\sigma}^{\text{D}})^2
    =
    \frac{1}{L}\sum_{l=1}^L(\hat{\sigma}^{\text{D}}_l)^2.
\end{align*}
Therefore, similar to the confidence interval for mediated-effect, a $100(1-\alpha)\%$ confidence interval for $\theta^{\text{D}}$ can be constructed as
\begin{align*}
    \theta^{\text{D}}
    \in
    \big[
    \hat{\theta}^{\text{D}}_{\text{cf}}-z_{1-\alpha/2}\frac{\hat{\sigma}^{\text{D}}}{\sqrt{n}},
    \hat{\theta}^{\text{D}}_{\text{cf}}+z_{1-\alpha/2}\frac{\hat{\sigma}^{\text{D}}}{\sqrt{n}}
    \big].
\end{align*}

\section{Simulation studies}\label{sec:Simulation}
\label{sec:simulation-studies}

In this section, we conduct simulation studies to evaluate the finite-sample performance of the proposed estimators of the mediated effect $\theta^M$ and the direct effect $\theta^D$. We consider settings without and with unmeasured confounding and assess sensitivity to misspecification of the nuisance models. We also include the surrogate-index influence-function estimator of \citet{athey2025surrogate}. This method relies on the surrogacy assumption, which requires the long-term outcome to be independent of treatment conditional on the short-term outcome and covariates, ruling out a direct treatment effect beyond the pathway through the short-term outcome. Both simulation settings include a nonzero direct effect and therefore violate this assumption. We include Athey as a benchmark to examine its performance under this violation. For the direct-effect comparison in the setting without unmeasured confounding, we use the fixed value zero implied by the no-direct-effect restriction rather than a separately estimated direct effect.

\subsection{Simulation without unmeasured confounding}
\label{sec:binary-simulation-without-unmeasured-confounding}

Baseline covariates $X=(X_1,X_2)$ are independently generated from $\operatorname{Unif}(-0.5,0.5)$. The sampling indicator $R$, treatment $A$, instrumental variable $Z$, short-term outcome $M$, and long-term outcome $Y$ are generated according to
\begin{align*}
R\mid X
&\sim \operatorname{Bernoulli}\!\left\{
\operatorname{expit}(0.7X_1-0.7X_2)
\right\},\\
A\mid X
&\sim \operatorname{Bernoulli}\!\left\{
\operatorname{expit}(0.7X_1+0.7X_2)
\right\},\\
Z\mid X
&\sim \operatorname{Bernoulli}\!\left\{
\operatorname{expit}(0.7X_1-0.7X_2)
\right\},\\
M\mid A,Z,X
&\sim \operatorname{Bernoulli}\!\left(
0.10+0.10X_1-0.10X_2+0.40A+0.40Z
\right),\\
Y\mid A,M,X
&\sim N\!\left(
5A+25M+2X_1-2X_2+2X_1X_2,\,1
\right).
\end{align*}
where $\operatorname{expit}(u)=\{1+\exp(-u)\}^{-1}$. To mimic the setting discussed in this paper, only $(X,M,Z,Y)$ are observed in the target sample ($R=0$), whereas only $(X,M,A)$ are observed in the auxiliary sample ($R=1$). The same data-generating mechanism is used for both effect analyses, under which the true mediated and direct effects are $\theta^M=0.40\times25=10$ and $\theta^D=5$, respectively. We use five-fold cross-fitting, with folds formed separately within each sample.

For the mediated effect, we compare the proposed estimator $\hat\theta^M_{\mathrm{cf}}$ with the cross-fitted plug-in estimators based on Theorems~\ref{thm:identification-mediated-effect} and~\ref{thm:identification-mediated-weight}, together with Athey. We evaluate their performance under the three model configurations $\mathcal M_1^M$, $\mathcal M_2^M$, and $\mathcal M_3^M$ defined in the multiple-robustness result, together with $\mathcal M_0^M$, in which all nuisance models are correctly specified, and $\mathcal M_4^M$, in which all nuisance models are misspecified. In each of the three robustness configurations, the nuisance models required by that configuration are specified correctly, while the remaining nuisance models are misspecified. For Athey, only the working models shared with our procedure follow the corresponding correct or misspecified setting.

Table~\ref{tab:sim-binary-mediated} summarizes bias, bootstrap standard deviation (SD), and 95\% percentile-bootstrap coverage probability (CP) over 500 independent replications for $n=2000,5000,10000$, using 200 bootstrap samples in each replication. The proposed estimator exhibits small bias across $\mathcal M_0^M$--$\mathcal M_3^M$ at the largest sample size, with bias 0.01 and coverage probabilities between 93.4\% and 94.2\%. Its SD decreases as the sample size increases. When all nuisance models are misspecified under $\mathcal M_4^M$, its bias remains 0.24 and coverage is 87.6\% at $n=10000$. The plug-in estimator based on Theorem~\ref{thm:identification-mediated-effect} performs well under $\mathcal M_0^M$--$\mathcal M_2^M$, but has bias 0.24 under $\mathcal M_3^M$ and $\mathcal M_4^M$. The estimator based on Theorem~\ref{thm:identification-mediated-weight} performs well under $\mathcal M_0^M$ and $\mathcal M_3^M$, but retains bias 0.25 when its required nuisance models are misspecified. Athey exhibits persistent bias relative to the mediated effect. At $n=10000$, its bias is approximately 0.82 and its coverage ranges from 37.8\% to 40.2\%. This behavior is consistent with the violation of surrogacy caused by the nonzero direct effect $\theta^D=5$.

\begin{table}[!t]
    \captionsetup{font=small}
    \caption{Bias, bootstrap standard deviation (SD), and 95\% coverage probability (CP) of the estimators of the mediated effect $\theta^M$ for $n=2000,5000,10000$ under the data-generating mechanism without unmeasured $M$--$Y$ confounding. All values have been multiplied by $100$. Here, $\mathcal M_0^M$ denotes the scenario in which all nuisance models are correctly specified, and $\mathcal M_4^M$ denotes the scenario in which all nuisance models are misspecified.}
    \label{tab:sim-binary-mediated}
    \centering
    \begin{threeparttable}
        \renewcommand{\arraystretch}{1.05}
        \resizebox{0.98\columnwidth}{!}{
            \begin{tabular}{ccccccccccccccccc}
                \toprule
                \multirow{2}{*}{Scenario}
                & & \multicolumn{3}{c}{Theorem~\ref{thm:identification-mediated-effect}}
                & & \multicolumn{3}{c}{Theorem~\ref{thm:identification-mediated-weight}}
                & & \multicolumn{3}{c}{$\hat\theta^M_{\mathrm{cf}}$}
                & & \multicolumn{3}{c}{Athey} \\
                \cmidrule(lr){3-5}
                \cmidrule(lr){7-9}
                \cmidrule(lr){11-13}
                \cmidrule(lr){15-17}
                & & 2000 & 5000 & 10000
                & & 2000 & 5000 & 10000
                & & 2000 & 5000 & 10000
                & & 2000 & 5000 & 10000 \\
                \midrule

                & & \multicolumn{15}{c}{Bias} \\
                $\mathcal M_0^M$ & & -10 & -3 & -2
                & & 14 & 6 & 3
                & & 2 & 3 & 1
                & & 83 & 82 & 82 \\
                $\mathcal M_1^M$ & & -10 & -3 & -2
                & & 33 & 27 & 25
                & & 1 & 2 & 1
                & & 83 & 82 & 82 \\
                $\mathcal M_2^M$ & & 1 & 6 & 9
                & & 33 & 27 & 25
                & & 2 & 2 & 1
                & & 83 & 82 & 82 \\
                $\mathcal M_3^M$ & & 24 & 24 & 24
                & & 14 & 6 & 3
                & & 1 & 2 & 1
                & & 83 & 82 & 82 \\
                $\mathcal M_4^M$ & & 24 & 24 & 24
                & & 33 & 27 & 25
                & & 25 & 24 & 24
                & & 83 & 82 & 82 \\
                \addlinespace[1mm]

                & & \multicolumn{15}{c}{SD} \\
                $\mathcal M_0^M$ & & 92 & 51 & 35
                & & 78 & 48 & 34
                & & 96 & 51 & 35
                & & 79 & 49 & 35 \\
                $\mathcal M_1^M$ & & 92 & 51 & 35
                & & 77 & 48 & 34
                & & 95 & 51 & 35
                & & 79 & 49 & 35 \\
                $\mathcal M_2^M$ & & 88 & 50 & 34
                & & 77 & 48 & 34
                & & 94 & 51 & 35
                & & 79 & 49 & 35 \\
                $\mathcal M_3^M$ & & 76 & 48 & 34
                & & 78 & 48 & 34
                & & 78 & 49 & 35
                & & 79 & 49 & 35 \\
                $\mathcal M_4^M$ & & 76 & 48 & 34
                & & 77 & 48 & 34
                & & 76 & 48 & 34
                & & 79 & 49 & 35 \\
                \addlinespace[1mm]

                & & \multicolumn{15}{c}{CP} \\
                $\mathcal M_0^M$ & & 97.2 & 96.0 & 93.6
                & & 95.2 & 95.4 & 93.6
                & & 97.8 & 96.0 & 93.4
                & & 83.0 & 64.8 & 38.0 \\
                $\mathcal M_1^M$ & & 97.2 & 96.0 & 93.6
                & & 92.4 & 93.0 & 86.6
                & & 97.8 & 96.2 & 93.4
                & & 83.4 & 64.0 & 40.2 \\
                $\mathcal M_2^M$ & & 97.4 & 96.2 & 93.8
                & & 92.4 & 93.0 & 86.6
                & & 98.0 & 96.0 & 94.2
                & & 83.0 & 65.0 & 37.8 \\
                $\mathcal M_3^M$ & & 93.8 & 93.0 & 87.6
                & & 95.2 & 95.4 & 93.6
                & & 95.2 & 95.2 & 93.6
                & & 83.0 & 64.8 & 38.0 \\
                $\mathcal M_4^M$ & & 93.8 & 93.0 & 87.6
                & & 92.4 & 93.0 & 86.6
                & & 94.0 & 93.4 & 87.6
                & & 83.4 & 64.0 & 40.2 \\
                \addlinespace[1mm]
                \bottomrule
            \end{tabular}
        }
    \end{threeparttable}
\end{table}

For the direct effect, we compare $\hat\theta^D_{\mathrm{cf}}$ with the cross-fitted plug-in estimators based on Theorems~\ref{thm:identification-ATE} and~\ref{thm:alternative-identification-directed-effect}, together with the fixed-zero Athey benchmark. We evaluate their performance under the five model configurations $\mathcal M_j^D$, $j=1,\ldots,5$, defined in the direct-effect robustness result, together with the all-correct configuration $\mathcal M_0^D$ and the all-misspecified configuration $\mathcal M_6^D$. For each robustness configuration, the nuisance models required by that configuration and the complete model for $\mu_{\hat\eta_A}$ are specified correctly, while the remaining nuisance models are misspecified. Under $\mathcal M_6^D$, the model for $\mu_{\hat\eta_A}$ is also misspecified.

Table~\ref{tab:sim-binary-direct} summarizes bias, SD, and 95\% CP over 500 independent replications for $n=2000,5000,10000$. Across $\mathcal M_0^D$--$\mathcal M_5^D$ at $n=10000$, the proposed estimator has absolute bias no greater than 0.03 and coverage probabilities between 92.4\% and 94.8\%. Its bootstrap SD decreases with sample size and ranges from 0.49 to 0.65 at $n=10000$. The two plug-in estimators show greater sensitivity to misspecification. Under $\mathcal M_1^D$ at $n=10000$, the estimator based on Theorem~\ref{thm:identification-ATE} has bias $-2.72$ and coverage 0.4\%. Under $\mathcal M_5^D$, the estimator based on Theorem~\ref{thm:alternative-identification-directed-effect} has bias $-5.70$ and coverage 0.4\%. The proposed estimator is less sensitive across these configurations, but this protection does not extend to $\mathcal M_6^D$, where its bias is $-0.83$ and coverage is 58.8\% at $n=10000$. The fixed-zero Athey benchmark has bias $-5$ and zero SD and CP at every sample size and in every configuration. These entries follow directly from imposing a zero direct effect when the true direct effect is 5, rather than from Monte Carlo estimation of a separate direct-effect estimator.

\begin{table}[!t]
    \captionsetup{font=small}
    \caption{Bias, bootstrap standard deviation (SD), and 95\% coverage probability (CP) of the estimators of the direct effect $\theta^D$ for $n=2000,5000,10000$ under the data-generating mechanism without unmeasured $M$--$Y$ confounding. All values have been multiplied by $100$. Here, $\mathcal M_0^D$ denotes the scenario in which all nuisance models are correctly specified, and $\mathcal M_6^D$ denotes the scenario in which all nuisance models are misspecified.}
    \label{tab:sim-binary-direct}
    \centering
    \begin{threeparttable}
        \renewcommand{\arraystretch}{1.05}
        \resizebox{0.98\columnwidth}{!}{
            \begin{tabular}{ccccccccccccccccc}
                \toprule
                \multirow{2}{*}{Scenario}
                & & \multicolumn{3}{c}{Theorem~\ref{thm:identification-ATE}}
                & & \multicolumn{3}{c}{Theorem~\ref{thm:alternative-identification-directed-effect}}
                & & \multicolumn{3}{c}{$\hat\theta^D_{\mathrm{cf}}$}
                & & \multicolumn{3}{c}{Athey} \\
                \cmidrule(lr){3-5}
                \cmidrule(lr){7-9}
                \cmidrule(lr){11-13}
                \cmidrule(lr){15-17}
                & & 2000 & 5000 & 10000
                & & 2000 & 5000 & 10000
                & & 2000 & 5000 & 10000
                & & 2000 & 5000 & 10000 \\
                \midrule

                & & \multicolumn{15}{c}{Bias} \\
                $\mathcal M_0^D$ & & 6 & 0 & 6
                & & -30 & -13 & -3
                & & -5 & -4 & 3
                & & -500 & -500 & -500 \\
                $\mathcal M_1^D$ & & -274 & -275 & -272
                & & -138 & -135 & -133
                & & 0 & -2 & 2
                & & -500 & -500 & -500 \\
                $\mathcal M_2^D$ & & -128 & -132 & -132
                & & 70 & 76 & 86
                & & -2 & -3 & 1
                & & -500 & -500 & -500 \\
                $\mathcal M_3^D$ & & -124 & -131 & -131
                & & -291 & -283 & -270
                & & -2 & -3 & 0
                & & -500 & -500 & -500 \\
                $\mathcal M_4^D$ & & -134 & -136 & -131
                & & -118 & -82 & -58
                & & -6 & -5 & 3
                & & -500 & -500 & -500 \\
                $\mathcal M_5^D$ & & -128 & -134 & -129
                & & -638 & -600 & -570
                & & -6 & -6 & 2
                & & -500 & -500 & -500 \\
                $\mathcal M_6^D$ & & -216 & -218 & -219
                & & -377 & -373 & -366
                & & -79 & -82 & -83
                & & -500 & -500 & -500 \\
                \addlinespace[1mm]

                & & \multicolumn{15}{c}{SD} \\
                $\mathcal M_0^D$ & & 167 & 94 & 64
                & & 196 & 91 & 58
                & & 189 & 96 & 65
                & & 0 & 0 & 0 \\
                $\mathcal M_1^D$ & & 121 & 71 & 49
                & & 187 & 84 & 53
                & & 128 & 73 & 51
                & & 0 & 0 & 0 \\
                $\mathcal M_2^D$ & & 120 & 70 & 48
                & & 273 & 161 & 112
                & & 125 & 71 & 49
                & & 0 & 0 & 0 \\
                $\mathcal M_3^D$ & & 120 & 69 & 48
                & & 252 & 149 & 104
                & & 128 & 71 & 49
                & & 0 & 0 & 0 \\
                $\mathcal M_4^D$ & & 154 & 88 & 61
                & & 296 & 175 & 122
                & & 164 & 93 & 64
                & & 0 & 0 & 0 \\
                $\mathcal M_5^D$ & & 161 & 91 & 63
                & & 302 & 179 & 125
                & & 174 & 94 & 64
                & & 0 & 0 & 0 \\
                $\mathcal M_6^D$ & & 102 & 61 & 43
                & & 201 & 125 & 88
                & & 104 & 63 & 44
                & & 0 & 0 & 0 \\
                \addlinespace[1mm]

                & & \multicolumn{15}{c}{CP} \\
                $\mathcal M_0^D$ & & 96.0 & 97.4 & 92.6
                & & 96.8 & 96.8 & 94.8
                & & 96.8 & 98.0 & 92.8
                & & 0.0 & 0.0 & 0.0 \\
                $\mathcal M_1^D$ & & 45.0 & 4.8 & 0.4
                & & 89.2 & 66.6 & 33.8
                & & 95.6 & 97.0 & 94.6
                & & 0.0 & 0.0 & 0.0 \\
                $\mathcal M_2^D$ & & 79.8 & 58.8 & 27.2
                & & 95.0 & 90.8 & 88.8
                & & 95.6 & 96.4 & 94.6
                & & 0.0 & 0.0 & 0.0 \\
                $\mathcal M_3^D$ & & 81.6 & 58.2 & 28.6
                & & 79.0 & 54.2 & 31.2
                & & 95.8 & 96.8 & 94.8
                & & 0.0 & 0.0 & 0.0 \\
                $\mathcal M_4^D$ & & 87.0 & 68.2 & 47.2
                & & 90.0 & 91.4 & 89.2
                & & 96.2 & 97.8 & 92.8
                & & 0.0 & 0.0 & 0.0 \\
                $\mathcal M_5^D$ & & 90.4 & 72.0 & 50.2
                & & 33.2 & 7.4 & 0.4
                & & 96.0 & 97.4 & 92.4
                & & 0.0 & 0.0 & 0.0 \\
                $\mathcal M_6^D$ & & 50.6 & 10.6 & 0.8
                & & 53.6 & 14.8 & 1.6
                & & 85.2 & 75.6 & 58.8
                & & 0.0 & 0.0 & 0.0 \\
                \addlinespace[1mm]
                \bottomrule
            \end{tabular}
        }
    \end{threeparttable}
\end{table}

\subsection{Simulation with unmeasured mediator--outcome confounding}
\label{sec:binary-simulation-with-unmeasured-confounding}

We next consider another simulation with unmeasured confounding between $M$ and $Y$. We focus on the mediated effect because its identification framework allows this type of unmeasured confounding, provided that the instrumental-variable conditions hold. Consequently, the direct-effect estimators are not evaluated here.

We independently generate $X_1$, $X_2$, and $U$ from $\operatorname{Unif}(-0.5,0.5)$. The remaining variables are generated according to
\begin{align*}
R\mid X
&\sim \operatorname{Bernoulli}\!\left\{
\operatorname{expit}(0.7X_1-0.7X_2)
\right\},\\
A\mid X
&\sim \operatorname{Bernoulli}\!\left\{
\operatorname{expit}(0.7X_1+0.7X_2)
\right\},\\
Z\mid X
&\sim \operatorname{Bernoulli}\!\left\{
\operatorname{expit}(0.7X_1-0.7X_2)
\right\},\\
M\mid A,Z,X,U
&\sim \operatorname{Bernoulli}\!\left(
0.20+0.10X_1-0.10X_2+0.25A+0.25Z+0.20U
\right),\\
Y\mid A,M,X,U
&\sim N\!\left(
5A+40M+2X_1-2X_2+2X_1X_2+2U,\,1
\right).
\end{align*}
Here, $U$ is an unmeasured common cause of $M$ and $Y$ and is not available for estimation. Because $Z$ is generated independently of $U$ conditional on $X$, it remains a valid instrument for the short-term outcome. To mimic the setting discussed in this paper, only $(X,M,Z,Y)$ are observed when $R=0$, whereas only $(X,M,A)$ are observed when $R=1$. The true mediated effect remains $\theta^M=0.25\times40=10$. As in the preceding simulation, we use five-fold cross-fitting. We compare the proposed estimator $\hat\theta^M_{\mathrm{cf}}$ with the plug-in estimators based on Theorems~\ref{thm:identification-mediated-effect} and~\ref{thm:identification-mediated-weight}, together with Athey. We retain the same working-model configurations $\mathcal M_0^M$--$\mathcal M_4^M$ and use the same sample sizes, 500 independent replications, and 200 bootstrap samples per replication.

Table~\ref{tab:sim-binary-mediated-u} summarizes the results. At $n=10000$, the proposed estimator has bias 0.01 throughout $\mathcal M_0^M$--$\mathcal M_3^M$, with coverage probabilities between 94.4\% and 94.8\%. Its bootstrap SD decreases to approximately 0.58. Under $\mathcal M_4^M$, its bias remains 0.22 and coverage is 90.8\%. The estimator based on Theorem~\ref{thm:identification-mediated-effect} has small bias under $\mathcal M_0^M$--$\mathcal M_2^M$ but retains bias 0.22 under $\mathcal M_3^M$ and $\mathcal M_4^M$. The estimator based on Theorem~\ref{thm:identification-mediated-weight} performs well under $\mathcal M_0^M$ and $\mathcal M_3^M$, with bias 0.05 and coverage 94.2\% at $n=10000$, whereas its bias is 0.26 in the remaining misspecified configurations. Athey retains nonvanishing bias of approximately 0.35 and coverage between 88.8\% and 89.4\% at $n=10000$. Although this bias is numerically smaller than in the preceding experiment, the surrogacy condition remains violated; the difference reflects the particular data-generating mechanism rather than restoration of identification.

\begin{table}[t]
    \captionsetup{font=small}
    \caption{Bias, bootstrap standard deviation (SD), and 95\% coverage probability (CP) of the estimators of the mediated effect $\theta^M$ for $n=2000,5000,10000$ when an unobserved variable $U$ confounds the mediator--outcome relationship. All values have been multiplied by $100$. Here, $\mathcal M_0^M$ denotes the scenario in which all nuisance models are correctly specified, and $\mathcal M_4^M$ denotes the scenario in which all nuisance models are misspecified.}
    \label{tab:sim-binary-mediated-u}
    \centering
    \begin{threeparttable}
        \renewcommand{\arraystretch}{1.05}
        \resizebox{0.98\columnwidth}{!}{
            \begin{tabular}{ccccccccccccccccc}
                \toprule
                \multirow{2}{*}{Scenario}
                & & \multicolumn{3}{c}{Theorem~\ref{thm:identification-mediated-effect}}
                & & \multicolumn{3}{c}{Theorem~\ref{thm:identification-mediated-weight}}
                & & \multicolumn{3}{c}{$\hat\theta^M_{\mathrm{cf}}$}
                & & \multicolumn{3}{c}{Athey} \\
                \cmidrule(lr){3-5}
                \cmidrule(lr){7-9}
                \cmidrule(lr){11-13}
                \cmidrule(lr){15-17}
                & & 2000 & 5000 & 10000
                & & 2000 & 5000 & 10000
                & & 2000 & 5000 & 10000
                & & 2000 & 5000 & 10000 \\
                \midrule

                & & \multicolumn{15}{c}{Bias} \\
                $\mathcal M_0^M$ & & -11 & -2 & -2
                & & 23 & 12 & 5
                & & -7 & 3 & 1
                & & 29 & 37 & 35 \\
                $\mathcal M_1^M$ & & -11 & -2 & -2
                & & 42 & 33 & 26
                & & -8 & 3 & 1
                & & 31 & 37 & 35 \\
                $\mathcal M_2^M$ & & 2 & 7 & 7
                & & 42 & 33 & 26
                & & -8 & 2 & 1
                & & 29 & 37 & 35 \\
                $\mathcal M_3^M$ & & 19 & 24 & 22
                & & 23 & 12 & 5
                & & -5 & 1 & 1
                & & 29 & 37 & 35 \\
                $\mathcal M_4^M$ & & 19 & 24 & 22
                & & 42 & 33 & 26
                & & 20 & 25 & 22
                & & 31 & 37 & 35 \\
                \addlinespace[1mm]

                & & \multicolumn{15}{c}{SD} \\
                $\mathcal M_0^M$ & & 147 & 86 & 58
                & & 134 & 80 & 56
                & & 159 & 87 & 59
                & & 127 & 80 & 57 \\
                $\mathcal M_1^M$ & & 147 & 86 & 58
                & & 130 & 81 & 57
                & & 156 & 87 & 59
                & & 126 & 80 & 57 \\
                $\mathcal M_2^M$ & & 138 & 82 & 57
                & & 130 & 81 & 57
                & & 153 & 86 & 58
                & & 127 & 80 & 57 \\
                $\mathcal M_3^M$ & & 126 & 80 & 56
                & & 134 & 80 & 56
                & & 129 & 81 & 57
                & & 127 & 80 & 57 \\
                $\mathcal M_4^M$ & & 126 & 80 & 56
                & & 130 & 81 & 57
                & & 126 & 80 & 56
                & & 126 & 80 & 57 \\
                \addlinespace[1mm]

                & & \multicolumn{15}{c}{CP} \\
                $\mathcal M_0^M$ & & 97.4 & 96.4 & 94.4
                & & 95.6 & 95.4 & 94.2
                & & 98.0 & 97.8 & 94.4
                & & 93.0 & 92.6 & 89.4 \\
                $\mathcal M_1^M$ & & 97.4 & 96.4 & 94.4
                & & 92.8 & 94.2 & 90.8
                & & 98.4 & 97.0 & 94.6
                & & 92.6 & 93.0 & 89.2 \\
                $\mathcal M_2^M$ & & 97.0 & 97.0 & 93.4
                & & 92.8 & 94.2 & 90.8
                & & 98.0 & 97.4 & 94.8
                & & 93.4 & 93.0 & 88.8 \\
                $\mathcal M_3^M$ & & 93.2 & 94.2 & 91.0
                & & 95.6 & 95.4 & 94.2
                & & 95.6 & 95.8 & 94.8
                & & 93.0 & 92.6 & 89.4 \\
                $\mathcal M_4^M$ & & 93.2 & 94.2 & 91.0
                & & 92.8 & 94.2 & 90.8
                & & 93.2 & 94.4 & 90.8
                & & 92.6 & 93.0 & 89.2 \\
                \addlinespace[1mm]
                \bottomrule
            \end{tabular}
        }
    \end{threeparttable}
\end{table}

\section{Application to the Canadian Project STAR}\label{sec:application}

We estimate the mediated effect of a merit scholarship offer on first-year
students' fall grades through sign-up for academic support. We use public
data from Project STAR, a randomized study of 1,656 first-year students at a
Canadian university by \citet{angrist2009incentives}, available from the
\href{https://economics.mit.edu/sites/default/files/publications/STARdatapost.zip}{MIT Angrist Data Archive}.
The researchers randomly assigned students to groups with different
opportunities to earn a scholarship and enroll in academic support and
found that women offered both opportunities earned higher fall grades
than those in the control group. The study also found that students offered academic support were more likely
to sign up if they also received a scholarship offer. These findings led us to ask whether the
scholarship offer's effect on fall grades was mainly determined by whether
students signed up for the academic support program.

Let \(A=1\) if a student was offered the opportunity to earn a merit
scholarship by reaching a specified GPA target, and \(A=0\) otherwise.
Let \(Z=1\) if the student was offered STAR academic support and \(Z=0\)
otherwise. Let \(M=1\) if the student signed up for STAR's academic
support program and \(M=0\) otherwise.
The outcome \(Y\) is the student's credit-weighted average grade for
the fall term, which we use to measure academic performance.
Only students with a support offer (\(Z=1\)) could sign up for the program
(\(M=1\)). Program sign-up \(M\) can be seen as a short-term outcome that
captures an early decision before fall grades \(Y\) are recorded.
Students who signed up (\(M=1\)) could meet with trained upper-year peer
advisors for guidance on studying and adjusting to university. They could
also attend weekly study groups in selected first-year courses to develop
skills such as note-taking and exam preparation.
To apply our method, we assume that missingness is completely at random and
start with 1,278 complete records for women and men. We randomly subsample
the trial arms to make \(A,Z\) approximately independent while keeping the
marginal distribution of \(Z\) nearly unchanged. This procedure leaves 1,079 students while approximately preserving the mediated effect in the original target population. The support-offer rate \(P(Z=1\mid A)\) is 23.180\% for \(A=0\)
and 23.137\% for \(A=1\). We randomly split these
1,079 students into 647 target and 432 auxiliary records. Both samples provide
\(X,M\). The proposed estimators use \(Z,Y\) in the target sample and \(A\)
in the auxiliary sample.

We use the support offer \(Z\) as an instrumental variable for program
sign-up \(M\) for three reasons. First, the support offer \(Z\) is strongly
related to program sign-up \(M\), since only students offered support
(\(Z=1\)) could sign up for the program (\(M=1\)). Second, the random
subsampling described above makes \(A\) and \(Z\) approximately independent.
The randomized support offer \(Z\) is also exogenous to students'
pre-assignment characteristics. Third, students could access STAR services
and receive contact from peer advisors only after signing up (\(M=1\)).
It is therefore reasonable to consider that the support offer \(Z\)
affects fall grades \(Y\) only through program sign-up \(M\), supporting
the exclusion assumption.
For these reasons, we treat \(Z\) as a valid instrumental variable for \(M\).

We estimate the mediated effect using the estimators in Theorems 1 and 2,
the multiply robust estimator, the Athey et al. surrogate-index estimator,
and a full-data mediated-effect estimator used as an oracle reference.
For binary \(M\) and \(Z\), the oracle reference is based on
\[
\theta_M^{\mathrm{FD}}
=E_X\!\left[
 \{E(M\mid A=1,X)-E(M\mid A=0,X)\}
 \frac{E(Y\mid Z=1,X)-E(Y\mid Z=0,X)}
      {E(M\mid Z=1,X)-E(M\mid Z=0,X)}
\right],
\]
The baseline covariates \(X\) are
high school GPA, age, English mother tongue, mother's college graduation,
living at home, intention to pursue a degree beyond a bachelor's degree,
and sex. The proposed and surrogate-index estimators use fivefold
cross-fitting by student. We use 500 bootstrap replicates.

\begin{table}[!ht]
  \centering
  \caption{Estimated effect of the merit scholarship offer on fall-term grades
  mediated by sign-up for academic support in the target sample.}
  \label{tab:star-results}
  \small
  \setlength{\tabcolsep}{4.5pt}
  \renewcommand{\arraystretch}{1.12}
  \begin{tabular*}{\linewidth}{@{\extracolsep{\fill}}lrrl@{}}
    \toprule
    Estimator & Point estimate & Standard error & 95\% confidence interval \\
    \midrule
    Oracle (full-data mediated effect) & \(0.119\) & 0.141 & \((-0.072,\,0.482)\) \\
    Theorem 1 & \(0.099\) & 0.158 & \((-0.151,\,0.469)\) \\
    Theorem 2 & \(1.161\) & 1.024 & \((-1.136,\,3.034)\) \\
    Multiply robust & \(0.145\) & 0.369 & \((-0.392,\,1.093)\) \\
    Athey et al.\ surrogate index & \(-0.136\) & 0.385 & \((-0.901,\,0.630)\) \\
    \bottomrule
  \end{tabular*}
\end{table}

The oracle, Theorem~1, and multiply robust estimators give similar
mediated-effect estimates of 0.119, 0.099, and 0.145, respectively, but
none is statistically significant. The Theorem~2 estimate is much larger,
at 1.161, with a standard error of 1.024. This discrepancy may reflect
nuisance-model misspecification, although sampling variability may also
contribute. The Athey et al. surrogate-index estimate is not statistically significant,
but its point estimate of \(-0.136\) has the opposite sign. The scholarship offer \(A\) can directly affect fall grades \(Y\):
students have a financial incentive to study harder to reach the GPA
requirement, even if they do not sign up for academic support (\(M=0\)).
This is a direct effect relative to program sign-up \(M\), because it
operates through effort outside the program. Such a pathway violates the
surrogacy condition required by the Athey method, so its estimate need not
recover the mediated effect. This violation explains the opposite sign.

\section{Conclusion}\label{sec:Conclusion}
This paper develops a data-fusion framework for estimating directed and mediated effects when treatment and long-term outcome information are observed in separate data sources. By using a shared short-term variable to link the two populations and an instrumental variable available in the target population, the proposed framework avoids requiring the short-term outcome variable to be a valid surrogate for the long-term outcome. Consequently, treatment can directly affect the long-term outcome. Under suitable transportability, instrumental-variable, completeness, and structural assumptions, we establish identification of the mediated and direct effects in the target population.

Building on these identification results, we develop influence-function-based estimators that integrate information across the two data sources. The proposed estimators possess multiple robustness properties: consistency is retained under several distinct combinations of correctly specified nuisance models, rather than requiring all nuisance functions to be estimated correctly. We also construct cross-fitted estimators that accommodate flexible machine-learning methods for nuisance estimation and establish their asymptotic normality under the appropriate convergence-rate condition.

\bibliographystyle{plainnat}
\bibliography{reference}

\newpage

\begin{center}
\textbf{\Large Supplementary Material for\\
``Causal Inference for Long-Term Effects from Separate Treatment and Outcome Data''\vspace{5mm}}

Jiapeng Liu and AmirEmad Ghassami

Department of Mathematics and Statistics, Boston University

\vspace{10mm}
\end{center}

\appendix
\section{Proofs}
\subsection{Proof of Theorem \ref{thm:identification-mediated-effect}}
\begin{proof}
     Without loss of generality, we assume that $E\{r(M,X)\mid X,R=0\}=0.$ Actually, this is not a restriction for the model \eqref{eqn:structure-Y}. The reason is that for any function $r(M,X)$, we can let $r^*(M,X) = r(M,X) -E\{r(M,X)\mid X,R=0\}$ and $b^*(U,X) = b(U,X) + E\{r(M,X)\mid X,R=0\}$ to satisfy the Assumption \ref{ass:structure-model}.
     
By the structure model \eqref{eqn:structure-Y}, we have
\begin{align*}
    \mu_Y(Z,X) &= E(Y\mid Z,X,R=0) \\
    &= E\{b(U,X)\mid Z,X,R=0\}+E\{\delta(U,X)A\mid Z,X,R=0\}+E\{r(M,X)\mid Z,X,R=0\}\\
    \mu_Y(X)&=E(Y\mid X,R=0)\\
    &= E\{b(U,X)\mid X,R=0\}+E\{\delta(U,X)A\mid X,R=0\}+E\{r(M,X)\mid X,R=0\},
\end{align*}
then
\begin{align}\label{eqn:proof-completeness}
\begin{aligned}
    \mu_Y(Z,X)-\mu_Y(X) &= E\{\delta(U,X)A\mid Z,X,R=0\}-E\{\delta(U,X)A\mid X,R=0\} \\
    &~~~~~~~~~~~~~~+ E[r(M,X)-E\{r(M,X)\mid X,R=0\}\mid Z,X,R=0]\\
    &= E[r(M,X)\mid Z,X,R=0],\\
\end{aligned}
\end{align}
where the second equality holds by Assumption \ref{ass:IV-ZA} and $E\{r(M,X)\mid X,R=0\}=0$, and then
\begin{align*}
    E(Y\mid Z,X,R=0) &= E[\mu_Y(X)+r(M,X)\mid Z,X,R=0]\\
    &=E[\tilde{r}(M,X)\mid Z,X,R=0].
\end{align*}

Suppose that there exists another function $\tilde{r}_1(M,X) \neq \tilde{r}(M,X)$, then under Assumption \ref{ass:completeness-Z-M}, we have
\begin{align*}
    E\{\tilde{r}(M,X)-\tilde{r}_1(M,X)\mid Z,X,R=0\}=0 ~~\Rightarrow~~\tilde{r}(M,X) = \tilde{r}_1(M,X)~~~a.s
\end{align*}
which states that $\tilde{r}(M,X)$ is identifiable. Therefore, we have
    \begin{align}\label{eqn:proof-mediated-outcome-bridge}
    \begin{aligned}
        E\{\theta^{\text{M}}(X)\mid R=0\} &= E\{r(M^{(1)},X) - r(M^{(0)},X)\mid R=0\}\\
        &= E[E\{r(M^{(1)},X) - r(M^{(0)},X)\mid X,R=1\}\mid R=0]\\
        &=E\big[E\{r(M,X)\mid A=1,X,R=1\}-E\{r(M,X)\mid A=0,X,R=1\}\mid R=0\big]\\
        &= E\big[E\{\tilde{r}(M,X)\mid A=1,X,R=1\}-E\{\tilde{r}(M,X)\mid A=0,X,R=1\}\mid R=0\big]        
    \end{aligned}
    \end{align}
    where the second and third equality holds by Assumption \ref{ass:M-external-validity} and Assumption \ref{ass:randomization-AM}, respectively.
\end{proof}
\subsection{Proof of Theorem \ref{thm:identification-mediated-weight}}
\begin{proof}

We have
\begin{align*}
    E\{\omega^M(Z,X)Y\mid R=0\}&= E\bigg\{\omega^M(Z,X)E(Y\mid Z,X,R=0)\mid R=0\bigg\}\\
    &= E\bigg[\omega^M(Z,X)E\{\tilde{r}(M,X)\mid Z,X,R=0\}\mid R=0\bigg]\\
    &= E\bigg[E\Big\{\omega^M(Z,X)\mid M,X,R=0\Big\}\tilde{r}(M,X)\mid R=0\bigg]\\
    &= E\bigg[\bigg\{\frac{p(M\mid A=1,X,R=1)-p(M\mid A=0,X,R=1)}{p(M\mid X,R=0)}\bigg\}\tilde{r}(M,X)\mid R=0\bigg]\\
    &= E\Big[E\big\{\tilde{r}(M,X)\mid A=1,X,R=1\big\}-E\big\{\tilde{r}(M,X)\mid A=0,X,R=1\big\}\mid R=0\Big]\\
    &= E\{r(M^{(1)},X) - r(M^{(0)},X)\mid R=0\}\\
    &= E\{\theta^{\text{M}}(X)\mid R=0\},
\end{align*}
where the fourth equality holds by Assumption \ref{ass:bridge-weight-mediated-effect}, and the last second equality is similar to equation \eqref{eqn:proof-mediated-outcome-bridge}.
    
\end{proof}
\subsection{Proof of Theorem \ref{thm:identification-ATE}}
\begin{proof}
    By the structure model \eqref{eqn:structure-Y-no-U}, we have
    \begin{align*}
        \cov(Y,M\mid X,R=1) = \delta(X)\cov(A,M\mid X,R=1)+\cov\{r(M,X), M\mid X,R=1\}.
    \end{align*}
    Therefore, by the Assumption \ref{ass:equi-cov}
    \begin{align*}
        \delta(X) &=\frac{\cov(Y,M\mid X,R=0)-\cov\{r(M,X), M\mid X,R=1\}}{\cov(A,M\mid X,R=1)}\\
        &=\frac{\cov(Y,M\mid X,R=0)-\cov\{\tilde{r}(M,X), M\mid X,R=1\}}{\cov(A,M\mid X,R=1)}\\
        &=\theta^D(X).
    \end{align*}
    Averaging $\delta(X) = \theta^{D}(X)$ over $X\mid R=0$, we have
    \begin{align*}
        E\{\delta^{D}(X)\mid R=0\} = E\bigg[\frac{\cov(Y,M\mid X,R=0)-\cov\big\{\tilde{r}(M,X),M\mid X,R=1\big\}}{\cov(A,M\mid X,R=1)}\mid R=0\bigg],
    \end{align*}
    which completes the proof.
\end{proof}

\subsection{Proof of Theorem \ref{thm:alternative-identification-directed-effect}}
\begin{proof}
    Note that
    \begin{align*}
        &~~~~~~E\bigg[\frac{\cov\big(\tilde{r}(M,X), M\mid X,R=1\big)}{\cov(A,M\mid X,R=1)}\mid R=0\bigg]\\
        &=E\bigg[E\bigg\{\frac{\Big(\tilde{r}(M,X)-\mu_{\tilde{r}}(X,1)\Big)\Big(M-\mu_M(X,1)\Big)}{\cov(A,M\mid X,R=1)}\mid X,R=1\bigg\}\mid R=0\bigg]\\
        &=E\bigg[E\bigg\{\Big(\tilde{r}(M,X)-\mu_{\tilde{r}}(X,1)\Big)\frac{\Big(M-\mu_M(X,1)\Big)}{\cov(A,M\mid X,R=1)}\frac{p(M\mid X,R=1)}{p(M\mid X,R=0)}\mid X,R=0\bigg\}\mid R=0\bigg]\\
        &=-E\bigg[E\bigg\{\Big(\tilde{r}(M,X)-\mu_{\tilde{r}}(X,1)\Big)E\Big(\omega^D(Z,X)\mid M,X,R=0\Big)\mid X,R=0\bigg\}\mid R=0\bigg]\\
        &=-E\Big[\omega^D(Z,X)\big\{\tilde{r}(M,X)-\mu_{\tilde{r}}(X,1)\big\}\mid R=0\Big].
    \end{align*}
    Therefore, we have
    \begin{align*}
        E\{\theta^D(X)\mid R=0\} &= E\bigg[\frac{\cov(Y,M\mid X,R=0)-\cov\{\tilde{r}(M,X), M\mid X,R=1\}}{\cov(A,M\mid X,R=1)}\mid R=0\bigg]\\
        &= E\bigg[\frac{\cov(Y,M\mid X,R=0)}{\cov(A,M\mid X,R=1)}\mid R=0\bigg]-E\bigg[\frac{\cov\{\tilde{r}(M,X), M\mid X,R=1\}}{\cov(A,M\mid X,R=1)}\mid R=0\bigg]\\
        &=E\bigg[\frac{\cov(Y,M\mid X,R=0)}{\cov(A,M\mid X,R=1)}+\omega^D(Z,X)\big\{\tilde{r}(M,X)-\mu_{\tilde{r}}(X,1)\big\}\mid R=0\bigg].
    \end{align*}
    According to Assumption \ref{ass:bridge-function-direct}, we have
    \begin{align*}
        E\big\{\omega^D(Z,X)\mid X,R=0\big\} &= E\big[E\big\{\omega^D(Z,X)\mid M,X,R=0\big\}\mid X,R=0\big]\\
        &= E\bigg[-\frac{M-\mu_{M}(X,1)}{\cov(A,M\mid X,R=1)}\frac{p(M\mid X,R=1)}{p(M\mid X,R=0)}\mid X,R=0\bigg]\\
        &=E\bigg[-\frac{M-\mu_{M}(X,1)}{\cov(A,M\mid X,R=1)}\mid X,R=1\bigg]\\
        &=0,
    \end{align*}
    then
    \begin{align*}
        E\big\{\omega^D(Z,X)\mu_{\tilde{r}}(X,1)\mid R=0\big\} = 0.
    \end{align*}
    Also, according to the equation \eqref{eqn:bridge-Y-mediated}, we have
    \begin{align*}
        E\big\{\omega^D(Z,X)\tilde{r}(M,X)\mid R=0\big\}&=E\big[\omega^D(Z,X)E\big\{\tilde{r}(M,X)\mid Z,X,R=0\big\}\mid R=0\big]\\
        &=E\big[\omega^D(Z,X)E\big\{Y\mid Z,X,R=0\big\}\mid R=0\big]\\
        &=E\big\{\omega^D(Z,X)Y\mid R=0\big\},
    \end{align*}
    which completes the proof.
\end{proof}

\subsection{Proof of Theorem \ref{thm:IF-mediated}}
\begin{proof}
Consider the parametric submodel indexed by $t$$\{P_t: t\in (-\epsilon, \epsilon)\}$ for observed data through $P=P_0$ with score $S(O)$. The submodel density can be written as:
\begin{align}
\begin{aligned}\label{eqn:eqn:observed-likelihood-index-t}
     p_t(O) &= p_t(X,Y,M,Z,R=0)^{1-R}p_t(A,M,X,R=1)^R\\
    &=\big\{p_t(Y\mid M,Z,X,R=0)p_t(M\mid Z,X,R=0)p_t(Z\mid X,R=0)p_t(X,R=0)\big\}^{1-R}\\
    &~~~~~\times \big\{p_t(M\mid A,X,R=1)p_t(A\mid X,R=1)p_t(X,R=1)\big\}^R\\
    &=\big\{p_t(Y\mid M,Z,X,R=0)p_t(M\mid Z,X,R=0)p_t(Z\mid X,R=0)\big\}^{1-R}\\
    &~~~~~\times\big\{p_t(M\mid A,X,R=1)p_t(A\mid X,R=1)\big\}^Rp_t(X,R).
\end{aligned}
\end{align}
Therefore, the score function $S(O)$ is given by
\begin{align}
    \begin{aligned}\label{eqn:observed-score-index-t}
        S(O) &= (1-R)\big[S(Y\mid M,Z,X,R=0)+S(M\mid Z,X,R=0)+S(Z\mid X,R=0)\big]\\
        &~~~~~~+R\big[S(M\mid A,X,R=1)+S(A\mid X,R=1)\big]+S(R\mid X)+S(X).
    \end{aligned}
\end{align}
Differentiating the $\theta_t^{\text{M}}$ with respect to $t$, we have
\begin{align*}
    \frac{\partial\theta_{t}^{\text{M}}}{\partial t}\mid_{t=0}&= E\bigg[\frac{1-R}{q}\Big\{E\big(\tilde{r}(M,X)\mid A=1,X,R=1\big)-E\big(\tilde{r}(M,X)\mid A=0,X,R=1\big)\Big\}S(O)\bigg]\\
    &+\frac{\partial}{\partial t}\bigg(\frac{1}{q_t}\bigg)\mid_{t=0}E\bigg[(1-R)\Big\{E\big(\tilde{r}(M,X)\mid A=1,X,R=1\big)-E\big(\tilde{r}(M,X)\mid A=0,X,R=1\big)\Big\}\bigg]\\
    &+E\bigg[\frac{1-R}{q}\Big\{E\big(\tilde{r}(M,X)S(M\mid A=1,X,R=1)\mid A=1,X,R=1\big)\\
    &~~~~~~~~~~~~~~~~~~~~~~~~~~~-E\big(\tilde{r}(M,X)S(M\mid A=0,X,R=1)\mid A=0,X,R=1\big)\Big\}\bigg]\\
    &+E\bigg[\frac{1-R}{q}\bigg\{E\bigg(\frac{\partial}{\partial t}\tilde{r}_t(M,X)\mid_{t=0}\mid A=1,X,R=1\bigg)-E\bigg(\frac{\partial}{\partial t}\tilde{r}_t(M,X)\mid_{t=0}\mid A=0,X,R=1\bigg)\bigg\}\bigg]\\
    &\triangleq A_1+A_2+A_3+A_4.
\end{align*}
We consider the terms $A_1$ to $A_4$ separately. The first term equals
\begin{align*}
    A_1&=E\bigg[\frac{1-R}{q}\Big\{E\big(\tilde{r}(M,X)\mid A=1,X,R=1\big)-E\big(\tilde{r}(M,X)\mid A=0,X,R=1\big)\Big\}S(O)\bigg]\\
    &= E\bigg[\frac{1-R}{q}\theta^{\text{M}}(X)S(O)\bigg]
\end{align*}
For the term $A_2$, we have
\begin{align*}
    A_2 &= -E\bigg[\frac{1-R}{q}\Big\{E\big(\tilde{r}(M,X)\mid A=1,X,R=1\big)-E\big(\tilde{r}(M,X)\mid A=0,X,R=1\big)\Big\}S(R)\bigg]\\
    &=-E\bigg[\frac{1-R}{q}E\Big\{E\big(\tilde{r}(M,X)\mid A=1,X,R=1\big)-E\big(\tilde{r}(M,X)\mid A=0,X,R=1\big)\mid R=0\Big\}S(R)\bigg]\\
    &=-E\bigg[\frac{1-R}{q}\theta^{\text{M}}S(O)\bigg].
    \end{align*}
For the term $A_3$ we have
    \begin{align*}
    A_3 &=E\bigg[\frac{1-R}{q}\Big\{E\big(\tilde{r}(M,X)S(M\mid A=1,X,R=1)\mid A=1,X,R=1\big)\bigg]\\
    &~~~~~~~~~~~~~~~~~~~~~~~~~~~-E\bigg[\frac{1-R}{q}E\big(\tilde{r}(M,X)S(M\mid A=0,X,R=1)\mid A=0,X,R=1\big)\Big\}\bigg]\\
    &= A_{31}+A_{32}
\end{align*}
Next, we analyze the terms $A_{31}$ and $A_{32}$. Specifically, we have
\begin{align*}
    A_{31}&= E\bigg[\frac{1-R}{q}E\Big(\tilde{r}(M,X)S(M\mid A=1,X,R=1)\mid A=1,X,R=1\Big)\bigg]\\
    &= E\bigg[\frac{1-R}{q}E\bigg(\frac{\mathbb I(A=1)}{e(X)}\frac{R}{\pi(X)}\tilde{r}(M,X)S(M\mid A=1,X,R=1)\mid X\bigg)\bigg]\\
    &= E\bigg[\frac{R}{q}\frac{1-\pi(X)}{\pi(X)}\frac{\mathbb I(A=1)}{e(X)}\Big\{\tilde{r}(M,X)-E\Big(\tilde{r}(M,X)\mid A,X,R\Big)\Big\}S(M\mid A=1,X,R=1)\bigg]\\
    &= E\bigg[\frac{R}{q}\frac{1-\pi(X)}{\pi(X)}\frac{\mathbb I(A=1)}{e(X)}\Big\{\tilde{r}(M,X)-E\Big(\tilde{r}(M,X)\mid A,X,R\Big)\Big\}S(O)\bigg],\\
    A_{32}&=-E\bigg[\frac{R}{q}\frac{1-\pi(X)}{\pi(X)}\frac{\mathbb I(A=0)}{1-e(X)}\Big\{\tilde{r}(M,X)-E\Big(\tilde{r}(M,X)\mid A,X,R\Big)\Big\}S(O)\bigg].
\end{align*}
Thus, we have
\begin{align*}
    A_3 &= A_{31}+A_{32}\\
    &=E\bigg[\frac{R}{q}\frac{1-\pi(X)}{\pi(X)}\bigg\{\frac{\mathbb I(A=1)}{e(X)}-\frac{\mathbb I(A=0)}{1-e(X)}\bigg\}\Big\{\tilde{r}(M,X)-E\Big(\tilde{r}(M,X)\mid A,X,R\Big)\Big\}S(O)\bigg]
\end{align*}
For the term $A_4$, we have
\begin{align*}
    A_4 &= E\bigg[\frac{1-R}{q}\bigg\{E\bigg(\frac{\partial}{\partial t}\tilde{r}_t(M,X)\mid_{t=0}\mid A=1,X,R=1\bigg)-E\bigg(\frac{\partial}{\partial t}\tilde{r}_t(M,X)\mid_{t=0}\mid A=0,X,R=1\bigg)\bigg\}\bigg]\\
    &=E\bigg[\frac{1-R}{q}E\bigg\{\frac{p(M\mid A=1,X,R=1)-p(M\mid A=0,X,R=1)}{p(M\mid X,R=0)}\frac{\partial}{\partial t}\tilde{r}_t(M,X)\mid_{t=0}\mid X,R=0\bigg\}\bigg]\\
    &=E\bigg[\frac{1-R}{q}E\bigg\{E\Big(\omega^M(Z,X)\mid M,X,R=0\Big)\frac{\partial}{\partial t}\tilde{r}_t(M,X)\mid_{t=0}\mid X,R=0\bigg\}\bigg]\\
    &=E\bigg\{\frac{1-R}{q}\omega^M(Z,X)\frac{\partial}{\partial t}\tilde{r}_t(M,X)\mid_{t=0}\bigg\},
\end{align*}
where the third equality holds by Assumption \ref{ass:bridge-weight-mediated-effect}. From the equation \eqref{eqn:bridge-Y-mediated} in the main text, we have
\begin{align}\label{eqn:IF-mediated-weight}
    E\bigg[\omega^M(Z,X)\bigg\{Y-\tilde{r}(M,X)\bigg\}\mid R=0\bigg]=0.
\end{align}
Differentiating both sides of the equation \eqref{eqn:IF-mediated-weight}, we have
\begin{align*}
    &~~~~\frac{\partial}{\partial t} E_t\bigg[\omega_t^M(Z,X)\bigg\{Y-\tilde{r}_t(M,X)\bigg\}\mid R=0\bigg]\mid_{t=0}\\
    &=\frac{\partial}{\partial t} E_t\bigg[\frac{1-R}{q_t}\omega_t^M(Z,X)\bigg\{Y-\tilde{r}_t(M,X)\bigg\}\bigg]\mid_{t=0}\\
    &= E\bigg[\frac{1-R}{q}\omega^M(Z,X)\bigg\{Y-\tilde{r}(M,X)\bigg\}S(O)\bigg]-E\bigg[\frac{1-R}{q}\omega^M(Z,X)\bigg\{Y-\tilde{r}(M,X)\bigg\}S(R)\bigg]\\
    &+E\bigg[\frac{1-R}{q}\frac{\partial}{\partial t}\omega^M_t(Z,X)\mid_{t=0}\bigg\{Y-\tilde{r}(M,X)\bigg\}\bigg]-E\bigg[\frac{1-R}{q}\omega^M(Z,X)\frac{\partial}{\partial t}\tilde{r}_t(M,X)\mid_{t=0}\bigg]\\
    &= E\bigg[\frac{1-R}{q}\omega^M(Z,X)\bigg\{Y-\tilde{r}(M,X)\bigg\}S(O)\bigg]-E\bigg[\frac{1-R}{q}\omega^M(Z,X)\frac{\partial}{\partial t}\tilde{r}_t(M,X)\mid_{t=0}\bigg]\\
    &=0,
\end{align*}
where the third equality holds by equation \eqref{eqn:bridge-Y-mediated}. Then, we have
\begin{align*}
    A_4 = E\bigg[\frac{1-R}{q}\omega^M(Z,X)\bigg\{Y-\tilde{r}(M,X)\bigg\}S(O)\bigg].
\end{align*}
Combining the terms $A_1$ to $A_4$ yields
\begin{align*}
    \frac{\partial\theta_{t}^{\text{M}}}{\partial t}\mid_{t=0}&=A_1+A_2+A_3+A_4\\
    &=E\bigg[\bigg\{\frac{1-R}{q}\Big(\theta^{\text{M}}(X)-\theta^{M}\Big)+\frac{1-R}{q}\omega^{\text{M}}(Z,X)\Big(Y-\tilde{r}(M,X)\Big)\\
        &~~~~~~~~~+ \frac{R}{q}\frac{1-\pi(X)}{\pi(X)}\bigg(\frac{A}{e(X)}-\frac{1-A}{1-e(X)}\bigg)\bigg(\tilde{r}(M,X)-E\Big(\tilde{r}(M,X)\mid A,X,R\Big)\bigg)\bigg\}S(O)\bigg]\\
        &=E\Big\{\varphi^{M}(O)S(O)\Big\}.
\end{align*}
Then, we can get an influence function of the mediated effect:
\begin{align*}
        \varphi^{M}(O) &= \frac{1-R}{q}\{\theta^{\text{M}}(X)-\theta^{M}\}+\frac{1-R}{q}\omega^{\text{M}}(Z,X)\{Y-\tilde{r}(M,X)\}\\
        &~~~~~~~~~+ \frac{R}{q}\frac{1-\pi(X)}{\pi(X)}\bigg\{\frac{A}{e(X)}-\frac{1-A}{1-e(X)}\bigg\}\Big\{\tilde{r}(M,X)-E\Big(\tilde{r}(M,X)\mid A,X,R\Big)\Big\}.
    \end{align*}
\end{proof}

\subsection{Proof of Theorem \ref{thm:IF-directed}}
\begin{proof}
     Consider the parametric submodel $p_t(O)$ indexed by $t$ for observed data given in \eqref{eqn:eqn:observed-likelihood-index-t}. The score function is given by \eqref{eqn:observed-score-index-t}.
     
     Differentiating the $\theta_t^{\text{D}}$ with respect to $t$, we have
     \begin{align*}
         \frac{\partial\theta_{t}^{\text{D}}}{\partial t}\mid_{t=0}&=E\bigg[\frac{1-R}{q}\delta(X)S(O)\bigg] + E\bigg[\frac{\partial}{\partial t}\bigg(\frac{1}{q_t}\bigg)\mid_{t=0}(1-R)\delta(X)\bigg]\\
         &~~~~~~+E\bigg[\frac{1-R}{q}\frac{\frac{\partial}{\partial t}\cov_t(Y,M\mid X,R=0)\mid_{t=0}}{\cov(A,M\mid X,R=1)}\bigg]-E\bigg[\frac{1-R}{q}\frac{\frac{\partial}{\partial t}\cov_t(\tilde{r}_t(M,X),M\mid X,R=1)\mid_{t=0}}{\cov(A,M\mid X,R=1)}\bigg]\\
         &~~~~~~-E\bigg[\frac{1-R}{q}\frac{\cov(Y,M\mid X,R=0)-\cov(\tilde{r}(M,X),M\mid X,R=1)}{\cov^2(A,M\mid X,R=1)}\frac{\partial}{\partial t}\bigg\{\cov_t(A,M\mid X,R=1)\bigg\}\mid_{t=0}\bigg]\\
         &\triangleq B_1+B_2+B_3+B_4+B_5.
     \end{align*}
     We consider the terms $B_2$ to $B_5$ separately. The first term equals
     \begin{align*}
         B_2 = E\bigg[\frac{\partial}{\partial t}\bigg(\frac{1}{q_t}\bigg)\mid_{t=0}(1-R)\delta(X)\bigg]=-E\bigg[\frac{1-R}{q}\theta^D(X)S(R)\bigg]=-E\bigg[\frac{1-R}{q}\theta^D S(O)\bigg]
     \end{align*}
     Define 
     \begin{align*}
     &~~~~~~~\mu_Y(X,R) = E(Y\mid X,R), ~~\mu_M(X,R) = E(M\mid X,R),\\ &\eta_Y(Y,M,X,R) = \big\{Y-\mu_{Y}(X,R)\big\}\big\{M-\mu_{M}(X,R)\big\}.
     \end{align*}
     For the term $B_3$, we have
     \begin{align*}
         B_3 &= E\bigg[\frac{1-R}{q}\frac{\frac{\partial}{\partial t}\cov_t(Y,M\mid X,R=0)\mid_{t=0}}{\cov(A,M\mid X,R=1)}\bigg]\\
         &= E\bigg[\frac{1-R}{q}\frac{\frac{\partial}{\partial t}E_t\big\{\big(Y-\mu_{Y,t}(X,R)\big)\big(M-\mu_{M,t}(X,R)\big)\mid X,R=0\big\}\mid_{t=0}}{\cov(A,M\mid X,R=1)}\bigg]\\
         &= E\bigg[\frac{1-R}{q}\frac{E\big\{\big(Y-\mu_{Y}(X,R)\big)\big(M-\mu_{M}(X,R)\big)S(Y,M\mid X,R=0)\mid X,R=0\big\}}{\cov(A,M\mid X,R=1)}\bigg]\\
         &~~~~~+E\bigg[\frac{1-R}{q}\frac{E\big\{\frac{\partial}{\partial t}\big(Y-\mu_{Y,t}(X,R)\big)\big(M-\mu_{M,t}(X,R)\big)\mid_{t=0}\mid X,R=0\big\}}{\cov(A,M\mid X,R=1)}\bigg]\\
         &\triangleq B_{31}+B_{32}
     \end{align*}
     Next, we analyze the term $B_{31}$ and $B_{32}$ separately. Note that
     \begin{align*}
         B_{31} &= E\bigg[\frac{1-R}{q}\frac{E\big\{\eta_Y(Y,M,X,R)S(Y,M\mid X,R=0)\mid X,R=0\big\}}{\cov(A,M\mid X,R=1)}\bigg]\\
         &=E\bigg[\frac{1-R}{q}\frac{\eta_Y(Y,M,X,R)}{\cov(A,M\mid X,R=1)}S(Y,M\mid X,R=0)\bigg]\\
         &=E\bigg[\frac{1-R}{q}\frac{\eta_Y(Y,M,X,R)-E\big\{\eta_Y(Y,M,X,R)\mid X,R\big\}}{\cov(A,M\mid X,R=1)}S(Y,M\mid X,R=0)\bigg]\\
         &=E\bigg[\frac{1-R}{q}\frac{\eta_Y(Y,M,X,R)-E\big\{\eta_Y(Y,M,X,R)\mid X,R\big\}}{\cov(A,M\mid X,R=1)}S(O)\bigg],
     \end{align*}
     and
     \begin{align*}
         B_{32}&=E\bigg[\frac{1-R}{q}\frac{E\big\{\frac{\partial}{\partial t}\big(Y-\mu_{Y,t}(X,R)\big)\big(M-\mu_{M,t}(X,R)\big)\mid_{t=0}\mid X,R=0\big\}}{\cov(A,M\mid X,R=1)}\bigg]\\
         &=E\bigg[\frac{1-R}{q}\frac{E\big\{-\frac{\partial \mu_{Y,t}(X,R)}{\partial t}\mid_{t=0}\big(M-\mu_{M}(X,R)\big)-\frac{\partial \mu_{M,t}(X,R)}{\partial t}\mid_{t=0}\big(Y-\mu_{Y}(X,R)\big)\mid X,R=0\big\}}{\cov(A,M\mid X,R=1)}\bigg]\\
         &= E\bigg[\frac{1-R}{q}\frac{-\frac{\partial \mu_{Y,t}(X,0)}{\partial t}\mid_{t=0}\big(\mu_{M}(X,0)-\mu_{M}(X,0)\big)-\frac{\partial \mu_{M,t}(X,0)}{\partial t}\mid_{t=0}\big(\mu_{Y}(X,0)-\mu_{Y}(X,0)\big)}{\cov(A,M\mid X,R=1)}\bigg]\\
         &=0.
     \end{align*}
     Consequently,
     \begin{align*}
         B_3 = B_{31} =E\bigg[\frac{1-R}{q}\frac{\eta_Y(Y,M,X,R)-E\big\{\eta_Y(Y,M,X,R)\mid X,R\big\}}{\cov(A,M\mid X,R=1)}S(O)\bigg].
     \end{align*}
     Similarly, define
     \begin{align*}
         \mu_{\tilde{r}}(X) = E\big\{\tilde{r}(M,X)\mid X,R\big\},~~ \eta_{\tilde{r}}(M,X,R) = \big\{\tilde{r}(M,X)-\mu_{\tilde{r}}(X)\big\}\big\{M-\mu_{M}(X,R)\big\}.
     \end{align*}
     For the term $B_4$, we have
     \begin{align*}
         B_4 &= -E\bigg[\frac{1-R}{q}\frac{\frac{\partial}{\partial t}\cov_t\big(\tilde{r}_t(M,X),M\mid X,R=1\big)\mid_{t=0}}{\cov(A,M\mid X,R=1)}\bigg]\\
         &= -E\bigg[\frac{1-R}{q}\frac{\frac{\partial}{\partial t}E_t\big\{\big(\tilde{r}_t(M,X)-\mu_{\tilde{r},t}(X,R)\big)\big(M-\mu_{M,t}(X,R)\big)\mid X,R=1\big\}\mid_{t=0}}{\cov(A,M\mid X,R=1)}\bigg]\\
         &= -E\bigg[\frac{1-R}{q}\frac{E\big\{\eta_{\tilde{r}}(M,X,R)S(M\mid X,R=1)\mid X,R=1\big\}}{\cov(A,M\mid X,R=1)}\bigg]\\
         &~~~~~~-E\bigg[\frac{1-R}{q}\frac{E\big\{\frac{\partial \eta_{\tilde{r},t}(M,X,R)}{\partial t}\mid_{t=0}\mid X,R=1\big\}}{\cov(A,M\mid X,R=1)}\bigg]\\
         &\triangleq B_{41}+B_{42}.
     \end{align*}
     We consider $B_{41}$ and $B_{42}$ separately. We have
     \begin{align*}
         B_{41} &= -E\bigg[\frac{1-R}{q}\frac{E\big\{\eta_{\tilde{r}}(M,X,R)S(M\mid X,R=1)\mid X,R=1\big\}}{\cov(A,M\mid X,R=1)}\bigg]\\
         &=-E\bigg[\frac{1-\pi(X)}{q}\frac{E\big\{\eta_{\tilde{r}}(M,X,R)S(M\mid X,R=1)\mid X,R=1\big\}}{\cov(A,M\mid X,R=1)}\bigg]\\
         &=-E\bigg[\frac{R}{q}\frac{1-\pi(X)}{\pi(X)}\frac{\eta_{\tilde{r}}(M,X,R)}{\cov(A,M\mid X,R=1)}S(M\mid X,R=1)\bigg]\\
         &=-E\bigg[\frac{R}{q}\frac{1-\pi(X)}{\pi(X)}\frac{\eta_{\tilde{r}}(M,X,R)-E\{\eta_{\tilde{r}}(M,X,R)\mid X,R\}}{\cov(A,M\mid X,R=1)}S(M\mid X,R=1)\bigg]\\
         &=-E\bigg[\frac{R}{q}\frac{1-\pi(X)}{\pi(X)}\frac{\eta_{\tilde{r}}(M,X,R)-E\{\eta_{\tilde{r}}(M,X,R)\mid X,R\}}{\cov(A,M\mid X,R=1)}S(O)\bigg],
     \end{align*}
     and
     \begin{align*}
         B_{42} &=-E\bigg[\frac{1-R}{q}\frac{E\big\{\frac{\partial \eta_{\tilde{r},t}(M,X,R)}{\partial t}\mid_{t=0}\mid X,R=1\big\}}{\cov(A,M\mid X,R=1)}\bigg]\\
         &=-E\bigg[\frac{1-R}{q}\frac{1}{\cov(A,M\mid X,R=1)}E\bigg\{\bigg(\frac{\partial \tilde{r}_t(M,X)}{\partial t}\mid_{t=0}-\frac{\partial \mu_{\tilde{r},t}(X,R)}{\partial t}\mid_{t=0}\bigg)\big(M-\mu_{M}(X,R)\big)\\
         &~~~~~~~~~~~~~~~~~~~~~~~~~~~~~~~~~~~~~~~~~~~~~~~~~~~~~~~~~~~~-\frac{\partial \mu_{M,t}(X,R)}{\partial t}\mid_{t=0}\big(\tilde{r}(M,X)-\mu_{\tilde{r}}(X)\big)\mid X,R=1\bigg\}\bigg]\\
         &= -E\bigg[\frac{1-R}{q}\frac{1}{\cov(A,M\mid X,R=1)}E\bigg\{\frac{\partial \tilde{r}_t(M,X)}{\partial t}\mid_{t=0}\big(M-\mu_{M}(X,R)\big)\mid X,R=1\bigg\}\bigg]\\
         &=-E\bigg[\frac{1-R}{q}E\bigg\{\frac{\partial \tilde{r}_t(M,X)}{\partial t}\mid_{t=0}\frac{\big(M-\mu_{M}(X,1)\big)}{\cov(A,M\mid X,R=1)}\frac{p(M\mid X,R=1)}{p(M\mid X,R=0)}\mid X,R=0\bigg\}\bigg]\\
         &=E\bigg[\frac{\partial \tilde{r}_t(M,X)}{\partial t}\mid_{t=0}\omega^{\text{D}}(Z,X)\mid R=0\bigg],
     \end{align*}
     where the last equality holds by Assumption \ref{ass:bridge-function-direct}. By the equation \eqref{eqn:bridge-Y-mediated}, we have
     \begin{align*}
         E\big[\omega^{\text{D}}(Z,X)\big\{Y-\tilde{r}(M,X)\big\}\mid R=0\big]=0,
     \end{align*}
     then
     \begin{align*}
         &~~~~\frac{\partial}{\partial t}E_t\big[\omega^{\text{D}}_t(Z,X)\big\{Y-\tilde{r}_t(M,X)\big\}\mid R=0\big]\\
         &=E\bigg[\frac{1-R}{q}\omega^{\text{D}}(Z,X)\big\{Y-\tilde{r}(M,X)\big\}S(O)\bigg]-E\bigg[\omega^{\text{D}}(Z,X)\frac{\partial \tilde{r}_t(M,X)}{\partial t}\mid_{t=0}\mid R=0\bigg]\\
         &=0,
     \end{align*}
     where the first equality holds by the equation \eqref{eqn:bridge-Y-mediated}. Therefore, we have
     \begin{align*}
         B_{42} &= E\bigg[\frac{1-R}{q}\omega^{\text{D}}(Z,X)\big\{Y-\tilde{r}(M,X)\big\}S(O)\bigg].
     \end{align*}
     Finally, we have
     \begin{align*}
         B_{4} &= B_{41}+B_{42}\\
         &= E\bigg[\frac{1-R}{q}\omega^{\text{D}}(Z,X)\big\{Y-\tilde{r}(M,X)\big\}S(O)\bigg]-E\bigg[\frac{R}{q}\frac{1-\pi(X)}{\pi(X)}\frac{\eta_{\tilde{r}}(M,X,R)-E\{\eta_{\tilde{r}}(M,X,R)\mid X,R\}}{\cov(A,M\mid X,R=1)}S(O)\bigg].
     \end{align*}
     For the term $B_5$, we have
     \begin{align*}
         B_5 &=-E\bigg[\frac{1-R}{q}\frac{\cov(Y,M\mid X,R=0)-\cov(\tilde{r}(M,X),M\mid X,R=1)}{\cov^2(A,M\mid X,R=1)}\frac{\partial}{\partial t}\bigg\{\cov_t(A,M\mid X,R=1)\bigg\}\mid_{t=0}\bigg]\\
         &= -E\bigg[\frac{1-R}{q}\theta^D(X)\frac{\frac{\partial}{\partial t}E_t\Big\{\Big(A-e_t(X)\Big)\Big(M-\mu_{M,t}(X,R)\Big)\mid X,R=1\Big\}\mid_{t=0}}{\cov(A,M\mid X,R=1)}\bigg]\\
         &= -E\bigg[\frac{1-R}{q}\theta^D(X)\frac{E\Big\{\eta_A(A,M,X,R)S(A,M\mid X,R=1)\mid X,R=1\Big\}}{\cov(A,M\mid X,R=1)}\bigg]\\
         &~~~~~~-E\bigg[\frac{1-R}{q}\theta^D(X)\frac{E\bigg\{\frac{\partial}{\partial t}\Big(A-e_t(X)\Big)\Big(M-\mu_{M,t}(X,R)\Big)\mid_{t=0}\mid X,R=1\bigg\}\mid_{t=0}}{\cov(A,M\mid X,R=1)}\bigg]\\
         &\triangleq B_{51}+B_{52}.
     \end{align*}
     Define
     \begin{align*}
         \eta_A(A,M,X,R) = \big\{A-e(X)\big\}\big\{M-\mu_{M}(X,R)\big\}.
     \end{align*}
     Similarly, we have
     \begin{align*}
         B_{51}&=-E\bigg[\frac{1-R}{q}\theta^D(X)\frac{E\Big\{\eta_A(A,M,X,R)S(A,M\mid X,R=1)\mid X,R=1\Big\}}{\cov(A,M\mid X,R=1)}\bigg]\\
         &=-E\bigg[\frac{1-\pi(X)}{q}\theta^D(X)\frac{E\Big\{\eta_A(A,M,X,R)S(A,M\mid X,R=1)\mid X,R=1\Big\}}{\cov(A,M\mid X,R=1)}\bigg]\\
         &=-E\bigg[\frac{R}{q}\frac{1-\pi(X)}{\pi(X)}\theta^D(X)\frac{\eta_A(A,M,X,R)}{\cov(A,M\mid X,R=1)}S(A,M\mid X,R=1)\bigg]\\
         &=-E\bigg[\frac{R}{q}\frac{1-\pi(X)}{\pi(X)}\theta^D(X)\frac{\eta_A(A,M,X,R)-E\{\eta_A(A,M,X,R)\mid X,R\}}{\cov(A,M\mid X,R=1)}S(A,M\mid X,R=1)\bigg]\\
         &=-E\bigg[\frac{R}{q}\frac{1-\pi(X)}{\pi(X)}\theta^D(X)\frac{\eta_A(A,M,X,R)-E\{\eta_A(A,M,X,R)\mid X,R\}}{\cov(A,M\mid X,R=1)}S(O)\bigg],
     \end{align*}
     and
     \begin{align*}
         B_{52}=-E\bigg[\frac{1-R}{q}\theta^D(X)\frac{E\bigg\{\frac{\partial}{\partial t}\Big(A-e_t(X)\Big)\Big(M-\mu_{M,t}(X,R)\Big)\mid_{t=0}\mid X,R=1\bigg\}\mid_{t=0}}{\cov(A,M\mid X,R=1)}\bigg]=0.
     \end{align*}
     Thus, we have
     \begin{align*}
         B_{5} = B_{51}+B_{52}=-E\bigg[\frac{R}{q}\frac{1-\pi(X)}{\pi(X)}\theta^D(X)\frac{\eta_A(A,M,X,R)-E\{\eta_A(A,M,X,R)\mid X,R\}}{\cov(A,M\mid X,R=1)}S(O)\bigg].
     \end{align*}
     Combining the terms $B_1$ to $B_5$, we have
     \begin{align*}
         \frac{\partial\theta_{t}^{\text{D}}}{\partial t}\mid_{t=0}&=B_1+B_2+B_3+B_4+B_5\\
         &= E\bigg[\bigg\{\frac{1-R}{q}\big(\theta^{\text{D}}(X)-\theta^{\text{D}}\big) +\frac{1-R}{q}\omega^{\text{D}}(Z,X)\big(Y-\tilde{r}(M,X)\big)\\
         &+ \frac{1-R}{q}\frac{\eta_Y(Y,M,X,R)-E\Big(\eta_Y(Y,M,X,R)\mid X,R=0\Big)}{\cov(A,M\mid X,R=1)}\\
       &-\frac{R}{q}\frac{1-\pi(X)}{\pi(X)}\frac{1}{\cov(A,M\mid X,R=1)}\bigg(\theta^{\text{D}}(X)\Big(\eta_{A}(A,M,X,R)-E\big(\eta_{A}(A,M,X,R)\mid X,R=1\Big)\\
       &~~~~~~~~~~~~~~~~~~~~~~~~~~~~~~~~~~~~~~~~~~~~~~~~~~~~~+\eta_{\tilde{r}}(M,X,R)-E\big(\eta_{\tilde{r}}(M,X,R)\mid X,R=1\big)\bigg)\bigg\}S(O)\bigg]\\
       &=E\Big[\varphi^{\text{D}}(O)S(O)\Big].
     \end{align*}
     Then, we can get an influence function of the direct effect:
     \begin{align*}
         \varphi^{\text{D}}(O) &=\frac{1-R}{q}\big\{\theta^{\text{D}}(X)-\theta^{\text{D}}\big\} +\frac{1-R}{q}\omega^{\text{D}}(Z,X)\big\{Y-\tilde{r}(M,X)\big\}\\
         &+ \frac{1-R}{q}\frac{\eta_Y(Y,M,X,R)-E\Big\{\eta_Y(Y,M,X,R)\mid X,R=0\Big\}}{\cov(A,M\mid X,R=1)}\\
       &-\frac{R}{q}\frac{1-\pi(X)}{\pi(X)}\frac{1}{\cov(A,M\mid X,R=1)}\Big[\theta^{\text{D}}(X)\Big\{\eta_{A}(A,M,X,R)-E\big(\eta_{A}(A,M,X,R)\mid X,R=1\big)\Big\}\\
       &~~~~~~~~~~~~~~~~~~~~~~~~~~~~~~~~~~~~~~~~~~~~~~~~~~~~~+\eta_{\tilde{r}}(M,X,R)-E\big\{\eta_{\tilde{r}}(M,X,R)\mid X,R=1\big\}\Big]\\
       &=\frac{1-R}{q}\big\{\theta^{\text{D}}(X)-\theta^{\text{D}}\big\} +\frac{1-R}{q}\omega^{\text{D}}(Z,X)\big\{Y-\tilde{r}(M,X)\big\}
         + \frac{1-R}{q}\frac{\eta_Y(Y,M,X,R)-\mu_{\eta_Y}(X)}{\mu_{\eta_A}(X)}\\
       &~~~~~-\frac{R}{q}\frac{1-\pi(X)}{\pi(X)}\frac{1}{\mu_{\eta_A}(X)}\Big[\theta^{\text{D}}(X)\Big\{\eta_{A}(A,M,X,R)-\mu_{\eta_A}(X)\Big\}+\eta_{\tilde{r}}(M,X,R)-\mu_{\eta_{\tilde{r}}}(X)\Big].
     \end{align*}
\end{proof}

\subsection{Proof of Theorem \ref{thm:mediated-robustness}}\label{sec:proof-doubly-robust-mediated}
Let $\Delta^M(\Theta^M)=\{\pi(X;\theta_1),e(X;\theta_2),\omega^M(Z,X;\theta_3),\widetilde r(M,X;\theta_4),\mu_2(A,X;\theta_5)\}$ denote the collection
of nuisance functions, where $ \Theta^M = (\theta_1^\top,\theta_2^\top,\theta_3^\top,
   \theta_4^\top,\theta_5^\top)^\top.$ Based on the estimating procedure described in
the manuscript, we obtain
\begin{align*}
    \widehat\theta^M
  =
  \Pn\!\left\{
    \hat\psi^M(O)
  \right\},
\end{align*}
and
\begin{align*}
    \alpha^M=(\Theta^\top,q)^\top,
  \qquad
  \zeta^M=(\theta^M,{\alpha^M}^\top)^\top, \qquad d^M = \dim(\zeta^M)
\end{align*}
Let $S^M(O;\alpha^M)$ collect the estimating functions used for the
nuisance parameters, and we divide the nuisance estimating
functions into three blocks:
\begin{align*}
    S^M(O;\alpha^M)
  =
  \!\left\{
    S_{\mathrm{ps}}(O;\theta_1, \theta_2),
    S_{\mathrm{br}}^M(O;\theta_1,\theta_2, \theta_3,\theta_4,\theta_5),
    S_q(O;q)
  \right\}^\top,
\end{align*}
where
\begin{align*}
    S_{\mathrm{ps}}(O;\theta_1,\theta_2)
  &=
  \!\left\{
    S_\pi(O;\theta_1),
    S_e(O;\theta_2)
  \right\}^\top,\\
  S_{\mathrm{br}}(O;\theta_1, \theta_2, \theta_3,\theta_4,\theta_5)
  &=
  \!\left\{
    S_\omega(O;\theta_1, \theta_2, \theta_3),
    S_{\widetilde r}(O;\theta_4),
    S_{\mu_2}(O;\theta_4, \theta_5)
  \right\}^\top,\\
  S_q(O;q)&=(1-R)-q,
\end{align*}
where $S_\pi$ and $S_e$ are the likelihood scores for the working
models $\pi(X;\theta_1)$ and $e(X;\theta_2)$, $S_\omega$ and $S_{\widetilde r}$ are the estimating functions
in Equations \eqref{eqn:estimating-function-omegaM} and \eqref{eqn:estimating-function-tilde-r}, $S_{\mu_2}$ is the estimating function
used to fit the working model for $\mu_2$.\\
Define the joint estimating function as
\begin{align}
    \Psi^M(O;\zeta^M)
  =
  \!\left\{
    \varphi^M(O;\theta^M,\alpha^M),
    S^M(O;\alpha^M)
  \right\}^\top.
\end{align}
By construction, the estimator $\widehat\zeta^M$ satisfies
\begin{align}\label{eqn;empirical-estimating-function-mediated}
    \Pn\!\left\{\Psi^M(O;\widehat\zeta^M)\right\}=0.
\end{align}
\begin{assumption}[Regularity conditions for parametric estimation]\label{ass:regular-parametric-mediated}
Let $\mathcal{A}^M$ denote $\alpha^M$'s parameter space, then

\begin{enumerate}
    \item[(1)] The parameter space $\mathcal{A}^M$ is compact.

    \item[(2)] The population estimating equation
    \[
    E\left\{S^M(O;\alpha^M)\right\}=0
    \]
    has a unique solution $\alpha^{M,*}\in\mathcal{A}^M$.

    \item[(3)] For almost every $O$, each component of
    $S^M(O;\alpha^M)$ is continuous in $\alpha^M$.
    Moreover, for each component $S_j^M$, there exists an
    integrable function $H_j(O)$, not depending on $\alpha^M$,
    such that
    \[
    \sup_{\alpha^M\in\mathcal{A}^M}
    \left|S_j^M(O;\alpha^M)\right|
    \leq H_j(O),
    \qquad
    E\left\{H_j(O)\right\}<\infty.
    \]

    \item[(4)] The function $\psi^M(O;\alpha^M)$ is continuous in
    $\alpha^M$ in a neighborhood $\mathcal{N}(\alpha^{M,*})$
    of $\alpha^{M,*}$. In addition, there exists an integrable
    function $H(O)$ such that
    \[
    \sup_{\alpha^M\in\mathcal{N}(\alpha^{M,*})}
    \left|\psi^M(O;\alpha^M)\right|
    \leq H(O),
    \qquad
    E\left\{H(O)\right\}<\infty.
    \]
\end{enumerate}
\end{assumption}
\begin{proof}
     Under Assumption \ref{ass:regular-parametric-mediated}(1)-(3), Theorem 7.1 of \citet{boos2013essential} states that the estimators $\hat\alpha^M$ converge in probability to fixed constants $\alpha^{M,*}$ regardless of whether the corresponding models are correct or not. In the following, we denote the limit of the $\Delta^{\text{M}}$ as $\Delta^{\text{M},*}$ such that $$\Delta^{\text{M},*} = \Big(\tilde{r}^*(M,X), \pi^*(X), e^*(X),\omega^{\text{M},*}(Z,X), \mu^*_{\tilde{r}^*,1}(A,X)\Big).$$ For simplicity, let
     \begin{align*}
         &\pi_1(A,X) = \frac{1-\pi(X)}{\pi(X)}\bigg\{\frac{A}{e(X)}-\frac{1-A}{1-e(X)}\bigg\}, ~~\pi_2(Z,X) = \omega^{\text{M}}(Z,X),\\
         &\mu_1(M,X) = \tilde{r}(M,X), ~~~~\mu_2(A,X) = \mu_{\tilde{r},1}(A,X,1)
     \end{align*}
     \paragraph{Expression of Influence Function $\varphi^{\text{M}}$.} We have
     \begin{align*}
         E\Big\{\varphi^{\text{M},*}(O)\Big\}&= E\bigg[\frac{1-R}{q}\theta^{\text{M,*}}(X)+\frac{1-R}{q}\omega^{\text{M,*}}(Z,X)\{Y-\tilde{r}^*(M,X)\}\\
        &~~~~~~~~~+ \frac{R}{q}\frac{1-\pi^*(X)}{\pi^*(X)}\bigg\{\frac{A}{e^*(X)}-\frac{1-A}{1-e^*(X)}\bigg\}\Big\{\tilde{r}^*(M,X)-\mu^*_{\tilde{r}^*,1}(A,X)\Big)\Big\}\bigg]-\theta^{\text{M}}\\
        &=E\bigg[\frac{1-R}{q}\theta^{\text{M,*}}(X)\bigg]+E\bigg[\frac{1-R}{q}\pi_2^*(Z,X)\big\{Y-\mu_1^*(M,X)\big\}\bigg]\\
        &~~~~~~~~~+ E\bigg[\frac{R}{q}\pi_1^*(A,X)\Big\{\mu_1^*(M,X)-\mu_2^*(A,X)\Big\}\bigg]-\theta^{\text{M}}\\
        &\triangleq D_1+D_2+D_3-\theta^{\text{M}}.
     \end{align*}
     We analyze the terms $D_1$ to $D_3$ separately. For the term $D_1$, we have
     \begin{align*}
         D_1 &= E\bigg[\frac{1-R}{q}\theta^{\text{M,*}}(X)\bigg]\\
         &= E\bigg[\frac{1-R}{q}\Big\{E^*\Big(\tilde{r}^*(M,X)\mid A=1,X,R=1\Big)-E^*\Big(\tilde{r}^*(M,X)\mid A=0,X,R=1\Big)\Big\}\bigg]\\
         &= E\bigg[\frac{1-R}{q}\Big\{\mu_2^*(1,X)-\mu_2^*(0,X)\Big\}\bigg]\\
         &=E\bigg[\frac{1-R}{q}\Big\{\mu_2(1,X)-\mu_2(0,X)\Big\}\bigg]+E\bigg[\frac{1-R}{q}\Big\{\Big(\mu_2^*(1,X)-\mu_2^*(0,X) \Big)-\Big( \mu_2(1,X)-\mu_2(0,X)\Big) \Big\}\bigg]\\
         &\triangleq \theta^\text{M} + D_{11}.
     \end{align*}
     For the term $D_2$, we have
     \begin{align*}
         D_2 &= E\bigg[\frac{1-R}{q}\pi_2^*(Z,X)\big\{Y-\mu_1^*(M,X)\big\}\bigg]\\
         &=E\bigg[\frac{1-R}{q}\pi_2^*(Z,X)\big\{\mu_1(M,X)-\mu_1^*(M,X)\big\}\bigg]\\
         &=E\bigg[\frac{1-R}{q}\big\{\pi_2^*(Z,X)-\pi_2(Z,X)\big\}\big\{\mu_1(M,X)-\mu_1^*(M,X)\big\}\bigg]+E\bigg[\frac{1-R}{q}\pi_2(Z,X)\big\{\mu_1(M,X)-\mu_1^*(M,X)\big\}\bigg]\\
         &\triangleq D_{21}+D_{22}.
     \end{align*}
     Consider the term $D_{22}$, we have
     \begin{align*}
         D_{22} &=E\bigg[\frac{1-R}{q}\pi_2(Z,X)\big\{\mu_1(M,X)-\mu_1^*(M,X)\big\}\bigg]\\
         &=E\bigg[\frac{1-R}{q}E\big\{\pi_2(Z,X)\mid M,X,R=0\big\}\big\{\mu_1(M,X)-\mu_1^*(M,X)\big\}\bigg]\\
         &=E\bigg[\frac{1-R}{q}\frac{p(M\mid A=1,X,R=1)-p(M\mid A=0,X,R=1)}{p(M\mid X,R=0)}\big\{\mu_1(M,X)-\mu_1^*(M,X)\big\}\bigg]\\
         &=E\bigg[\frac{1-R}{q}E\bigg\{\frac{p(M\mid A=1,X,R=1)-p(M\mid A=0,X,R=1)}{p(M\mid X,R=0)}\big(\mu_1(M,X)-\mu_1^*(M,X)\big)\mid X, R=0\bigg\}\bigg]\\
         &=E\bigg[\frac{1-R}{q}E\bigg\{\frac{R}{\pi(X)}\bigg(\frac{A}{e(X)}-\frac{1-A}{1-e(X)}\bigg)\big(\mu_1(M,X)-\mu_1^*(M,X)\big)\mid X\bigg\}\bigg]\\
         &= E\bigg[\frac{R}{q}\pi_1(A,X)\big\{\mu_1(M,X)-\mu_1^*(M,X)\big\}\bigg].
     \end{align*}
     For the term $D_3$, we have
     \begin{align*}
         D_3 &= E\bigg[\frac{R}{q}\pi_1^*(A,X)\Big\{\mu_1^*(M,X)-\mu_2^*(A,X)\Big\}\bigg]\\
         &=E\bigg[\frac{R}{q}\pi_1^*(A,X)\Big\{\mu_1^*(M,X)-\mu_1(M,X)\Big\}\bigg] + E\bigg[\frac{R}{q}\pi_1^*(A,X)\Big\{\mu_1(M,X)-\mu_2^*(A,X)\Big\}\bigg]\\
         &=E\bigg[\frac{R}{q}\pi_1^*(A,X)\Big\{\mu_1^*(M,X)-\mu_1(M,X)\Big\}\bigg] + E\bigg[\frac{R}{q}\Big\{\pi_1^*(A,X)-\pi_1(A,X)\Big\}\Big\{\mu_1(M,X)-\mu_2^*(A,X)\Big\}\bigg]\\
         &~~~~~~~~~~~~~+E\bigg[\frac{R}{q}\pi_1(A,X)\Big\{\mu_1(M,X)-\mu_2^*(A,X)\Big\}\bigg]\\
         &=E\bigg[\frac{R}{q}\pi_1^*(A,X)\Big\{\mu_1^*(M,X)-\mu_1(M,X)\Big\}\bigg] + E\bigg[\frac{R}{q}\Big\{\pi_1^*(A,X)-\pi_1(A,X)\Big\}\Big\{\mu_2(A,X)-\mu_2^*(A,X)\Big\}\bigg]\\
         &~~~~~~~~~~~~~+E\bigg[\frac{R}{q}\pi_1(A,X)\Big\{\mu_2(A,X)-\mu_2^*(A,X)\Big\}\bigg]\\
         &\triangleq D_{31}+D_{32}+D_{33},
     \end{align*}
     then
     \begin{align*}
         D_{31}+D_{22}&= E\bigg[\frac{R}{q}\Big\{\pi_1^*(A,X)-\pi_1(A,X)\Big\}\Big\{\mu_1^*(M,X)-\mu_1(M,X)\Big\}\bigg].
     \end{align*}
     Next, we analyze the term $D_{33}$
     \begin{align*}
         D_{33}
         &=E\bigg[\frac{R}{q}\pi_1(A,X)\Big\{\mu_2(A,X)-\mu_2^*(A,X)\Big\}\bigg]\\
         &=E\bigg[\frac{R}{q}\frac{1-\pi(X)}{\pi(X)}\bigg\{\frac{A}{e(X)}-\frac{1-A}{1-e(X)}\bigg\}\Big\{\mu_2(A,X)-\mu_2^*(A,X)\Big\}\bigg]\\
         &=E\bigg[\frac{R}{q}\frac{1-\pi(X)}{\pi(X)}\bigg\{\frac{A}{e(X)}-\frac{1-A}{1-e(X)}\bigg\}\Big\{\mu_2(A,X)-\mu_2^*(A,X)\Big\}\bigg]\\
         &=E\bigg[\frac{1-R}{q}E\bigg\{\bigg(\frac{A}{e(X)}-\frac{1-A}{1-e(X)}\bigg)\Big(\mu_2(A,X)-\mu_2^*(A,X)\Big)\mid X,R=1\bigg\}\bigg]\\
         &= -E\bigg[\frac{1-R}{q}\Big\{\Big(\mu_2^*(1,X)-\mu_2^*(0,X) \Big)-\Big( \mu_2(1,X)-\mu_2(0,X)\Big) \Big\}\bigg].
     \end{align*}
     Therefore, we have
     \begin{align*}
         D_{11}+D_{33} =0,
     \end{align*}
     and combining $D_1$ to $D_3$, we have
     \begin{align*}
         E\Big\{\varphi^{\text{M},*}(O)\Big\}&= D_1+D_2+D_3-\theta^{\text{M}}\\
         &= \theta^{\text{M}}+D_{11}+D_{21}+D_{22}+D_{31}+D_{32}+D_{33}-\theta^{\text{M}}\\
         &=E\bigg[\frac{1-R}{q}\big\{\pi_2^*(Z,X)-\pi_2(Z,X)\big\}\big\{\mu_1(M,X)-\mu_1^*(M,X)\big\}\bigg]\\ 
         &~~~~~~~~~+ E\bigg[\frac{R}{q}\Big\{\pi_1^*(A,X)-\pi_1(A,X)\Big\}\Big\{\mu_1^*(M,X)-\mu_1(M,X)\Big\}\bigg]\\
         &~~~~~~~~~+ E\bigg[\frac{R}{q}\Big\{\pi_1^*(A,X)-\pi_1(A,X)\Big\}\Big\{\mu_2(A,X)-\mu_2^*(A,X)\Big\}\bigg].
     \end{align*}
     \paragraph{Proof of the consistency.} It can be shown that if at least one of the model sets $\{\mathcal M_1^\text{M}, \mathcal M_2^\text{M}, \mathcal M_3^\text{M}\}$ holds, $E\Big\{\varphi^{\text{M},*}(O)\Big\}=0$. It remains to establish the consistency of the plug-in estimator
\[
\widehat{\theta}^M
=
\mathbb P_n\left\{\psi^M(O;\widehat{\alpha}^M)\right\}.
\]
Recall that
\[
\widehat{\alpha}^M \xrightarrow{p} \alpha^{M,*}.
\]
Let $\mathcal{N}(\alpha^{M,*})$ be a compact neighborhood of
$\alpha^{M,*}$. Since for almost every $O$,
$\psi^M(O;\alpha^M)$ is continuous in $\alpha^M$ on
$\mathcal{N}(\alpha^{M,*})$, and that there exists an integrable
function $H(O)$, not depending on $\alpha^M$, such that
\[
\sup_{\alpha^M\in\mathcal{N}(\alpha^{M,*})}
\left|
\psi^M(O;\alpha^M)
\right|
\leq H(O),
\qquad
E\{H(O)\}<\infty.
\]
By Theorem 6.2 in \citet{boos2013essential}, we have
\[
\sup_{\alpha^M\in\mathcal{N}(\alpha^{M,*})}
\left|
\mathbb P_n\{\psi^M(O;\alpha^M)\}
-
\mathbb E\{\psi^M(O;\alpha^M)\}
\right|
\xrightarrow{p}0.
\]
Since
\[
\widehat{\alpha}^M \xrightarrow{p}\alpha^{M,*},
\]
we have
\[
P\left\{
\widehat{\alpha}^M
\in
\mathcal{N}(\alpha^{M,*})
\right\}
\to 1.
\]
Therefore,
\[
\begin{aligned}
&
\left|
\mathbb P_n\{\psi^M(O;\widehat{\alpha}^M)\}
-
\mathbb E\{\psi^M(O;\widehat{\alpha}^M)\}
\right|
\\
&\qquad\leq
\sup_{\alpha^M\in\mathcal{N}(\alpha^{M,*})}
\left|
\mathbb P_n\{\psi^M(O;\alpha^M)\}
-
\mathbb E\{\psi^M(O;\alpha^M)\}
\right|
=
o_p(1).
\end{aligned}
\]
Moreover, by the
dominated convergence theorem, the mapping
\[
\alpha^M
\mapsto
\mathbb E\{\psi^M(O;\alpha^M)\}
\]
is continuous at $\alpha^{M,*}$. Hence, by
$\widehat{\alpha}^M\xrightarrow{p}\alpha^{M,*}$ and the continuous
mapping theorem,
\[
\mathbb E\{\psi^M(O;\widehat{\alpha}^M)\}
-
\mathbb E\{\psi^M(O;\alpha^{M,*})\}
=
o_p(1).
\]
Combining the above two results,
\[
\begin{aligned}
\widehat{\theta}^M
-
\mathbb E\{\psi^M(O;\alpha^{M,*})\}
&=
\mathbb P_n\{\psi^M(O;\widehat{\alpha}^M)\}
-
\mathbb E\{\psi^M(O;\widehat{\alpha}^M)\}
\\
&\quad+
\mathbb E\{\psi^M(O;\widehat{\alpha}^M)\}
-
\mathbb E\{\psi^M(O;\alpha^{M,*})\}
\\
&=
o_p(1).
\end{aligned}
\]
Therefore,
\[
\widehat{\theta}^M
=
\mathbb E\{\psi^M(O;\alpha^{M,*})\}
+
o_p(1).
\]
As established above, if any one of
$\mathcal{M}_1^M$, $\mathcal{M}_2^M$, or $\mathcal{M}_3^M$
holds, then
\[
\mathbb E\{\psi^M(O;\alpha^{M,*})\}
=
\theta^M.
\]
It follows that
\[
\widehat{\theta}^M
=
\theta^M+o_p(1),
\]
and hence
\[
\widehat{\theta}^M
\xrightarrow{p}
\theta^M.
\]
\end{proof}

 \paragraph{Proof of Asymptotic Normality.} 
\begin{assumption}\label{ass:Regular-mediated-normality-parametric}
    Let $\alpha^{M,*}$ be the probability limit of $\hat\alpha^M$ and $\zeta^M_{0}=(\theta^M,{\alpha^{M,*}}^\top)^\top$, then
    \begin{enumerate}
  \item[(C1)] $\Psi^M(O;\zeta^M)$ is twice continuously differentiable in a
  neighborhood $\mathcal N(\zeta^M_{0})$ of $\zeta^M_{0}$.
  \item[(C2)]There exists a measurable function $g^M(o)$, possibly
  depending on $\zeta^M_{0}$, such that
  \[
    \E\{g^M(O)\}<\infty
  \]
  and, for every $\zeta^M\in\mathcal N(\zeta_{M,0})$ and all
  $j,k,l\in\{1,\ldots,d^M\}$,
  \[
    \left|
    \frac{\partial^2\Psi^M_{l}(o;\zeta^M)}
         {\partial\zeta^M_{j}\partial\zeta^M_{k}}
    \right|
    \leq g_M(o).
  \]
  
  \item[(C3)] The matrices
  \[
    A^M
    =
    -\E\!\bigg\{\frac{\partial\Psi^M(O; \zeta^M)}{\partial {\zeta^M}^\top}
    \mid_{\zeta^M=\zeta^M_0}\bigg\},
    \qquad
    B^M
    =
    \E\!\left\{
      \Psi^M(O;\zeta^M_{0})
      \Psi^M(O;\zeta^M_{0})^\top
    \right\}
  \]
  exist, $A^M$ is nonsingular, and $B^M$ is finite.
\end{enumerate}
\end{assumption}

\begin{theorem}[Asymptotic Normality]
Suppose that Assumption \ref{ass:overlap}, \ref{ass:regular-parametric-mediated} and \ref{ass:Regular-mediated-normality-parametric} hold. If any one of
$\mathcal M_1^M$, $\mathcal M_2^M$, or $\mathcal M_3^M$ is correctly
specified, then
\[
  \sqrt n(\widehat\theta^M-\theta^M)
  \ \xrightarrow{d}\
  N(0,V^M),
\]
where
\[
  V^M
  =
  {c_1}^\top {A^M}^{-1}B^M{A^M}^{-\top}c_1, ~~~~~c_1=(1,0,\ldots,0)^\top
\]
\end{theorem}
\begin{proof}
    The multiple-robustness calculation in the proof of Theorem \ref{thm:mediated-robustness} shows
that, under any model in
$\mathcal M_{\mathrm{union}}^M=\bigcup_{k=1}^3\mathcal M_k^M$,
\[
  \E\!\left\{
    \varphi^M(O;\theta^M,\alpha^{M,*})
  \right\}=0.
\]
Because the nuisance estimators solve the equations used to define them, based on the standard M-estimation arguments, we have
$$\E\{S^M(O;\alpha^{M,*})\}=0,$$ hence
\[
  \E\!\left\{
    \Psi^M(O;\zeta^M_{0})
  \right\}=0.
\]
Moreover, Equation \eqref{eqn;empirical-estimating-function-mediated} gives
$$\Pn\{\Psi^M(O;\widehat\zeta^M)\}=0 = o_p(n^{-1/2}).$$ Since (C1)-(C3) in
Assumption \ref{ass:Regular-mediated-normality-parametric} satisfy the conditions required by
Theorem 7.2 in \citet{boos2013essential}, we have
\[
  \sqrt n(\widehat\zeta^M-\zeta^M_{0})
  \ \xrightarrow{d}\
  N\!\left(0,{A^M}^{-1}B^M{A^M}^{-\top}\right),
\]
and then
\[
  \sqrt n(\widehat\theta^M-\theta^M)
  \ \xrightarrow{d}\
  N(0,V^M),
\]
which completes the proof.
\end{proof}

\subsection{Proof of Theorem \ref{thm:robustness-direct}}\label{sec:proof-of-robustness-direct}
Let
\[
\begin{aligned}
  \Delta^D(\Theta^D)
  =
  \bigl\{&
    \pi(X;\theta_1),
    e(X;\theta_2),
    \omega^D(Z,X;\theta_6),
    \widetilde r(M,X;\theta_4),
    \mu_Y(X;\theta_7),\\
  & \mu_M(X,R;\theta_8),
    \mu_{\widetilde r}(X;\theta_9),
    \mu_{\eta_Y}(X;\theta_{10}),
    \mu_{\eta_A}(X;\theta_{11}),
    \mu_{\eta_{\widetilde r}}(X;\theta_{12})
  \bigr\}
\end{aligned}
\]denote the collection of nuisance functions, where
\[
  \Theta^D
  =
  (\theta_1^\top,\theta_2^\top,\theta_4^\top,\theta_6^\top,
   \theta_7^\top,\theta_8^\top,\theta_9^\top,\theta_{10}^\top,
   \theta_{11}^\top,\theta_{12}^\top)^\top.
\]
Based on the estimating procedure described in the manuscript, we
obtain
\[
  \widehat\theta^D
  =
  \Pn\{\widehat\psi^D(O)\}.
\]
Define
\[
  \alpha^D
  =
  \bigl((\Theta^D)^\top,q\bigr)^\top,
  \qquad
  \zeta^D
  =
  \bigl(\theta^D,(\alpha^D)^\top\bigr)^\top,
  \qquad
  d^D=\dim(\zeta^D).
\]

Let $S^D(O;\alpha^D)$ collect the estimating functions used for the
nuisance parameters. We divide the nuisance estimating functions
into four blocks:
\[
\begin{aligned}
  S^D(O;\alpha^D)
  =
  \bigl\{&
    S_{\mathrm{ps}}(O;\theta_1,\theta_2)^\top,
    S_{\mathrm{br}}^D
      (O;\theta_1,\theta_4,\theta_6,\theta_8,\theta_{11})^\top,\\
  & S_{\mathrm{cm}}^D(O;\Theta^D)^\top,
    S_q(O;q)
  \bigr\}^\top,
\end{aligned}
\]
where
\begin{align*}
  S_{\mathrm{ps}}(O;\theta_1,\theta_2)
  &=
  \left\{
    S_\pi(O;\theta_1)^\top,
    S_e(O;\theta_2)^\top
  \right\}^\top,\\
  S_{\mathrm{br}}^D
    (O;\theta_1,\theta_4,\theta_6,\theta_8,\theta_{11})
  &=
  \left\{
    S_\omega^D(O;\theta_1,\theta_6,\theta_8,\theta_{11})^\top,
    S_{\widetilde r}(O;\theta_4)^\top
  \right\}^\top,\\
  S_{\mathrm{cm}}^D(O;\Theta^D)
  &=
  \left\{
  \begin{aligned}
    &S_{\mu_Y}(O;\theta_7)^\top,
     S_{\mu_M}(O;\theta_8)^\top,
     S_{\mu_{\widetilde r}}(O;\theta_4,\theta_9)^\top,\\
    &S_{\mu_{\eta_Y}}(O;\theta_7,\theta_8,\theta_{10})^\top,
     S_{\mu_{\eta_A}}(O;\theta_2,\theta_8,\theta_{11})^\top,\\
    &S_{\mu_{\eta_{\widetilde r}}}
       (O;\theta_4,\theta_8,\theta_9,\theta_{12})^\top
  \end{aligned}
  \right\}^\top,\\
  S_q(O;q)
  &=(1-R)-q.
\end{align*}
Here, $S_\pi$ and $S_e$ are the likelihood scores for the working
models $\pi(X;\theta_1)$ and $e(X;\theta_2)$, respectively.
The dependence of the remaining estimating functions on previously
estimated nuisance parameters is made explicit below.\\
Define the generated residual products
\begin{align*}
  \eta_A(O;\theta_2,\theta_8)
  &=
  \{A-e(X;\theta_2)\}
  \{M-\mu_M(X,R;\theta_8)\},
  \\
  \eta_Y(O;\theta_7,\theta_8)
  &=
  \{Y-\mu_Y(X;\theta_7)\}
  \{M-\mu_M(X,R;\theta_8)\},
  \\
  \eta_{\widetilde r}(O;\theta_4,\theta_8,\theta_9)
  &=
  \{\widetilde r(M,X;\theta_4)
     -\mu_{\widetilde r}(X;\theta_9)\}
  \{M-\mu_M(X,R;\theta_8)\}.
\end{align*}
The estimating functions for $\omega^D(Z,X; \theta_6)$ and $\tilde{r}(M,X;\theta_4)$ can be written as
\begin{align*}
  S_\omega^D(O;\theta_1,\theta_6,\theta_8,\theta_{11})
  &=
  D_3(M,X)
  \left\{
    \frac{1-R}{1-\pi(X;\theta_1)}
      \omega^D(Z,X;\theta_6)
    +
    \frac{R}{\pi(X;\theta_1)}
    \frac{M-\mu_M(X,1;\theta_8)}
         {\mu_{\eta_A}(X;\theta_{11})}
  \right\},
  \\
  S_{\widetilde r}(O;\theta_4)
  &=
  D_4(Z,X)(1-R)
  \{Y-\widetilde r(M,X;\theta_4)\}.
\end{align*}
Let
$H_9(X),\ldots,H_{12}(X)$ be user-specified function vectors
of the appropriate dimensions, and define
\begin{align*}
  S_{\mu_{\widetilde r}}(O;\theta_4,\theta_9)
  &=
  R H_9(X)
  \{\widetilde r(M,X;\theta_4)
     -\mu_{\widetilde r}(X;\theta_9)\},
  \\
  S_{\mu_{\eta_Y}}(O;\theta_7,\theta_8,\theta_{10})
  &=
  (1-R)H_{10}(X)
  \{\eta_Y(O;\theta_7,\theta_8)
     -\mu_{\eta_Y}(X;\theta_{10})\},
  \\
  S_{\mu_{\eta_A}}(O;\theta_2,\theta_8,\theta_{11})
  &=
  R H_{11}(X)
  \{\eta_A(O;\theta_2,\theta_8)
     -\mu_{\eta_A}(X;\theta_{11})\},
  \\
  S_{\mu_{\eta_{\widetilde r}}}
    (O;\theta_4,\theta_8,\theta_9,\theta_{12})
  &=
  R H_{12}(X)
  \{\eta_{\widetilde r}(O;\theta_4,\theta_8,\theta_9)
     -\mu_{\eta_{\widetilde r}}(X;\theta_{12})\}.
\end{align*}
Define the joint estimating function as
\[
  \Psi^D(O;\zeta^D)
  =
  \left\{
    \varphi^D(O;\theta^D,\alpha^D),
    S^D(O;\alpha^D)^\top
  \right\}^\top.
\]
By construction, the estimator $\widehat\zeta^D$ satisfies
\begin{align}\label{eq:empirical-estimating-function-direct}
    \Pn\{\Psi^D(O;\widehat\zeta^D)\}=0.
\end{align}

\begin{assumption}[Regularity conditions for parametric estimation]\label{ass:regular-parametric-directed}
Let $\mathcal{A}^D$ denote $\alpha^D$'s parameter space, then

\begin{enumerate}
    \item[(1)] The parameter space $\mathcal{A}^D$ is compact.

    \item[(2)] The population estimating equation
    \[
    E\left\{S^D(O;\alpha^D)\right\}=0
    \]
    has a unique solution $\alpha^{D,*}\in\mathcal{A}^D$.

    \item[(3)] For almost every $O$, each component of
    $S^D(O;\alpha^D)$ is continuous in $\alpha^D$.
    Moreover, for each component $S_j^D$, there exists an
    integrable function $H_j(O)$, not depending on $\alpha^D$,
    such that
    \[
    \sup_{\alpha^D\in\mathcal{A}^D}
    \left|S_j^D(O;\alpha^D)\right|
    \leq H_j(O),
    \qquad
    E\left\{H_j(O)\right\}<\infty.
    \]

    \item[(4)] The function $\psi^D(O;\alpha^D)$ is continuous in
    $\alpha^D$ in a neighborhood $\mathcal{N}(\alpha^{D,*})$
    of $\alpha^{D,*}$. In addition, there exists an integrable
    function $H(O)$ such that
    \[
    \sup_{\alpha^D\in\mathcal{N}(\alpha^{D,*})}
    \left|\psi^D(O;\alpha^D)\right|
    \leq H(O),
    \qquad
    E\left\{H(O)\right\}<\infty.
    \]
\end{enumerate}
\end{assumption}

Under Assumption \ref{ass:regular-parametric-directed}(1)-(3), according to the Theorem 7.1 in \citet{boos2013essential}, the estimators $\hat\Theta$ converge in probability to fixed constants $\Theta^*$ regardless of whether the corresponding models are correct or not. In the following, we denote the limit of the $\Delta^{\text{D}}$ as $\Delta^{\text{D},*}$ such that $$\Delta^{\text{D},*} = \Big(e^*(X),\mu_M^*(X,R),\mu_Y^*(X), \tilde{r}^*(M,X), \pi^*(X), \omega^{\text{D},*}(Z,X), \mu^*_{\tilde{r}^*}(X,1), \mu^*_{\eta_Y^*}(X), \mu^*_{\eta_A^*}(X), \mu^*_{\eta^*_{\tilde{r}^*}}(X)\Big).$$ 
\paragraph{Expression of Influence Function $\varphi^{\text{D}}$.} We have
\begin{align*}
    E\Big\{\varphi^{\text{D},*}(O)\Big\}&=E\bigg[ \frac{1-R}{q}\big\{\theta^{\text{D, *}}(X)-\theta^{\text{D}}\big\} 
    +\frac{1-R}{q}\omega^{\text{D},*}(Z,X)\big\{Y-\tilde{r}^*(M,X)\big\}\\
         &~~~~~~~~~~+ \frac{1-R}{q}\frac{\eta_Y^*(Y,M,X,R)-\mu_{\eta_Y^*}^*(X)}{\mu_{\eta_A^*}^*(X)}\\
       &~~~~~-\frac{R}{q}\frac{1-\pi^*(X)}{\pi^*(X)}\frac{1}{\mu_{\eta_A^*}^*(X)}\Big\{\theta^{\text{D},*}(X)\Big(\eta_{A}^*(A,M,X,R)-\mu_{\eta_A^*}^*(X)\Big)+\eta^*_{\tilde{r}^*}(M,X,R)-\mu^*_{\eta^*_{\tilde{r}^*}}(X)\Big\}\bigg]\\
       &=E\bigg\{ \frac{1-R}{q}\frac{\mu_{\eta_Y^*}^*(X)}{\mu_{\eta_A^*}^*(X)}\bigg\}-E\bigg\{ \frac{1-R}{q}\frac{\mu_{\eta^*_{\tilde{r}^*}}^*(X)}{\mu_{\eta_A^*}^*(X)}\bigg\}-\theta^{\text{D}}
    +E\bigg[\frac{1-R}{q}\omega^{\text{D},*}(Z,X)\big\{Y-\tilde{r}^*(M,X)\big\}\bigg]\\
         &~~~~~~~~~~+ E\bigg\{\frac{1-R}{q}\frac{\eta_Y^*(Y,M,X,R)-\mu_{\eta_Y}^*(X)}{\mu_{\eta_A^*}^*(X)}\bigg\}\\
       &~-E\bigg[\frac{R}{q}\frac{1-\pi^*(X)}{\pi^*(X)}\frac{1}{\mu_{\eta_A^*}^*(X)}\Big\{\theta^{\text{D},*}(X)\Big(\eta_{A}^*(A,M,X,R)-\mu_{\eta_A^*}^*(X)\Big)+\eta^*_{\tilde{r}^*}(M,X,R)-\mu^*_{\eta^*_{\tilde{r}^*}}(X)\Big\}\bigg]\\
       &= A_1-A_2+A_3+A_4-A_5-A_6-\theta^{\text{D}}.
\end{align*}
First, we analyze the terms $A_1$ and $A_2$, we have
\begin{align*}
    A_1 &= E\bigg\{ \frac{1-R}{q}\frac{\mu_{\eta_Y^*}^*(X)}{\mu_{\eta_A^*}^*(X)}\bigg\}\\
    &= E\bigg[\frac{1-R}{q}\bigg\{\frac{1}{\mu^*_{\eta_A^*}(X)}-\frac{1}{\mu_{\eta_A}(X)}\bigg\}\mu^*_{\eta^*_Y}(X)\bigg]+E\bigg[\frac{1-R}{q}\frac{1}{\mu_{\eta_A}(X)}\mu^*_{\eta^*_Y}(X)\bigg]\\
    &=E\bigg[\frac{1-R}{q}\bigg\{\frac{1}{\mu^*_{\eta_A^*}(X)}-\frac{1}{\mu_{\eta_A}(X)}\bigg\}\mu^*_{\eta^*_Y}(X)\bigg]+E\bigg[\frac{1-R}{q}\frac{1}{\mu_{\eta_A}(X)}\Big\{\mu^*_{\eta^*_Y}(X)-\mu_{\eta_Y}(X)\Big\}\bigg]\\
    &~~~~~~~~+E\bigg[\frac{1-R}{q}\frac{1}{\mu_{\eta_A}(X)}\mu_{\eta_Y}(X)\bigg]\\
    &=A_{11}+A_{12}+A_{13},\\
    A_2 &= E\bigg\{ \frac{1-R}{q}\frac{\mu_{\eta^*_{\tilde{r}^*}}^*(X)}{\mu_{\eta_A^*}^*(X)}\bigg\}\\
    &= E\bigg[\frac{1-R}{q}\bigg\{\frac{1}{\mu^*_{\eta_A^*}(X)}-\frac{1}{\mu_{\eta_A}(X)}\bigg\}\mu^*_{\eta^*_{\tilde{r}^*}}(X)\bigg]+E\bigg[\frac{1-R}{q}\frac{1}{\mu_{\eta_A}(X)}\mu^*_{\eta^*_{\tilde{r}^*}}(X)\bigg]\\
    &=E\bigg[\frac{1-R}{q}\bigg\{\frac{1}{\mu^*_{\eta_A^*}(X)}-\frac{1}{\mu_{\eta_A}(X)}\bigg\}\mu^*_{\eta^*_{\tilde{r}^*}}(X)\bigg]+E\bigg[\frac{1-R}{q}\frac{1}{\mu_{\eta_A}(X)}\Big\{\mu^*_{\eta^*_{\tilde{r}^*}}(X)-\mu_{\eta_{\tilde{r}}}(X)\Big\}\bigg]\\
    &~~~~~~~~+E\bigg[\frac{1-R}{q}\frac{1}{\mu_{\eta_A}(X)}\mu_{\eta_{\tilde{r}}}(X)\bigg]\\
    &= A_{21}+A_{22}+A_{23},
    \end{align*}
    then by the definition of $\theta^{\text{D}}(X)$, we have
    \begin{align*}
        A_{13}-A_{23} = E\bigg[\frac{1-R}{q}\frac{1}{\mu_{\eta_A}(X)}\mu_{\eta_Y}(X)\bigg]-E\bigg[\frac{1-R}{q}\frac{1}{\mu_{\eta_A}(X)}\mu_{\eta_{\tilde{r}}}(X)\bigg]
        = E\bigg[\frac{1-R}{q}\theta^{\text{D}}(X)\bigg] = \theta^{\text{D}},
    \end{align*}
    and 
    \begin{align*}
        A_{11}-A_{21} &=E\bigg[\frac{1-R}{q}\bigg\{\frac{1}{\mu^*_{\eta_A^*}(X)}-\frac{1}{\mu_{\eta_A}(X)}\bigg\}\mu^*_{\eta^*_Y}(X)\bigg]-E\bigg[\frac{1-R}{q}\bigg\{\frac{1}{\mu^*_{\eta_A^*}(X)}-\frac{1}{\mu_{\eta_A}(X)}\bigg\}\mu^*_{\eta^*_{\tilde{r}^*}}(X)\bigg]\\
        &=E\bigg[\frac{1-R}{q}\frac{1}{\mu^*_{\eta_A^*}(X)\mu_{\eta_A}(X)}\Big\{\mu_{\eta_A}(X)-\mu^*_{\eta_A^*}(X)\Big\}\Big\{\mu^*_{\eta^*_Y}(X)-\mu^*_{\eta^*_{\tilde{r}^*}}(X)\Big\}\bigg]
    \end{align*}
    Next, we consider $A_3$ and $A_4$, we obtain
    \begin{align*}
    A_3&=E\bigg[\frac{1-R}{q}\omega^{\text{D},*}(Z,X)\big\{Y-\tilde{r}^*(M,X)\big\}\bigg]\\ 
    &= E\bigg[\frac{1-R}{q}\omega^{\text{D},*}(Z,X)\big\{\tilde{r}(M,X)-\tilde{r}^*(M,X)\big\}\bigg]\\
    &= E\bigg[\frac{1-R}{q}\big\{\omega^{\text{D},*}(Z,X)-\omega^{\text{D}}(Z,X)\big\}\big\{\tilde{r}(M,X)-\tilde{r}^*(M,X)\big\}\bigg] + E\bigg[\frac{1-R}{q}\omega^{\text{D}}(Z,X)\big\{\tilde{r}(M,X)-\tilde{r}^*(M,X)\big\}\bigg]\\
    &= A_{31}+A_{32},\\
    A_4&=E\bigg[\frac{1-R}{q}\frac{\eta_Y^*(Y,M,X,R)-\mu_{\eta_Y^*}^*(X)}{\mu_{\eta_A^*}^*(X)}\bigg]\\
    &=E\bigg[\frac{1-R}{q}\frac{\mu_{\eta_Y^*}(X)-\mu_{\eta_Y^*}^*(X)}{\mu_{\eta_A^*}^*(X)}\bigg]\\
    &= E\bigg[\frac{1-R}{q}\bigg\{\frac{1}{\mu_{\eta_A^*}^*(X)}-\frac{1}{\mu_{\eta_A}(X)}\bigg\}\Big\{\mu_{\eta_Y^*}(X)-\mu_{\eta_Y^*}^*(X)\Big\}\bigg]+E\bigg[\frac{1-R}{q}\frac{1}{\mu_{\eta_A}(X)}\Big\{\mu_{\eta_Y^*}(X)-\mu_{\eta_Y^*}^*(X)\Big\}\bigg]\\
    &= A_{41}+A_{42}.
    \end{align*}
    For the terms $A_{32}, A_{12}$ and $A_{42}$, we have
    \begin{align*}
        A_{32}&=E\bigg[\frac{1-R}{q}\omega^{\text{D}}(Z,X)\big\{\tilde{r}(M,X)-\tilde{r}^*(M,X)\big\}\bigg]\\
        &= E\bigg[\frac{1-R}{q}E\Big\{\omega^{\text{D}}(Z,X)\mid M,X,R=0\Big\}\big\{\tilde{r}(M,X)-\tilde{r}^*(M,X)\big\}\bigg]\\
        &= -E\bigg[\frac{1-R}{q}\Big\{\frac{M-\mu_M(X,1)}{\mu_{\eta_A}(X)}\frac{p(M\mid X,R=1)}{p(M\mid X,R=0)}\Big\}\big\{\tilde{r}(M,X)-\tilde{r}^*(M,X)\big\}\bigg]\\
        &=-E\bigg[\frac{1-R}{q}\frac{1}{\mu_{\eta_A}(X)}E\Big\{\Big(M-\mu_M(X,1)\Big)\Big(\tilde{r}(M,X)-\tilde{r}^*(M,X)\Big)\mid X,R=1\Big\}\bigg]\\
        A_{12}+A_{42}&= E\bigg[\frac{1-R}{q}\frac{1}{\mu_{\eta_A}(X)}\Big\{\mu^*_{\eta^*_Y}(X)-\mu_{\eta_Y}(X)\Big\}\bigg]+E\bigg[\frac{1-R}{q}\frac{1}{\mu_{\eta_A}(X)}\Big\{\mu_{\eta_Y^*}(X)-\mu_{\eta_Y^*}^*(X)\Big\}\bigg]\\
        &= E\bigg[\frac{1-R}{q}\frac{1}{\mu_{\eta_A}(X)}\Big\{\mu_{\eta_Y^*}(X)-\mu_{\eta_Y}(X)\Big\}\bigg]\\
        &=E\bigg[\frac{1-R}{q}\frac{1}{\mu_{\eta_A}(X)}E\Big\{\Big(M-\mu_M^*(X,0)\Big)\Big(Y-\mu_Y^*(X)\Big)-\Big(M-\mu_M(X,0)\Big)\Big(Y-\mu_Y(X)\Big)\mid X,R=0\Big\}\bigg]\\
        &=E\bigg[\frac{1-R}{q}\frac{1}{\mu_{\eta_A}(X)}\Big\{\Big(M-\mu_M(X,0)+\mu_M(X,0)-\mu_M^*(X,0)\Big)\Big(Y-\mu_Y^*(X)\Big)\\
        &~~~~~~~~~~~~~~~~~~~~~~~~~~~~~~~-\Big(M-\mu_M(X,0)\Big)\Big(Y-\mu_Y(X)\Big)\Big\}\bigg]\\
        &=E\bigg[\frac{1-R}{q}\frac{1}{\mu_{\eta_A}(X)}\Big\{\Big(M-\mu_M(X,0)\Big)\Big(\mu_Y(X)-\mu_Y^*(X)\Big)+\Big(\mu_M(X,0)-\mu_M^*(X,0)\Big)\Big(Y-\mu_Y^*(X)\Big)\Big\}\bigg]\\
        &=E\bigg[\frac{1-R}{q}\frac{1}{\mu_{\eta_A}(X)}\Big\{\mu_M(X,0)-\mu_M^*(X,0)\Big\}\Big\{\mu_Y(X)-\mu_Y^*(X)\Big\}\bigg].
    \end{align*}
    For the term $A_5$ and $A_6$, we have
    \begin{align*}
    A_5&=E\bigg[\frac{R}{q}\frac{1-\pi^*(X)}{\pi^*(X)}\frac{1}{\mu_{\eta_A^*}^*(X)}\Big\{\theta^{\text{D},*}(X)\Big(\eta_{A}^*(A,M,X,R)-\mu_{\eta_A^*}^*(X)\Big)\Big\}\bigg]\\
    &=E\bigg[\frac{R}{q}\bigg\{\frac{1-\pi^*(X)}{\pi^*(X)}-\frac{1-\pi(X)}{\pi(X)}\bigg\}\frac{1}{\mu_{\eta_A^*}^*(X)}\Big\{\theta^{\text{D},*}(X)\Big(\eta_{A}^*(A,M,X,R)-\mu_{\eta_A^*}^*(X)\Big)\Big\}\bigg]\\
    &~~~~~~~~~~~~~~+E\bigg[\frac{R}{q}\frac{1-\pi(X)}{\pi(X)}\frac{1}{\mu_{\eta_A^*}^*(X)}\Big\{\theta^{\text{D},*}(X)\Big(\eta_{A}^*(A,M,X,R)-\mu_{\eta_A^*}^*(X)\Big)\Big\}\bigg]\\
    &=E\bigg[\frac{R}{q}\bigg\{\frac{1-\pi^*(X)}{\pi^*(X)}-\frac{1-\pi(X)}{\pi(X)}\bigg\}\frac{1}{\mu_{\eta_A^*}^*(X)}\Big\{\theta^{\text{D},*}(X)\Big(\eta_{A}^*(A,M,X,R)-\mu_{\eta_A^*}^*(X)\Big)\Big\}\bigg]\\
    &~~~~~~~~~~~~~~+E\bigg[\frac{R}{q}\frac{1-\pi(X)}{\pi(X)}\bigg\{\frac{1}{\mu_{\eta_A^*}^*(X)}-\frac{1}{\mu_{\eta_A}(X)}\bigg\}\Big\{\theta^{\text{D},*}(X)\Big(\eta_{A}^*(A,M,X,R)-\mu_{\eta_A^*}^*(X)\Big)\Big\}\bigg]\\
    &~~~~~~~~~~~~~~+E\bigg[\frac{R}{q}\frac{1-\pi(X)}{\pi(X)}\frac{1}{\mu_{\eta_A}(X)}\Big\{\theta^{\text{D},*}(X)\Big(\eta_{A}^*(A,M,X,R)-\mu_{\eta_A^*}^*(X)\Big)\Big\}\bigg]\\
    &=E\bigg[\frac{R}{q}\frac{\theta^{\text{D},*}(X)}{\mu_{\eta_A^*}^*(X)}\bigg\{\frac{1-\pi^*(X)}{\pi^*(X)}-\frac{1-\pi(X)}{\pi(X)}\bigg\}\Big\{\mu_{\eta_{A}^*}(X)-\mu_{\eta_A^*}^*(X)\Big\}\bigg]\\
    &~~~~~~~~~~~~~~+E\bigg[\frac{R}{q}\frac{1-\pi(X)}{\pi(X)}\theta^{\text{D},*}(X)\bigg\{\frac{1}{\mu_{\eta_A^*}^*(X)}-\frac{1}{\mu_{\eta_A}(X)}\bigg\}\Big\{\mu_{\eta_{A}^*}(X)-\mu_{\eta_A^*}^*(X)\Big\}\bigg]\\
    &~~~~~~~~~~~~~~+E\bigg[\frac{R}{q}\frac{1-\pi(X)}{\pi(X)}\frac{1}{\mu_{\eta_A}(X)\mu^*_{\eta_A^*
    }(X)}\Big\{\mu^*_{\eta^*_Y}(X)-\mu^*_{\eta^*_{\tilde{r}^*}}(X)\Big\}\Big\{\mu_{\eta_{A}^*}(X)-\mu_{\eta_A^*}^*(X)\Big\}\bigg]\\
    &= A_{51}+A_{52}+A_{53},\\
    A_6&=E\bigg[\frac{R}{q}\frac{1-\pi^*(X)}{\pi^*(X)}\frac{1}{\mu_{\eta_A^*}^*(X)}\Big\{\eta^*_{\tilde{r}^*}(M,X,R)-\mu^*_{\eta^*_{\tilde{r}^*}}(X)\Big\}\bigg]\\
    &=E\bigg[\frac{R}{q}\frac{1}{\mu_{\eta_A^*}^*(X)}\bigg\{\frac{1-\pi^*(X)}{\pi^*(X)}-\frac{1-\pi(X)}{\pi(X)}\bigg\}\Big\{\eta^*_{\tilde{r}^*}(M,X,R)-\mu^*_{\eta^*_{\tilde{r}^*}}(X)\Big\}\bigg]\\
    &~~~~~~~~+E\bigg[\frac{R}{q}\frac{1}{\mu_{\eta_A^*}^*(X)}\frac{1-\pi(X)}{\pi(X)}\Big\{\eta^*_{\tilde{r}^*}(M,X,R)-\mu^*_{\eta^*_{\tilde{r}^*}}(X)\Big\}\bigg]\\
    &=E\bigg[\frac{R}{q}\frac{1}{\mu_{\eta_A^*}^*(X)}\bigg\{\frac{1-\pi^*(X)}{\pi^*(X)}-\frac{1-\pi(X)}{\pi(X)}\bigg\}\Big\{\mu_{\eta^*_{\tilde{r}^*}}(X)-\mu^*_{\eta^*_{\tilde{r}^*}}(X)\Big\}\bigg]\\
    &~~~~~~~~+E\bigg[\frac{1-R}{q}\bigg\{\frac{1}{\mu_{\eta_A^*}^*(X)}-\frac{1}{\mu_{\eta_A}(X)}\bigg\}\Big\{\mu_{\eta^*_{\tilde{r}^*}}(X)-\mu^*_{\eta^*_{\tilde{r}^*}}(X)\Big\}\bigg]+E\bigg[\frac{1-R}{q}\frac{1}{\mu_{\eta_A}(X)}\Big\{\mu_{\eta^*_{\tilde{r}^*}}(X)-\mu^*_{\eta^*_{\tilde{r}^*}}(X)\Big\}\bigg]\\
    &=A_{61}+A_{62}+A_{63}.
\end{align*}
Therefore, we can get
\begin{align*}
    A_{22}+A_{63}&=E\bigg[\frac{1-R}{q}\frac{1}{\mu_{\eta_A}(X)}\Big\{\mu^*_{\eta^*_{\tilde{r}^*}}(X)-\mu_{\eta_{\tilde{r}}}(X)\Big\}\bigg]+E\bigg[\frac{1-R}{q}\frac{1}{\mu_{\eta_A}(X)}\Big\{\mu_{\eta^*_{\tilde{r}^*}}(X)-\mu^*_{\eta^*_{\tilde{r}^*}}(X)\Big\}\bigg]\\
    &=E\bigg[\frac{1-R}{q}\frac{1}{\mu_{\eta_A}(X)}\Big\{\mu_{\eta^*_{\tilde{r}^*}}(X)-\mu_{\eta_{\tilde{r}}}(X)\Big\}\bigg]\\
    &= E\bigg[\frac{1-R}{q}\frac{1}{\mu_{\eta_A}(X)}E\Big\{\Big(M-\mu_M^*(X,1)\Big)\Big(\tilde{r}^*(M,X)-\mu^*_{\tilde{r}^*}(X)\Big)\\
    &~~~~~~~~~~~~~~~~~~~~~~~~~~~~~~~~~~~~-\Big(M-\mu_M(X,1)\Big)\Big(\tilde{r}(M,X)-\mu_{\tilde{r}}(X)\Big)\mid X,R=1\Big\}\bigg]
\end{align*}
and
\begin{align*}
    A_{11}-A_{21}-A_{53}&=E\bigg[\frac{1-R}{q}\frac{1}{\mu^*_{\eta_A^*}(X)\mu_{\eta_A}(X)}\Big\{\mu_{\eta_A}(X)-\mu^*_{\eta_A^*}(X)\Big\}\Big\{\mu^*_{\eta^*_Y}(X)-\mu^*_{\eta^*_{\tilde{r}^*}}(X)\Big\}\bigg]\\
    &~~~~~~~~~~~~~~-E\bigg[\frac{R}{q}\frac{1-\pi(X)}{\pi(X)}\frac{1}{\mu_{\eta_A}(X)\mu^*_{\eta_A^*
    }(X)}\Big\{\mu^*_{\eta^*_Y}(X)-\mu^*_{\eta^*_{\tilde{r}^*}}(X)\Big\}\Big\{\mu_{\eta_{A}^*}(X)-\mu_{\eta_A^*}^*(X)\Big\}\bigg]\\
    &=E\bigg[\frac{1-R}{q}\frac{1}{\mu^*_{\eta_A^*}(X)\mu_{\eta_A}(X)}\Big\{\mu_{\eta_A}(X)-\mu_{\eta_A^*}(X)\Big\}\Big\{\mu^*_{\eta^*_Y}(X)-\mu^*_{\eta^*_{\tilde{r}^*}}(X)\Big\}\bigg]\\
    &=E\bigg[\frac{1-R}{q}\frac{1}{\mu^*_{\eta_A^*}(X)\mu_{\eta_A}(X)}\Big\{\mu_{\eta_A}(X)-\mu_{\eta_A^*}(X)\Big\}\Big\{\mu^*_{\eta^*_Y}(X)-\mu^*_{\eta^*_{\tilde{r}^*}}(X)\Big\}\bigg]\\
    &=-E\bigg[\frac{1-R}{q}\frac{\theta^{\text{D},*}(X)}{\mu_{\eta_A}(X)}\Big\{\mu_M(X,1)-\mu_M^*(X,1)\Big\}\Big\{e(X)-e^*(X)\Big\}\bigg],
\end{align*}
then
\begin{align*}
    A_{32}-A_{22}-A_{63}&=-E\bigg[\frac{1-R}{q}\frac{1}{\mu_{\eta_A}(X)}E\Big\{\Big(M-\mu_M(X,1)\Big)\Big(\tilde{r}(M,X)-\tilde{r}^*(M,X)\Big)\mid X,R=1\Big\}\bigg]\\
    &~~~~~~~~~-E\bigg[\frac{1-R}{q}\frac{1}{\mu_{\eta_A}(X)}E\Big\{\Big(M-\mu_M^*(X,1)\Big)\Big(\tilde{r}^*(M,X)-\mu^*_{\tilde{r}^*}(X)\Big)\\
    &~~~~~~~~~~~~~~~~~~~~~~~~~~~~~~~~~~~~~~~~~~~~~-\Big(M-\mu_M(X,1)\Big)\Big(\tilde{r}(M,X)-\mu_{\tilde{r}}(X)\Big)\mid X,R=1\Big\}\bigg]\\
    &=E\bigg[\frac{1-R}{q}\frac{1}{\mu_{\eta_A}(X)}E\Big\{\Big(M-\mu_M(X,1)\Big)\Big(\tilde{r}^*(M,X)-\mu_{\tilde{r}}(X)\Big)\mid X,R=1\Big\}\bigg]\\
    &~~~~~~~~~-E\bigg[\frac{1-R}{q}\frac{1}{\mu_{\eta_A}(X)}E\Big\{\Big(M-\mu_M^*(X,1)\Big)\Big(\tilde{r}^*(M,X)-\mu^*_{\tilde{r}^*}(X)\Big)\mid X,R=1\Big\}\bigg]\\
    &=E\bigg[\frac{1-R}{q}\frac{1}{\mu_{\eta_A}(X)}E\Big\{\Big(M-\mu_M^*(X,1)+\mu_M^*(X,1)-\mu_M(X,1)\Big)\Big(\tilde{r}^*(M,X)-\mu_{\tilde{r}}(X)\Big)\mid X,R=1\Big\}\bigg]\\
    &~~~~~~~~~-E\bigg[\frac{1-R}{q}\frac{1}{\mu_{\eta_A}(X)}E\Big\{\Big(M-\mu_M^*(X,1)\Big)\Big(\tilde{r}^*(M,X)-\mu^*_{\tilde{r}^*}(X)\Big)\mid X,R=1\Big\}\bigg]\\
    &=E\bigg[\frac{1-R}{q}\frac{1}{\mu_{\eta_A}(X)}E\Big\{\Big(M-\mu_M^*(X,1)\Big)\Big(\mu^*_{\tilde{r}^*}(X)-\mu_{\tilde{r}}(X)\Big)\mid X,R=1\Big\}\bigg]\\
    &~~~~~~~~~+E\bigg[\frac{1-R}{q}\frac{1}{\mu_{\eta_A}(X)}E\Big\{\Big(\mu_M^*(X,1)-\mu_M(X,1)\Big)\Big(\tilde{r}^*(M,X)-\mu_{\tilde{r}}(X)\Big)\mid X,R=1\Big\}\bigg]\\
    &=E\bigg[\frac{1-R}{q}\frac{1}{\mu_{\eta_A}(X)}\Big\{\mu_M(X,1)-\mu_M^*(X,1)\Big\}\Big\{\mu^*_{\tilde{r}^*}(X)-\mu_{\tilde{r}}(X)\Big\}\bigg]\\
    &~~~~~~~~~-E\bigg[\frac{1-R}{q}\frac{1}{\mu_{\eta_A}(X)}\Big\{\mu_M(X,1)-\mu_M^*(X,1)\Big\}\Big\{\mu_{\tilde{r}^*}(X)-\mu_{\tilde{r}}(X)\Big\}\bigg]\\
    &=E\bigg[\frac{1-R}{q}\frac{1}{\mu_{\eta_A}(X)}\Big\{\mu_M(X,1)-\mu_M^*(X,1)\Big\}\Big\{\mu^*_{\tilde{r}^*}(X)-\mu_{\tilde{r}^*}(X)\Big\}\bigg]
\end{align*}
Therefore, we have
\begin{align*}
    -E\Big\{\varphi^{\text{D},*}(O)\Big\}&=A_1-A_2+A_3+A_4-A_5-A_6-\theta^{\text{D}}\\
    &=(A_{11}-A_{21}-A_{53})+(A_{13}-A_{23})+(A_{12}+A_{42})+(A_{32}-A_{22}-A_{63})\\
    &~~~~~~~~~~~~~~+A_{31}+A_{41}-A_{51}-A_{52}-A_{61}-A_{62}-\theta^{\text{D}}\\
    &=E\bigg[\frac{1-R}{q}\frac{\theta^{\text{D},*}(X)}{\mu_{\eta_A}(X)}\Big\{\mu_M(X,1)-\mu_M^*(X,1)\Big\}\Big\{e(X)-e^*(X)\Big\}\bigg]+\theta^{\text{D}}\\
    &~~~~~~~~~~~~~+E\bigg[\frac{1-R}{q}\frac{1}{\mu_{\eta_A}(X)}\Big\{\mu_M(X,0)-\mu_M^*(X,0)\Big\}\Big\{\mu_Y(X)-\mu_Y^*(X)\Big\}\bigg]\\
    &~~~~~~~~~~~~~+E\bigg[\frac{1-R}{q}\frac{1}{\mu_{\eta_A}(X)}\Big\{\mu_M(X,1)-\mu_M^*(X,1)\Big\}\Big\{\mu^*_{\tilde{r}^*}(X)-\mu_{\tilde{r}^*}(X)\Big\}\bigg]\\
    &~~~~~~~~~~~~~+E\bigg[\frac{1-R}{q}\big\{\omega^{\text{D},*}(Z,X)-\omega^{\text{D}}(Z,X)\big\}\big\{\tilde{r}(M,X)-\tilde{r}^*(M,X)\big\}\bigg]\\
    &~~~~~~~~~~~~~+E\bigg[\frac{1-R}{q}\bigg\{\frac{1}{\mu_{\eta_A^*}^*(X)}-\frac{1}{\mu_{\eta_A}(X)}\bigg\}\Big\{\mu_{\eta_Y^*}(X)-\mu_{\eta_Y^*}^*(X)\Big\}\bigg]\\
    &~~~~~~~~~~~~~-E\bigg[\frac{R}{q}\frac{\theta^{\text{D},*}(X)}{\mu_{\eta_A^*}^*(X)}\bigg\{\frac{1-\pi^*(X)}{\pi^*(X)}-\frac{1-\pi(X)}{\pi(X)}\bigg\}\Big\{\mu_{\eta_{A}^*}(X)-\mu_{\eta_A^*}^*(X)\Big\}\bigg]\\
    &~~~~~~~~~~~~~-E\bigg[\frac{R}{q}\frac{1-\pi(X)}{\pi(X)}\theta^{\text{D},*}(X)\bigg\{\frac{1}{\mu_{\eta_A^*}^*(X)}-\frac{1}{\mu_{\eta_A}(X)}\bigg\}\Big\{\mu_{\eta_{A}^*}(X)-\mu_{\eta_A^*}^*(X)\Big\}\bigg]\\
    &~~~~~~~~~~~~~-E\bigg[\frac{R}{q}\frac{1}{\mu_{\eta_A^*}^*(X)}\bigg\{\frac{1-\pi^*(X)}{\pi^*(X)}-\frac{1-\pi(X)}{\pi(X)}\bigg\}\Big\{\mu_{\eta^*_{\tilde{r}^*}}(X)-\mu^*_{\eta^*_{\tilde{r}^*}}(X)\Big\}\bigg]\\
    &~~~~~~~~~~~~~-E\bigg[\frac{1-R}{q}\bigg\{\frac{1}{\mu_{\eta_A^*}^*(X)}-\frac{1}{\mu_{\eta_A}(X)}\bigg\}\Big\{\mu_{\eta^*_{\tilde{r}^*}}(X)-\mu^*_{\eta^*_{\tilde{r}^*}}(X)\Big\}\bigg]-\theta^{\text{D}}.
\end{align*}
\paragraph{Proof of the consistency.} Note that  it can be showed that if at least on of the model sets $\{\mathcal M_1^\text{D}, \mathcal M_2^\text{D}, \mathcal M_3^\text{D},M_4^\text{D}, \mathcal M_5^\text{D}\}$ holds, $E\Big\{\varphi^{\text{D},*}(O)\Big\}=0$. Similar to the proof of Theorem \ref{thm:mediated-robustness} in Section \ref{sec:proof-doubly-robust-mediated}, we have
\begin{align*}
    \hat{\theta}^D \xrightarrow{p} \theta^D,
\end{align*}
which completes the proof.

\paragraph{Proof of the Asymptotic Normality.}

\begin{assumption}
\label{ass:regular-direct-normality-parametric}
Let $\theta^{D}$ and $\alpha^{D,*}$ be the probability limit of $\widehat\theta^D$ and $\widehat\alpha^D$, and define
$\zeta_0^D = \bigl(\theta^{D},(\alpha^{D,*})^\top\bigr)^\top$, then

\begin{enumerate}

  \item[(C1)]
  $\Psi^D(O;\zeta^D)$ is twice continuously differentiable in
  $\zeta^D$ on a neighborhood
  $\mathcal N(\zeta_0^D)$ of $\zeta_0^D$.

  \item[(C2)]
  There exists a measurable function $g^D(o)$, possibly depending on
  $\zeta_0^D$, such that
  \[
    \E\{g^D(O)\}<\infty
  \]
  and, for every $\zeta^D\in\mathcal N(\zeta_0^D)$ and all
  $j,k,l\in\{1,\ldots,d^D\}$,
  \[
    \left|
      \frac{\partial^2\Psi_l^D(o;\zeta^D)}
           {\partial\zeta_j^D\,\partial\zeta_k^D}
    \right|
    \leq g^D(o).
  \]

  \item[(C3)]
  The matrices
  \[
    A^D
    =
    \E\left\{
      -
      \left.
      \frac{\partial\Psi^D(O;\zeta^D)}
           {\partial(\zeta^D)^\top}
      \right|_{\zeta^D=\zeta_0^D}
    \right\},
    \qquad
    B^D
    =
    \E\left\{
      \Psi^D(O;\zeta_0^D)
      \Psi^D(O;\zeta_0^D)^\top
    \right\}
  \]
  exist, $A^D$ is nonsingular, and $B^D$ is finite.
\end{enumerate}
\end{assumption}

\begin{theorem}[Asymptotic normality]
\label{thm:direct-asymptotic-normality}
Suppose that Assumption \ref{ass:overlap}, \ref{ass:regular-parametric-directed},  \ref{ass:regular-direct-normality-parametric}, and
$\mu^*_{\eta_A^*} = \mu_{\eta_A^*}$ hold.
If any one of
$\mathcal M_1^D,\ldots,\mathcal M_5^D$ is correctly specified, then
\[
  \sqrt n(\widehat\theta^D-\theta^D)
  \xrightarrow{d}
  N(0,V^D),
\]
where
\[
  V^D
  =
  c_1^\top(A^D)^{-1}B^D(A^D)^{-\top}c_1, ~~~c_1=(1,0,\ldots,0)^\top.
\]
\end{theorem}

\begin{proof}
The multiple-robustness calculation in the proof of the direct-effect
robustness theorem shows that, when $\mu^*_{\eta_A^*} = \mu_{\eta_A^*}$ and under any model in
 $ \mathcal M_{\mathrm{union}}^D
  =
  \bigcup_{k=1}^5\mathcal M_k^D,$
\[
  \E\{\phi^D(O;\theta^D,\alpha^{D,*})\}=0.
\]
In addition, standard M-estimation arguments give
\[
  \E\{S^D(O;\alpha^{D,*})\}=0.
\]
Hence
\[
  \E\{\Psi^D(O;\zeta_0^D)\}=0.
\]
Moreover, Equation~\eqref{eq:empirical-estimating-function-direct}
gives
\[
  \Pn\{\Psi^D(O;\widehat\zeta^D)\}
  =0
  =o_p(n^{-1/2}).
\]
Since conditions\/ (C1)--(C3) in
Assumption~\ref{ass:regular-direct-normality-parametric} satisfy the
conditions required by Theorem~7.2 of
\citet{boos2013essential}, we have
\[
  \sqrt n(\widehat\zeta^D-\zeta_0^D)
  \xrightarrow{d}
  N\!\left(
    0,\,
    (A^D)^{-1}B^D(A^D)^{-\top}
  \right).
\]
Taking the first component yields
\[
  \sqrt n(\widehat\theta^D-\theta^D)
  \xrightarrow{d}
  N(0,V^D),
\]
which completes the proof.
\end{proof}

\subsection{Proof of Theorem \ref{thm:double-learning-mediated}}\label{Supplementary Material:double-learning-mediated}
 We use $\mathbb P_n, \mathbb P_{n_l}, \mathbb P_{n_{-l}}$ to denote the empirical measure for the observed data $O$ as the manuscript. For a random function $\hat{g}$, we define $\mathbb P(\hat{g}) = \mathbb P\{\hat{g}(O)\} = \int \hat{g}(O)d\mathbb P(o)$. Furthermore, we suppose that we divide the data into $L$ approximately even folds. Specifically, for each \(r\in\{0,1\}\), the observations with \(R=r\) are partitioned into folds \(\{\mathcal I_l^r\}_{l=1}^L\) satisfying \(n_{rl}=n_r/L+O(1)\) uniformly over \(l\). The combined fold is \(\mathcal I_l=\mathcal I_l^0\cup\mathcal I_l^1\), with \(n_l=|\mathcal I_l|=n/L+O(1)\). To prove Theorem \ref{thm:double-learning-mediated}, we introduce the following lemma in \citet{li2025identification}, which demonstrates the relationship between the cross-fitting estimator and sample mean.
\begin{lemma}\label{lemma:cross-fitting}
    Suppose that \(L\geq2\) is fixed and that \(n_\ell=n/L+O(1)\) uniformly over \(\ell\). For any measurable function \(g\) satisfying \(\mathbb P|g|<\infty\):\\
    (i) $\sqrt{n}\bigg\{\frac{1}{L}\sum_{l=1}^L\mathbb P_{n_l}g(O) - \mathbb P_ng(O)\bigg\}= o_{\mathbb P}(1);$\\
    (ii) $\sqrt{n}\bigg\{\frac{1}{L}\sum_{l=1}^L\mathbb P_{n_{-l}}g(O) - \mathbb P_ng(O)\bigg\} = o_{\mathbb P}(1).$
\end{lemma}
For \(r\in\{0,1\}\), let \(\mathbb P_r\) denote the conditional distribution of \(O\) given \(R=r\):
\[
\mathbb P_r(B)
:=
\Pr(O\in B\mid R=r)
\]
for every measurable set \(B\). Accordingly, for any \(\mathbb P_r\)-integrable function \(f\),
\[
\mathbb P_rf
:=
\int f(o)\,d\mathbb P_r(o)
=
\mathbb E\{f(O)\mid R=r\}.
\]
Recall that \(q=\Pr(R=0)\). The pooled distribution \(\mathbb P\) can therefore be written as
\[
\mathbb P
=
q\mathbb P_0+(1-q)\mathbb P_1.
\]
That is, for every integrable \(f\),
\[
\mathbb Pf
=
q\mathbb P_0f+(1-q)\mathbb P_1f.
\]
For fold \(l\), define
\[
n_{rl}:=|\mathcal I_l^r|,
\qquad
n_l=n_{0l}+n_{1l},
\qquad
q_l:=\frac{n_{0l}}{n_l}.
\]
We define the fold-specific mixture distribution by
\[
\mathbb P_l^{\mathrm{mix}}
:=
q_l\mathbb P_0+(1-q_l)\mathbb P_1
\]
and, correspondingly, for every integrable function \(f\),
\[
\mathbb P_l^{\mathrm{mix}}f
:=
\int f(o)\,d\mathbb P_l^{\mathrm{mix}}(o)
=
q_l\mathbb P_0f+(1-q_l)\mathbb P_1f.
\]
Define that \(\mathcal F_{-l}\) as the sigma-field generated by all source indicators, fold assignments, training observations, and any independent fitting randomness.
\begin{lemma}[Source-stratified cross-fitting]\label{lemma:source}
    Suppose that \(L\geq2\) is fixed and \(0<q<1\). For each \(r\in\{0,1\}\), suppose that the observations with \(R=r\) are randomly partitioned into \(L\) folds independently of their observed variables conditional on the source indicators, and that
\[
n_{rl}
=
\frac{n_r}{L}+O(1)
\]
uniformly over \(l=1,\ldots,L\).
For each \(l\), let \(g_{-l}\) be an \(\mathcal F_{-l}\)-measurable random function. Suppose that, for each \(r\in\{0,1\}\),
\[
\max_{1\leq l\leq L}
\|g_{-l}\|_{L_2(\mathbb P_r)}
=
o_p(1).
\]
Then
\[
\max_{1\leq l\leq L}
\left|
\sqrt n
(\mathbb P_{n_l}-\mathbb P)g_{-l}
\right|
=
o_p(1).
\]
Consequently,
\[
\frac{\sqrt n}{L}
\sum_{l=1}^L
(\mathbb P_{n_l}-\mathbb P)g_{-l}
=
o_p(1).
\]
\end{lemma}
\begin{proof}
    Recall that
\[
q_l=\frac{n_{0l}}{n_l},
\qquad
\mathbb P_l^{\mathrm{mix}}
=
q_l\mathbb P_0+(1-q_l)\mathbb P_1,
\]
whereas
\[
\mathbb P
=
q\mathbb P_0+(1-q)\mathbb P_1.
\]
For every \(l\), we have
\[
\begin{aligned}
(\mathbb P_{n_l}-\mathbb P)g_{-l}
&=
(\mathbb P_{n_l}-\mathbb P_l^{\mathrm{mix}})g_{-l}
+
(\mathbb P_l^{\mathrm{mix}}-\mathbb P)g_{-l} \\
&=
(\mathbb P_{n_l}-\mathbb P_l^{\mathrm{mix}})g_{-l}
+
(q_l-q)
\{\mathbb P_0g_{-l}-\mathbb P_1g_{-l}\}.
\end{aligned}
\]
We control the two terms separately.
\paragraph{First Term.}
Conditional on \(\mathcal F_{-l}\), the function \(g_{-l}\) is fixed. Because the fold assignment is independent of the observed variables conditional on the source indicators, the validation observations are independent within each source and have their corresponding source-specific distributions. Therefore,
\[
\begin{aligned}
\mathbb E
\left\{
\mathbb P_{n_l}g_{-l}
\mid
\mathcal F_{-l}
\right\}
&=
\frac{n_{0l}}{n_l}\mathbb P_0g_{-l}
+
\frac{n_{1l}}{n_l}\mathbb P_1g_{-l} \\
&=
\mathbb P_l^{\mathrm{mix}}g_{-l}.
\end{aligned}
\]
Moreover,
\[
\begin{aligned}
&\operatorname{Var}
\left\{
\mathbb P_{n_l}g_{-l}
\mid
\mathcal F_{-l}
\right\} \\
&\quad =
\frac{n_{0l}}{n_l^2}
\operatorname{Var}_{\mathbb P_0}(g_{-l})
+
\frac{n_{1l}}{n_l^2}
\operatorname{Var}_{\mathbb P_1}(g_{-l}) \\
&\quad =
\frac{q_l^2}{n_{0l}}
\operatorname{Var}_{\mathbb P_0}(g_{-l})
+
\frac{(1-q_l)^2}{n_{1l}}
\operatorname{Var}_{\mathbb P_1}(g_{-l}).
\end{aligned}
\]
Because \(q\in(0,1)\), we have \(n_0\asymp n\) and \(n_1\asymp n\) with probability approaching one. The balanced source-specific fold construction then implies that \(n_{0l}\asymp n\), \(n_{1l}\asymp n\), and \(n_l\asymp n\), uniformly over \(l\).
Consequently, there exists a finite constant \(C\) such that, with probability approaching one,
\[
\begin{aligned}
&\operatorname{Var}
\left[
\sqrt n
\{\mathbb P_{n_l}-\mathbb P_l^{\mathrm{mix}}\}
g_{-l}
\mid
\mathcal F_{-l}
\right] \\
&\quad\leq
C\left\{
\|g_{-l}\|_{L_2(\mathbb P_0)}^2
+
\|g_{-l}\|_{L_2(\mathbb P_1)}^2
\right\}.
\end{aligned}
\]
The assumed source-specific \(L_2\) convergence gives
\[
\max_{1\leq l\leq L}
\left[
\|g_{-l}\|_{L_2(\mathbb P_0)}^2
+
\|g_{-l}\|_{L_2(\mathbb P_1)}^2
\right]
=
o_p(1).
\]
It follows from conditional Chebyshev’s inequality that
\[
\max_{1\leq l\leq L}
\left|
\sqrt n
(\mathbb P_{n_l}-\mathbb P_l^{\mathrm{mix}})
g_{-l}
\right|
=
o_p(1).
\]
Here the maximum over \(l\) does not affect the conclusion because \(L\) is fixed.
\paragraph{Second Term.}Let
\[
\widehat q:=\frac{n_0}{n}.
\]
By the balanced source-specific fold construction, we can write
\[
n_{0l}=\frac{n_0}{L}+a_{0l},
\qquad
n_l=\frac nL+a_l,
\]
where
\[
\max_{1\leq l\leq L}|a_{0l}|=O(1),
\qquad
\max_{1\leq l\leq L}|a_l|=O(1).
\]
Therefore,
\[
\begin{aligned}
q_l-\widehat q
&=
\frac{n_{0l}}{n_l}-\frac{n_0}{n} \\
&=
\frac{
n\left(n_0/L+a_{0l}\right)
-
n_0\left(n/L+a_l\right)
}{
n\left(n/L+a_l\right)
} \\
&=
\frac{na_{0l}-n_0a_l}
{n\left(n/L+a_l\right)}
=
O_p(n^{-1})
\end{aligned}
\]
uniformly over \(l\).
Because \(\widehat q=n_0/n\) is the sample mean of \(1-R\), the central limit theorem gives
\[
\widehat q-q=O_p(n^{-1/2}).
\]
Hence,
\[
\max_{1\leq l\leq L}|q_l-q|
\leq
\max_{1\leq l\leq L}|q_l-\widehat q|
+
|\widehat q-q|
=
O_p(n^{-1/2}).
\]
On the other hand, the Cauchy–Schwarz inequality gives
\[
\begin{aligned}
\left|
\mathbb P_0g_{-l}-\mathbb P_1g_{-l}
\right|
&\leq
|\mathbb P_0g_{-l}|+
|\mathbb P_1g_{-l}| \\
&\leq
\|g_{-l}\|_{L_2(\mathbb P_0)}
+
\|g_{-l}\|_{L_2(\mathbb P_1)}.
\end{aligned}
\]
It follows that
\[
\max_{1\leq l\leq L}
\left|
\mathbb P_0g_{-l}-\mathbb P_1g_{-l}
\right|
=
o_p(1).
\]
Therefore,
\[
\begin{aligned}
&\max_{1\leq l\leq L}
\left|
\sqrt n(q_l-q)
\{\mathbb P_0g_{-l}-\mathbb P_1g_{-l}\}
\right| \\
&\quad\leq
\sqrt n
\max_{1\leq l\leq L}|q_l-q|
\max_{1\leq l\leq L}
\left|
\mathbb P_0g_{-l}-\mathbb P_1g_{-l}
\right| \\
&\quad=
O_p(1)o_p(1)
=
o_p(1).
\end{aligned}
\]
Combining the two preceding results yields
\[
\max_{1\leq l\leq L}
\left|
\sqrt n
(\mathbb P_{n_l}-\mathbb P)g_{-l}
\right|
=
o_p(1).
\]
Finally,
\[
\begin{aligned}
\left|
\frac{\sqrt n}{L}
\sum_{l=1}^L
(\mathbb P_{n_l}-\mathbb P)g_{-l}
\right|
&\leq
\frac1L
\sum_{l=1}^L
\left|
\sqrt n
(\mathbb P_{n_l}-\mathbb P)g_{-l}
\right| \\
&\leq
\max_{1\leq l\leq L}
\left|
\sqrt n
(\mathbb P_{n_l}-\mathbb P)g_{-l}
\right| \\
&=
o_p(1),
\end{aligned}
\]
which completes the proof.
\end{proof}

\begin{proof}[Proof of Theorem \ref{thm:double-learning-mediated}]
Define that
\begin{align*}
    \varphi^{\text{M}}(O) = \psi^{\text{M}}(O)-\frac{1-R}{q}\theta^M,
\end{align*}
then we have the following decomposition:
\begin{align*}
    \sqrt{n}(\hat{\theta}^{\text{M}}_{\text{cf}} - \theta^{\text{M}}) &= \sqrt{n}\bigg\{\frac{1}{L}\sum_{l=1}^L \mathbb P_{n_l}\hat\psi^\text{M}_{-l}(O) - \theta^{\text{M}}\bigg\}\\
    &= \frac{\sqrt{n}}{L}\sum_{l=1}^L\big\{\mathbb P_{n_l}\hat\psi^\text{M}_{-l}(O) - \theta^{\text{M}}\big\}\\
    &= \frac{\sqrt{n}}{L}\sum_{l=1}^L\bigg[(\mathbb  P_{n_l} - \mathbb P)\{\psi^\text{M}(O) - \theta^{\text{M}}\} + \mathbb P\big\{\hat\psi^\text{M}_{-l}(O) - \theta^{\text{M}}\big\} \\
    &~~~~~~~~~~~~~~~+ (\mathbb P_{n_l} - \mathbb P)\big\{\hat\psi^\text{M}_{-l}(O)-\psi^\text{M}(O)\big\}\bigg]\\
    &= \frac{\sqrt{n}}{L}\sum_{l=1}^L\bigg[(\mathbb  P_{n_l} - \mathbb P)\bigg\{\psi^\text{M}(O) - \frac{1-R}{q}\theta^{\text{M}}\bigg\} \\
    &~~~~~~~~~~~~~~+\bigg\{(\mathbb P_{n_l}-\mathbb P)\bigg(\frac{1-R}{q}\theta^{\text{M}} - \theta^{\text{M}}\bigg) + \mathbb P\bigg(\frac{1-R}{\hat{q}_{-l}}\theta^{\text{M}} - \theta^{\text{M}}\bigg)\bigg\}\\
     &~~~~~~~~~~~~~~~+ (\mathbb P_{n_l} - \mathbb P)\big\{\hat\psi^\text{M}_{-l}(O)-\psi^\text{M}(O)\big\}\\
     &~~~~~~~~~~~~~~~+ \mathbb P\bigg\{\hat\psi^\text{M}_{-l}(O) - \frac{1-R}{\hat{q}_{-l}}\theta^{\text{M}}\bigg\}\bigg]\\
    &= \frac{\sqrt{n}}{L}\sum_{l=1}^L(A_{1l}+A_{2l}+A_{3l}+A_{4l}).
\end{align*}
\noindent Considering the first term, we have
\begin{align*}
    \frac{\sqrt{n}}{L}\sum_{l=1}^LA_{1l} &= \frac{\sqrt{n}}{L}\sum_{l=1}^L(\mathbb P_{n_l}-\mathbb P)\bigg\{\psi^{\text{M}}(O) - \frac{1-R}{q}\theta^{\text{M}}\bigg\} \\
    &= \frac{\sqrt{n}}{L}\sum_{l=1}^L(\mathbb P_n-\mathbb P)\bigg\{\psi^{\text{M}}(O) - \frac{1-R}{q}\theta^{\text{M}}\bigg\} + \frac{\sqrt{n}}{L}\sum_{l=1}^L(\mathbb P_{n_l}-\mathbb P_n)\bigg\{\psi^{\text{M}}(O) - \frac{1-R}{q}\theta^{\text{M}}\bigg\}\\
    &= \sqrt{n}(\mathbb P_n - \mathbb P)\bigg\{\psi^{\text{M}}(O) - \frac{1-R}{q}\theta^{\text{M}}\bigg\}+o_{\mathbb P}(1),
\end{align*}
where the last equality holds by Lemma \ref{lemma:cross-fitting}. 

Considering the second term, we have
\begin{align*}
    \frac{\sqrt{n}}{L}\sum_{l=1}^LA_{2l} &= \frac{\sqrt{n}}{L}\sum_{l=1}^L\bigg\{(\mathbb P_{n_l}-\mathbb P)\bigg(\frac{1-R}{q}\theta^{\text{M}}-\theta^{\text{M}}\bigg) + \mathbb P\bigg(\frac{1-R}{\hat{q}_{-l}}\theta^{\text{M}}-\theta^{\text{M}}\bigg)\bigg\}\\
 &= \frac{\sqrt{n}}{L}\sum_{l=1}^L\bigg\{\bigg(\frac{\hat{q}_l}{q}\theta^{\text{M}}-\theta^{\text{M}}\bigg)+\bigg(\frac{q}{\hat{q}_{-l}}\theta^{\text{M}}-\theta^{\text{M}}\bigg)\bigg\}\\
   &= \frac{\sqrt{n}}{L}\sum_{l=1}^L\frac{\hat{q}_l\hat{q}_{-l}+q^2-2q\hat{q}_{-l}}{q\hat{q}_{-l}}\theta^{\text{M}}\\
    &= \frac{1}{L}\sum_{l=1}^L\frac{\sqrt{n}(q-\hat{q}_{-l})^2}{q\hat{q}_{-l}}\theta^{\text{M}} + \frac{\sqrt{n}}{L}\sum_{l=1}^L\frac{\hat{q}_l-\hat{q}_{-l}}{q}\theta^{\text{M}}\\
    &= o_{\mathbb P}(1) + R_L,
\end{align*}
where the last equality holds by the central limit theorem and Slutsky's theorem. Then
\begin{align*}
    R_L&=\frac{\sqrt{n}}{L}\sum_{l=1}^L\frac{\hat{q}_{l} - \hat{q}_{-l}}{q}\theta^{\text{M}}\\
    &= \frac{\theta^{\text{M}}}{q}\bigg\{\sqrt{n}\bigg(\frac{1}{L}\sum_{l=1}^L\hat{q}_{l} - \hat{q}\bigg) +\sqrt{n}\bigg(\hat{q}-\frac{1}{L}\sum_{l=1}^L\hat{q}_{-l}\bigg)\bigg\}\\
    &= \frac{\theta^{\text{M}}}{q}\bigg[\sqrt{n}\bigg\{\frac{1}{L}\sum_{l=1}^L\mathbb P_{n_l}(1-R) - \mathbb P_n(1-R)\bigg\}+ \sqrt{n}\bigg\{\mathbb P_n(1-R) - \frac{1}{L}\sum_{l=1}^L\mathbb P_{n_{-l}}(1-R)\bigg\}\bigg]\\
    &= o_{\mathbb{P}}(1),
\end{align*}
where the last equality holds by Lemma \ref{lemma:cross-fitting}. Therefore, we can get
\begin{align*}
    \frac{\sqrt{n}}{L}\sum_{l=1}^LA_{2l} = o_{\mathbb{P}}(1).
\end{align*}
Next, we consider the third term.
Applying Lemma \ref{lemma:source} to $g_{-l} = \hat{\psi}_{-l}^M-\psi^M$ under condition (iv), we have
\begin{align*}
    \frac{\sqrt{n}}{L}\sum_{l=1}^LA_{3l} &= \frac{\sqrt{n}}{L}\sum_{l=1}^L(\mathbb P_{n_l}-\mathbb P)\{\hat\psi^{\text{M}}_{-l}(O) - \psi^{\text{M}}(O)\}
    = o_{\mathbb P}(1).
\end{align*}
Finally, we consider the fourth term.  Similar to the proof of Theorem \ref{thm:mediated-robustness} in Section \ref{sec:proof-doubly-robust-mediated}, we have
\begin{align*}
    A_{4l} &= \mathbb P\bigg\{\hat\psi^{\text{M}}_{-l}(O)-\frac{1-R}{\hat{q}_{-l}}\theta^{\text{M}}\bigg\}\\
    &= \mathbb P\bigg[\frac{1-R}{\hat{q}_{-l}}\hat{\theta}^{\text{M}}_{-l}(X)+\frac{1-R}{\hat{q}_{-l}}\hat{\omega}^{\text{M}}_{-l}(Z,X)\{Y-\hat{\tilde{r}}_{-l}(M,X)\}\\
        &~~~~~~~~~+ \frac{R}{\hat{q}_{-l}}\frac{1-\hat{\pi}_{-l}(X)}{\hat{\pi}_{-l}(X)}\bigg\{\frac{A}{\hat{e}_{-l}(X)}-\frac{1-A}{1-\hat{e}_{-l}(X)}\bigg\}\Big\{\hat{\tilde{r}}_{-l}(M,X)-\hat{\mu}_{\hat{\tilde{r}}_{-l},1,-l}(A,X)\Big\}\bigg]-\mathbb P\bigg[\frac{1-R}{\hat{q}_{-l}}\theta^{\text{M}}\bigg]\\
        &= \mathbb P\bigg[\frac{1-R}{\hat{q}_{-l}}\hat{\theta}^{\text{M}}_{-l}(X)\bigg]+\mathbb P\bigg[\frac{1-R}{\hat{q}_{-l}}\hat{\pi}_{2,-l}(Z,X)\{Y-\hat{\mu}_{1,-l}(M,X)\}\bigg]\\
        &~~~~~~~~~~+\mathbb P\bigg[\frac{R}{\hat{q}_{-l}}\hat{\pi}_{1,-l}(A,X)\Big\{\hat{\mu}_{1,-l}(M,X)-\hat{\mu}_{2,-l}(A,X)\Big\}\bigg]-\mathbb P\bigg[\frac{1-R}{\hat{q}_{-l}}\theta^{\text{M}}\bigg]\\
        &\triangleq D_{1l}+ D_{2l}+D_{3l}+D_{4l}.
\end{align*}
Similar to the derivation of the term $D_3$ in Section \ref{sec:proof-doubly-robust-mediated}, for $D_{1l}$ and $ D_{4l}$, we have
\begin{align*}
    D_{1l}&=\mathbb P\bigg[\frac{1-R}{\hat{q}_{-l}}\hat{\theta}^{\text{M}}_{-l}(X)\bigg]\\
    &=\mathbb P\bigg[\frac{1-R}{\hat{q}_{-l}}\Big\{\hat{\mu}_{2,-l}(1,X)-\hat{\mu}_{2,-l}(0,X)\Big\}\bigg]\\
    &= \mathbb P\bigg[\frac{R}{\hat{q}_{-l}}\pi_1(A,X)\hat{\mu}_{2,-l}(A,X)\bigg],\\
    D_{4l}&=-\mathbb P\bigg[\frac{1-R}{\hat{q}_{-l}}{\theta}^{\text{M}}\bigg]\\
    &=-\mathbb P\bigg[\frac{1-R}{\hat{q}_{-l}}\mathbb P\Big\{\theta^{\text{M}}(X)\mid R=0\Big\}\bigg]\\
    &=-\mathbb P\bigg[\frac{1-R}{\hat{q}_{-l}}\Big\{\mu_2(1,X)-\mu_2(0,X)\Big\}\bigg]\\
    &= -\mathbb P\bigg[\frac{R}{\hat{q}_{-l}}\pi_1(A,X)\mu_{2}(A,X)\bigg],
\end{align*}
and 
\begin{align*}
    D_{3l} &= \mathbb P\bigg[\frac{R}{\hat{q}_{-l}}\hat{\pi}_{1,-l}(A,X)\Big\{\hat{\mu}_{1,-l}(M,X)-\hat{\mu}_{2,-l}(A,X)\Big\}\bigg]\\
    &= \mathbb P\bigg[\frac{R}{\hat{q}_{-l}}\hat{\pi}_{1,-l}(A,X)\Big\{\mu_{1}(M,X)-\hat{\mu}_{2,-l}(A,X)\Big\}\bigg]+\mathbb P\bigg[\frac{R}{\hat{q}_{-l}}\hat{\pi}_{1,-l}(A,X)\Big\{\hat{\mu}_{1,-l}(M,X)-\mu_1(M,X)\Big\}\bigg]\\
    &= \mathbb P\bigg[\frac{R}{\hat{q}_{-l}}\hat{\pi}_{1,-l}(A,X)\Big\{\mu_{2}(A,X)-\hat{\mu}_{2,-l}(A,X)\Big\}\bigg]+\mathbb P\bigg[\frac{R}{\hat{q}_{-l}}\hat{\pi}_{1,-l}(A,X)\Big\{\hat{\mu}_{1,-l}(M,X)-\mu_1(M,X)\Big\}\bigg]\\
    &\triangleq D_{31l} +D_{32l}.
\end{align*}
Therefore, we have
\begin{align*}
    \vert D_{1l}+D_{31l}+D_{4l}\vert &=\bigg\vert\mathbb P\bigg[\frac{R}{\hat{q}_{-l}}\Big\{\hat{\pi}_{1,-l}(A,X)-\pi_{1}(A,X)\Big\}\Big\{\mu_{2}(A,X)-\hat{\mu}_{2,-l}(A,X)\Big\}\bigg]\bigg\vert\\
    &\leq C_1 \Vert \hat{\pi}_{1,-l}(A,X)-\pi_{1}(A,X)\Vert_2 \Vert \mu_{2}(A,X)-\hat{\mu}_{2,-l}(A,X)\Vert_2.
\end{align*}
Similar to the term $D_{2l}$, we have
\begin{align*}
    D_{2l} &=\mathbb P\bigg[\frac{1-R}{\hat{q}_{-l}}\hat{\pi}_{2,-l}(Z,X)\{Y-\hat{\mu}_{1,-l}(M,X)\}\bigg]\\
    &=\mathbb P\bigg[\frac{1-R}{\hat{q}_{-l}}\big\{\hat{\pi}_{2,-l}(Z,X)-\pi_2(Z,X)\big\}\big\{\mu_1(M,X)-\hat{\mu}_{1,-l}(M,X)\big\}\bigg]\\
    &~~~~~~~~~~~+ \mathbb P\bigg[\frac{1-R}{\hat{q}_{-l}}\pi_2(Z,X)\big\{\mu_1(M,X)-\hat{\mu}_{1,-l}(M,X)\big\}\bigg]\\
    &=\mathbb P\bigg[\frac{1-R}{\hat{q}_{-l}}\big\{\hat{\pi}_{2,-l}(Z,X)-\pi_2(Z,X)\big\}\big\{\mu_1(M,X)-\hat{\mu}_{1,-l}(M,X)\big\}\bigg]\\
    &~~~~~~~~~~~+ \mathbb P\bigg[\frac{R}{\hat{q}_{-l}}\pi_1(A,X)\big\{\mu_1(M,X)-\hat{\mu}_{1,-l}(M,X)\big\}\bigg]\\
    &\triangleq D_{21l} + D_{22l},
\end{align*}
then 
\begin{align*}
    \vert D_{21l} \vert&=\bigg\vert\mathbb P\bigg[\frac{1-R}{\hat{q}_{-l}}\big\{\hat{\pi}_{2,-l}(Z,X)-\pi_2(Z,X)\big\}\big\{\mu_1(M,X)-\hat{\mu}_{1,-l}(M,X)\big\}\bigg]\bigg\vert\\
    &\leq C_2\Vert \hat{\pi}_{2,-l}(Z,X)-\pi_2(Z,X)\Vert_2\Vert \mu_1(M,X)-\hat{\mu}_{1,-l}(M,X)\Vert_2,\\
    \vert D_{22l}+D_{32l} \vert&=\bigg\vert\mathbb P\bigg[\frac{R}{\hat{q}_{-l}}\pi_1(A,X)\big\{\mu_1(M,X)-\hat{\mu}_{1,-l}(M,X)\big\}\bigg]+\mathbb P\bigg[\frac{R}{\hat{q}_{-l}}\hat{\pi}_{1,-l}(A,X)\Big\{\hat{\mu}_{1,-l}(M,X)-\mu_1(M,X)\Big\}\bigg]\bigg\vert\\
    &=\bigg\vert\mathbb P\bigg[\frac{R}{\hat{q}_{-l}}\big\{\pi_1(A,X)-\hat{\pi}_{1,-l}(A,X)\big\}\big\{\mu_1(M,X)-\hat{\mu}_{1,-l}(M,X)\big\}\bigg]\bigg\vert\\
    &\leq C_3 \Vert \pi_1(A,X)-\hat{\pi}_{1,-l}(A,X)\Vert_2\Vert\mu_1(M,X)-\hat{\mu}_{1,-l}(M,X)\Vert_2.
\end{align*}
Finally, we have
\begin{align*}
    \vert A_{4l} \vert&=\vert D_{1l}+ D_{2l}+D_{3l}+D_{4l}\vert\\
    &\leq C_1 \Vert \hat{\pi}_{1,-l}(A,X)-\pi_{1}(A,X)\Vert_2 \Vert \mu_{2}(A,X)-\hat{\mu}_{2,-l}(A,X)\Vert_2\\
    &~~~~~~~+C_2\Vert \hat{\pi}_{2,-l}(Z,X)-\pi_2(Z,X)\Vert_2\Vert \mu_1(M,X)-\hat{\mu}_{1,-l}(M,X)\Vert_2\\
    &~~~~~~~+C_3 \Vert \pi_1(A,X)-\hat{\pi}_{1,-l}(A,X)\Vert_2\Vert\mu_1(M,X)-\hat{\mu}_{1,-l}(M,X)\Vert_2\\
    &= o_{\mathbb P}(n^{-1/2}),
\end{align*}
where the last equality holds by the condition (iii). Then we have
\begin{align*}
    \frac{\sqrt{n}}{L}\sum_{l=1}^L A_{4l}=o_{\mathbb P}(1).
\end{align*}
Therefore, combining all the terms yields that 
\begin{align*}
    \sqrt{n}(\hat{\theta}^{\text{M}}_{\text{cf}} - \theta^{\text{M}}) &= \frac{\sqrt{n}}{L}\sum_{l=1}^L(A_{1l}+A_{2l}+A_{3l}+A_{4l})\\
    &=\sqrt{n}(\mathbb P_n - \mathbb P)\bigg\{\psi^{\text{M}}(O) - \frac{1-R_i}{q}\theta^{\text{M}}\bigg\}+o_{\mathbb P}(1)\\
    &=\frac{1}{\sqrt{n}}\sum_{i=1}^n\bigg\{\psi^{\text{M}}(O_i) - \frac{1-R_i}{q}\theta^{\text{M}}\bigg\}+o_{\mathbb P}(1),
\end{align*}
which completes the proof.
\end{proof}

\subsection{Proof of Theorem \ref{thm:double-learning-direct}}
\begin{proof}
    Define that
\begin{align*}
    \varphi^{\text{D}}(O) = \psi^{\text{D}}(O)-\frac{1-R}{q}\theta^D,
\end{align*}
Then we have the following decomposition:
\begin{align*}
    \sqrt{n}(\hat{\theta}^{\text{D}}_{\text{cf}} - \theta^{\text{D}}) &= \sqrt{n}\bigg\{\frac{1}{L}\sum_{l=1}^L \mathbb P_{n_l}\hat\psi^\text{D}_{-l}(O) - \theta^{\text{D}}\bigg\}\\
    &= \frac{\sqrt{n}}{L}\sum_{l=1}^L\big\{\mathbb P_{n_l}\hat\psi^\text{D}_{-l}(O) - \theta^{\text{D}}\big\}\\
    &= \frac{\sqrt{n}}{L}\sum_{l=1}^L\bigg[(\mathbb  P_{n_l} - \mathbb P)\{\psi^\text{D}(O) - \theta^{\text{D}}\} + \mathbb P\big\{\hat\psi^\text{D}_{-l}(O) - \theta^{\text{D}}\big\} \\
    &~~~~~~~~~~~~~~~+ (\mathbb P_{n_l} - \mathbb P)\big\{\hat\psi^\text{D}_{-l}(O)-\psi^\text{D}(O)\big\}\bigg]\\
    &= \frac{\sqrt{n}}{L}\sum_{l=1}^L\bigg[(\mathbb  P_{n_l} - \mathbb P)\bigg\{\psi^\text{D}(O) - \frac{1-R}{q}\theta^{\text{D}}\bigg\} \\
    &~~~~~~~~~~~~~~+\bigg\{(\mathbb P_{n_l}-\mathbb P)\bigg(\frac{1-R}{q}\theta^{\text{D}} - \theta^{\text{D}}\bigg) + \mathbb P\bigg(\frac{1-R}{\hat{q}_{-l}}\theta^{\text{D}} - \theta^{\text{D}}\bigg)\bigg\}\\
     &~~~~~~~~~~~~~~~+ (\mathbb P_{n_l} - \mathbb P)\big\{\hat\psi^\text{D}_{-l}(O)-\psi^\text{D}(O)\big\}\\
     &~~~~~~~~~~~~~~~+ \mathbb P\bigg\{\hat\psi^\text{D}_{-l}(O) - \frac{1-R}{\hat{q}_{-l}}\theta^{\text{D}}\bigg\}\bigg]\\
    &= \frac{\sqrt{n}}{L}\sum_{l=1}^L(B_{1l}+B_{2l}+B_{3l}+B_{4l}).
\end{align*}
Similar to the derivation in Section \ref{Supplementary Material:double-learning-mediated}, we have
\begin{align*}
    \frac{\sqrt{n}}{L}\sum_{l=1}^LB_{1l} &=\sqrt{n}(\mathbb P_n - \mathbb P)\bigg\{\psi^{\text{D}}(O) - \frac{1-R}{q}\theta^{\text{D}}\bigg\}+o_{\mathbb P}(1),\\
     \frac{\sqrt{n}}{L}\sum_{l=1}^LB_{2l} &= \frac{1}{L}\sum_{l=1}^L\frac{\sqrt{n}(q-\hat{q}_{-l})^2}{q\hat{q}_{-l}}\theta^{\text{D}} + \frac{\sqrt{n}}{L}\sum_{l=1}^L\frac{\hat{q}_l-\hat{q}_{-l}}{q}\theta^{\text{D}}=o_{\mathbb P}(1),\\
     \frac{\sqrt{n}}{L}\sum_{l=1}^LB_{3l} &=\frac{\sqrt{n}}{L}\sum_{l=1}^L(\mathbb P_{n_l}-\mathbb P)\{\hat\psi^{\text{D}}_{-l}(O) - \psi^{\text{D}}(O)\}=o_{\mathbb P}(1).
\end{align*}
Finally, we consider the fourth term. Similar to the proof of Theorem \ref{thm:robustness-direct}, we have
\begin{align*}
\vert B_{4l} \vert&= \bigg\vert\mathbb P\bigg\{\psi^{\text{D}}(O; \hat\Delta_{-l}^\text{D},\hat{q}_{-l})-\frac{1-R}{\hat{q}_{-l}}\theta^{\text{D}}\bigg\}\bigg\vert\\
    &=\bigg\vert-\mathbb{P}\bigg[\frac{1-R}{\hat{q}_{-l}}\frac{\hat{\theta}^{\text{D}}_{-l}(X)}{\mu_{\eta_A}(X)}\Big\{\mu_M(X,1)-\hat{\mu}_{M,-l}(X,1)\Big\}\Big\{e(X)-\hat{e}_{-l}(X)\Big\}\bigg]\\
    &~~~~~~~~~~~~~+\mathbb{P}\bigg[\frac{1-R}{\hat{q}_{-l}}\frac{1}{\mu_{\eta_A}(X)}\Big\{\mu_M(X,0)-\hat{\mu}_{M,-l}(X,0)\Big\}\Big\{\mu_Y(X)-\hat{\mu}_{Y,-l}(X)\Big\}\bigg]\\
    &~~~~~~~~~~~~~+\mathbb{P}\bigg[\frac{1-R}{\hat{q}_{-l}}\frac{1}{\mu_{\eta_A}(X)}\Big\{\mu_M(X,1)-\hat{\mu}_{M,-l}(X,1)\Big\}\Big\{\hat{\mu}_{\hat{\tilde{r}}_{-l},-l}(X)-\mu_{\hat{\tilde{r}}_{-l}}(X)\Big\}\bigg]\\
    &~~~~~~~~~~~~~+\mathbb{P}\bigg[\frac{1-R}{\hat{q}_{-l}}\big\{\hat{\omega}^{\text{D}}_{-l}(Z,X)-\omega^{\text{D}}(Z,X)\big\}\big\{\tilde{r}(M,X)-\hat{\tilde{r}}_{-l}(M,X)\big\}\bigg]\\
    &~~~~~~~~~~~~~+\mathbb{P}\bigg[\frac{1-R}{\hat{q}_{-l}}\bigg\{\frac{1}{\hat{\mu}_{\hat{\eta}_{A,-l},-l}(X)}-\frac{1}{\mu_{\eta_A}(X)}\bigg\}\Big\{\mu_{\hat{\eta}_{Y,-l}}(X)-\hat\mu_{\hat{\eta}_{Y,-l},-l}(X)\Big\}\bigg]\\
    &~~~~~~~~~~~~~-\mathbb{P}\bigg[\frac{R}{\hat{q}_{-l}}\frac{\hat{\theta}^{\text{D}}_{-l}(X)}{\hat{\mu}_{\hat{\eta}_{A,-l},-l}(X)}\bigg\{\frac{1-\hat{\pi}_{-l}(X)}{\hat{\pi}_{-l}(X)}-\frac{1-\pi(X)}{\pi(X)}\bigg\}\Big\{\mu_{\hat{\eta}_{A,-l}}(X)-\hat{\mu}_{\hat{\eta}_{A,-l},-l}(X)\Big\}\bigg]\\
    &~~~~~~~~~~~~~-\mathbb{P}\bigg[\frac{R}{\hat{q}_{-l}}\frac{1-\pi(X)}{\pi(X)}\hat{\theta}^{\text{D}}_{-l}(X)\bigg\{\frac{1}{\hat{\mu}_{\hat{\eta}_{A,-l},-l}(X)}-\frac{1}{\mu_{\eta_{A}}(X)}\bigg\}\Big\{\mu_{\hat{\eta}_{A,-l}}(X)-\hat{\mu}_{\hat{\eta}_{A,-l},-l}(X)\Big\}\bigg]\\
    &~~~~~~~~~~~~~-\mathbb{P}\bigg[\frac{R}{\hat{q}_{-l}}\frac{1}{\hat{\mu}_{\hat{\eta}_A}(X)}\bigg\{\frac{1-\hat{\pi}_{-l}(X)}{\hat{\pi}_{-l}(X)}-\frac{1-\pi(X)}{\pi(X)}\bigg\}\Big\{\mu_{\hat{\eta}_{\hat{\tilde{r}},-l},-l}(X)-\hat{\mu}_{\hat{\eta}_{\hat{\tilde{r}}_{-l},-l},-l}(X)\Big\}\bigg]\\
    &~~~~~~~~~~~~~-\mathbb{P}\bigg[\frac{1-R}{\hat{q}_{-l}}\bigg\{\frac{1}{\hat\mu_{\hat\eta_{A,-l},-l}(X)}-\frac{1}{\mu_{\eta_A}(X)}\bigg\}\Big\{\mu_{\hat\eta_{\hat{\tilde{r}}_{-l}},-l}(X)-\hat\mu_{\hat\eta_{\hat{\tilde{r}}_{-l},-l},-l}(X)\Big\}\bigg]\bigg\vert\\
    &\leq C_1 \Vert\mu_M(X,1)-\hat{\mu}_{M,-l}(X,1)\Vert_2\Big(\Vert e(X)-\hat{e}_{-l}(X)\Vert_2+\Vert\hat{\mu}_{\hat{\tilde{r}}_{-l},-l}(X)-\mu_{\hat{\tilde{r}}_{-l}}(X)\Vert_2\Big)\\
    &~~~~~~+C_2\Vert\mu_M(X,0)-\hat{\mu}_{M,-l}(X,0)\Vert_2 \Vert\mu_Y(X)-\hat{\mu}_{Y,-l}(X)\Vert_2\\
    &~~~~~~+C_3\Vert\mu_{\eta_A}(X)-\hat{\mu}_{\hat{\eta}_A}(X)\Vert_2\Big(\Vert\mu_{\hat{\eta}_{Y,-l}}(X)-\hat\mu_{\hat\eta_{Y,-l},-l}(X)\Vert_2 + \Vert\mu_{\hat{\eta}_{A,-l}}(X)-\hat{\mu}_{\hat{\eta}_{A,-l},-l}(X)\Vert_2\\
    &~~~~~~~~~~~~~~~~~~~~~~~~~~~~~~~~~~~~~~~~~~~~~~~~+\Vert\mu_{\hat\eta_{\hat{\tilde{r}}_{-l}},-l}(X)-\hat\mu_{\hat\eta_{\hat{\tilde{r}}_{-l},-l},-l}(X)\Vert_2\Big)\\
    &~~~~~~+C_4\Vert\pi(X)-\hat{\pi}_{-l}(X)\Vert_2\Big(\Vert\mu_{\hat{\eta}_{\hat{\tilde{r}}_{-l},-l}}(X)-\hat{\mu}_{\hat{\eta}_{\hat{\tilde{r}}_{-l},-l},-l}(X)\Vert_2+\Vert\mu_{\hat{\eta}_{A,-l}}(X)-\hat{\mu}_{\hat{\eta}_{A,-l},-l}(X)\Vert_2\Big)\\
    &~~~~~~+C_5\Vert\hat{\omega}_{-l}^\text{D}(Z,X)-\omega^\text{D}(Z,X)\Vert_2\Vert\hat{\tilde{r}}_{-l}(M,X)-\tilde{r}(M,X)\Vert_2\\
    &= o_{\mathbb{P}}(n^{-1/2}),
\end{align*}
where the last equality holds by the condition (iii). Then, we have
\begin{align*}
    \frac{\sqrt{n}}{L}\sum_{l=1}^L B_{4l} = o_{\mathbb{P}}(1).
\end{align*}
Therefore, combining all the terms yields that
\begin{align*}
    \sqrt{n}(\hat{\theta}^{\text{D}}_{\text{cf}} - \theta^{\text{D}}) 
    &= \frac{\sqrt{n}}{L}\sum_{l=1}^L(B_{1l}+B_{2l}+B_{3l}+B_{4l})\\
    &=\sqrt{n}(\mathbb P_n - \mathbb P)\bigg\{\psi^{\text{D}}(O) - \frac{1-R_i}{q}\theta^{\text{D}}\bigg\}+o_{\mathbb P}(1)\\
    &=\frac{1}{\sqrt{n}}\sum_{i=1}^n\bigg\{\psi^{\text{D}}(O_i) - \frac{1-R_i}{q}\theta^{\text{D}}\bigg\}+o_{\mathbb P}(1),
\end{align*}
which completes the proof.
\end{proof}

\subsection{Proof of Proposition \ref{prop:omega_M-estimating-function} and \ref{prop:omega_D-estimating-function}}
\paragraph{Proof of Proposition \ref{prop:omega_M-estimating-function}} 
\begin{proof}
    First, we consider the first term in the right side of the equation \eqref{eqn:omega-M-estimating-function}
    \begin{align*}
        E\bigg[\frac{I(R=0)}{1-\pi(X)}\omega^{\text{M}}(Z,X)\mid M,X\bigg] &= E\bigg[\frac{I(R=0)}{1-\pi(X)}E\Big\{\omega^{\text{M}}(Z,X)\mid M,X,R=0\Big\}\mid M,X\bigg]\\
        &=E\bigg[\frac{Pr(R=0\mid M,X)}{1-\pi(X)}\frac{p(M\mid A=1,X,R=1)-p(M\mid A=0,X,R=1)}{p(M\mid X, R=0)}\mid M,X\bigg],
    \end{align*}
    where the last equality holds by Assumption \ref{ass:bridge-weight-mediated-effect}. By Bayes formula, we have
    \begin{align*}
        \frac{Pr(R=0\mid M,X)}{1-\pi(X)} &= \frac{1}{1-\pi(X)}\frac{p(M\mid X,R=0)\big\{1-\pi(X)\big\}}{p(M\mid X)}\\
        &= \frac{p(M\mid X,R=0)}{p(M\mid X)},
    \end{align*}
    then
    \begin{align*}
        E\bigg[\frac{I(R=0)}{1-\pi(X)}\omega^{\text{M}}(Z,X)\mid M,X\bigg] &=E\bigg[\frac{p(M\mid X,R=0)}{p(M\mid X)}\frac{p(M\mid A=1,X,R=1)-p(M\mid A=0,X,R=1)}{p(M\mid X, R=0)}\mid M,X\bigg]\\
        &=\frac{p(M\mid A=1,X,R=1)}{p(M\mid X)}-\frac{p(M\mid A=0,X,R=1)}{p(M\mid X)}.
    \end{align*}
    Using Bayes formula for the first term, we have
    \begin{align*}
        \frac{p(M\mid A=1,X,R=1)}{p(M\mid X)}&=\frac{1}{p(M\mid X)}\frac{Pr(A=1,R=1\mid M,X)p(M\mid X)}{Pr(A=1,R=1\mid X)}\\
        &=\frac{Pr(A=1,R=1\mid M,X)}{\pi(X)e(X)}\\
        &= E\bigg[\frac{I(R=1)I(A=1)}{\pi(X)e(X)}\mid M,X\bigg].
    \end{align*}
    Similarly, we have
    \begin{align*}
        \frac{p(M\mid A=0,X,R=1)}{p(M\mid X)} = E\bigg[\frac{I(R=1)I(A=0)}{\pi(X)\{1-e(X)\}}\mid M,X\bigg].
    \end{align*}
    Finally, we have
    \begin{align*}
        E\bigg[\frac{I(R=0)}{1-\pi(X)}\omega^{\text{M}}(Z,X)\mid M,X\bigg] = E\bigg[\frac{I(R=1)}{\pi(X)}\bigg\{\frac{I(A=1)}{e(X)}-\frac{I(A=0)}{1-e(X)}\bigg\}\mid M,X\bigg],
    \end{align*}
    which completes the proof.
\end{proof}
\paragraph{Proof of Proposition \ref{prop:omega_D-estimating-function}}
\begin{proof}
    Similar to the proof of Proposition \ref{prop:omega_M-estimating-function}, consider
    \begin{align*}
        E\bigg[\frac{I(R=0)}{1-\pi(X)}\omega^D(Z,X)\mid M,X\bigg]&=E\bigg[\frac{I(R=0)}{1-\pi(X)}E\Big\{\omega^D(Z,X)\mid M,X,R=0\Big\}\mid M,X\bigg]\\
        &=\frac{Pr(R=0\mid M,X)}{1-\pi(X)}E\Big\{\omega^D(Z,X)\mid M,X,R=0\Big\}\\
        &=-\frac{M-\mu_M(X,1)}{\cov(A,M\mid X,R=1)}\frac{p(M\mid X,R=1)}{p(M\mid X)}\\
        &=-\frac{M-\mu_M(X,1)}{\cov(A,M\mid X,R=1)}\frac{1}{p(M\mid X)}\frac{Pr(R=1\mid M,X)p(M\mid X)}{\pi(X)}\\
        &= -E\bigg[\frac{I(R=1)}{\pi(X)}\frac{M-\mu_M(X,1)}{\cov(A,M\mid X,R=1)}\mid M,X\bigg]
    \end{align*}
    where the third and fourth equalities hold by Assumption \ref{ass:bridge-function-direct} and Bayes formula, which completes the proof.
\end{proof}
\newpage

\newpage

\end{document}